\documentclass[11pt,letterpaper]{article}
\usepackage[margin=1in]{geometry}

\usepackage{amsmath}
\usepackage{amsthm}
\usepackage{tgtermes}
\usepackage{newtxtext}
\usepackage{newtxmath}
\usepackage{dsfont}

\usepackage{graphicx}
\usepackage{xcolor}
\usepackage{tikz}
\usetikzlibrary{positioning,arrows.meta,calc,backgrounds,shapes.geometric}

\usepackage{array}
\usepackage{booktabs}
\usepackage{multirow}
\usepackage{makecell}
\usepackage{algorithm}
\usepackage{algpseudocode}
\usepackage[font=small,labelfont=bf,labelsep=quad]{caption}

\usepackage{natbib}
\bibpunct[, ]{(}{)}{,}{a}{}{,}

\usepackage{multibib}
\newcites{ec}{References}

\usepackage{hyperref}
\hypersetup{hidelinks}
\usepackage{url}
\newtheoremstyle{statement}{6pt plus 3pt minus 2pt}{6pt plus 3pt minus 2pt}{\itshape}{}{\bfseries}{.}{.5em}{\thmname{#1}\thmnumber{ #2}\thmnote{ (#3)}}
\theoremstyle{statement}
\newtheorem{proposition}{Proposition}
\newtheorem{lemma}{Lemma}
\newtheorem{corollary}{Corollary}
\newtheorem{assumption}{Assumption}
\newtheorem{definition}{Definition}
\newtheorem{fact}{Fact}
\renewenvironment{proof}[1]{\par\addvspace{6pt plus 3pt minus 2pt}\textit{#1}\enskip\ignorespaces}{\par\addvspace{6pt plus 3pt minus 2pt}}
\newcommand{\Halmos}{\mbox{\quad$\square$}}

\newcommand{\floatnotes}[2]{\if\relax\detokenize{#2}\relax\else\par\vspace{4pt}\begin{minipage}{\textwidth}#1#2\end{minipage}\fi}
\newcommand{\TABLE}[3]{\centering\caption{#1}{\renewcommand\normalsize{\fontsize{10}{12}\selectfont}\renewcommand\small{\fontsize{9}{11}\selectfont}\renewcommand\footnotesize{\fontsize{8}{10}\selectfont}\normalsize #2}\floatnotes{\fontsize{8}{10}\selectfont}{#3}}
\newcommand{\FIGURE}[3]{\centering #1\par\caption{#2}\floatnotes{\footnotesize\textit{Note.}\enskip}{#3}}

\def\equationautorefname~#1\null{Eqn.~(#1)\null}

\def\sectionecautorefname{Appendix Part}
\def\subsectionecautorefname{Appendix Part}
\def\subsubsectionecautorefname{Appendix Part}
\newcommand{\OAunit}{part}
\makeatletter
\let\HyRef@testreftype@main\HyRef@testreftype
\def\HyRef@testreftype#1.#2\\{\HyRef@testreftype@main#1.#2\\\HyRef@testEC#2OA\@nil{#1}}
\def\HyRef@testEC#1OA#2\@nil#3{\ifx\relax#1\relax
    \@ifundefined{#3ecautorefname}{}{\edef\HyRef@currentHtag{\expandafter\noexpand\csname#3ecautorefname\endcsname\noexpand~}}\fi}
\makeatother

\title{\bfseries When the Best Items Disappear First:\\ Availability Bias in Recommender Systems}
\author{%
  Wenjun Zhou$^{1}$ \qquad Pan Li$^{2}$ \qquad D.J. Wu$^{2}$\\[6pt]
  {\normalsize $^{1}$University of Tennessee, Knoxville \qquad $^{2}$Georgia Institute of Technology}}
\date{}

\begin{document}

\maketitle

\begin{abstract}
\noindent Many digital platforms, such as crowdfunding, job, and housing marketplaces, are demand-depleted, in that the most attractive items draw the most demand and close first. Recommender systems learn by contrasting each chosen item with items sampled from the catalog (i.e., negative sampling), which treats the closed items as if they were rejected by later users. We argue that, when demand decides which items close, this practice penalizes the best items and misguides model training and selection. We term this phenomenon \emph{availability bias}. We prove that, even with unlimited data, the naive estimator does not recover the true utility of each item. Its limit is offset by an item-specific shift determined by how often the item was open and by its competition. This shift varies across items and can distort the learned ranking. To remove this bias, we propose the \emph{active-set estimator}, which contrasts each chosen item only with other items open at the interaction time, and we prove that it recovers the true utilities. To provide empirical evidence, we train and evaluate recommenders with and without the active set on the full log of an education-crowdfunding platform. Evaluation over the whole catalog would lead the platform to drop features such as funding progress from its most accurate model, so that the deployed model is $14\%$ less accurate and captures $9\%$ fewer donation dollars. On two further platforms, the direction and size of the bias largely follow how demand affects availability, consistent with our theory. A platform should first check whether demand decides when its items close and, if so, train, evaluate, and select its recommenders over the active set. State features raise accuracy substantially, and models with them depend most on the active set. Which items a recommender contrasts is therefore a design decision that can change the deployed model.

\end{abstract}

\section{Introduction\label{sec:intro}}

Recommender systems shape what people watch, read, and buy online. At Netflix, recommendations influence the choice of about 80\% of the hours streamed, and the company estimates that its recommender system saves more than \$1 billion per year by reducing subscriber cancellations \citep{gomezuribe2015netflix}.
The standard approach learns user preferences as a model that assigns each user-item pair a utility score and recommends the items with the highest scores \citep{adomavicius2005toward, koren2008factorization}.
Since the interaction log records only the items that a user chose, the model is trained by contrasting each chosen item with a sample of items that the user did not choose, a practice known as \emph{negative sampling} \citep{ma2026negative}.
Negative sampling is widely used to train state-of-the-art recommenders, from matrix factorization to graph neural networks \citep{rendle2009bpr,he2020lightgcn}, and it also applies to offline evaluation, which ranks each held-out choice among sampled candidates and decides which model the platform deploys \citep{krichene2020sampled}.
In both stages, negative sampling typically assumes that every candidate item is available to be chosen, which holds for the titles of a streaming catalog.

On many online marketplaces, however, items such as job postings, rentals, crowdfunding projects, and secondhand goods leave the market once demand consumes them, and we call such marketplaces \mbox{\emph{demand-depleted}}.
These marketplaces are large: on Airbnb alone, bookings reached \$91~billion in 2025 \citep{airbnb2026q4}, and donors on the education-crowdfunding platform DonorsChoose have funded \$1.7~billion for classrooms since 2000 \citep{donorschoose2025anniversary}.
On these marketplaces, the options available to a user depend on the choices of earlier users, so availability is an outcome of the same demand that the recommender tries to predict, a setting that we term \emph{endogenous~availability}.
As a result, standard negative sampling draws items as negatives for users who arrive after the items have closed, and it therefore mistakes unavailable items for rejected ones, an error that we term the \emph{availability bias} in recommender systems.
On demand-depleted platforms, the items that are most worth recommending close first and bear the largest share of this error.

For example, suppose that a job board posts a popular position on Monday, which draws many applications and is filled by Wednesday. A job seeker who visits the board on Thursday cannot apply for this position, since it is no longer open. However, a standard recommender may still use this position as a negative sample for the seeker, as if the seeker had seen the position and decided not to apply.
Repeated over the many seekers who arrive after popular positions are filled, this error makes the recommender underrate these positions and similar new positions.
The same problem occurs in evaluation, where a recommender that ranks the filled position above the position that the seeker applied for is counted as wrong, although the filled position may be a good match for the seeker.
As a result, the platform may recommend less attractive positions, and researchers and practitioners may select the wrong method.

Many demand-depleted platforms build search and recommender systems to help users find items of interest \citep{einav2016peer}.
Search ranking and similar-listing recommendations drive 99\% of conversions on Airbnb \citep{grbovic2018real}, and recruiting recommendations raised the fill rate of technical job openings by 20\% in a field experiment \citep{horton2017effects}.
LinkedIn goes further and uses its job recommendations to redirect applications from overly popular postings to those with few applicants \citep{borisyuk2017lijar}. All of these uses rest on preferences learned from interaction logs, so the availability bias can affect each of these use cases.

Recommender research has not characterized how sampled negatives bias training and evaluation when demand causes closure. Alternative negative samplers \citep{rendle2014improving, zhang2013dynamic, ma2026negative} act within a candidate set that is taken as given, while the availability bias enters through which items are eligible for that set, so the correction has to act on the candidate set itself. 
We analyze the availability bias with discrete choice theory \citep{mcfadden1974conditional, train2009}, treating each interaction as a \emph{choice} of one item from those available. This theory serves as the kernel theory \citep{walls1992building} of our computational design science contribution \citep{rai2017diversity, padmanabhan2022machine, abbasi2024pathways}.
Choice theory focuses on identification, which requires knowing the alternatives available at the time of each choice, either observed or inferred from inventory records, while recommender systems learn from interaction logs that record only the chosen item.
This mismatch defines the design problem of this paper: how to estimate utility and train, evaluate, and deploy a recommender system when demand determines the choice set.

To remove the availability bias, we follow the design science process of requirements, design, and evaluation \citep{hevner2004design}. 
We characterize the limit of the standard objective when demand closes items, which places three requirements on a correction, since each decides which model the platform deploys: training must compare each choice only with the items open at that time, evaluation must rank each held-out choice only among the items open at that time, and the correction must work for any model that is trained with sampled negatives.
We reconstruct the \emph{active set} of each interaction (i.e., the items open when the interaction occurs) from the posting and closing records of the items, which we call lifecycle records. The first two requirements together form the \emph{active-set condition}, under which every candidate in training and in evaluation belongs to this set. We then design the active-set estimator, which scores each choice only over that set, for recommender pipelines that are trained with negative sampling.
We prove that scoring each choice over its active set restores consistency (i.e., the estimates approach the true utilities as the data grow), and we confirm this result in a simulation in which the true utilities are known, while the estimator of common practice reverses the order of about one fifth of the item pairs when demand closes items.
We subsequently design a four-cell experiment that trains and evaluates each method with and without the active set, so that we can verify the availability bias on real-world data and measure its cost in training and in evaluation separately.
We run this experiment on DonorsChoose, whose full log we use, and on Mercari and Swoopo, which test the predictions of our theory.

We find that the availability bias is substantial on DonorsChoose, and its size and direction on multiple platforms follow our theory. A project closes once it is fully funded or its deadline passes, and on average, $94.6\%$ of the whole catalog is unavailable at the time of a choice. Whole-catalog evaluation understates the accuracy of every learned method, by up to $89\%$ (up to $29\%$ without the projects not yet posted), as the theory predicts. The error is largest for models with the features that show the state of an item, such as the share of a funding goal raised, which we call state features. 
As a result, a platform that evaluates its most accurate model over the whole catalog would drop these features and deploy a model that is $14\%$ less accurate, which captures $9\%$ fewer donation dollars.
On Mercari, a consumer-to-consumer marketplace on which a listing closes once it is sold, $85\%$ of the whole catalog is still open at the time of a choice, so the error is about $1\%$ for the learned methods, while it is $22\%$ to $29\%$ when every negative is a sold listing. 
On Swoopo, which ran pay-to-bid auctions, each new bid postponed the closing time of an auction, so demand kept the most attractive auctions open, and we call such a platform \emph{demand-sustained}. There, whole-catalog evaluation overstates the accuracy of most learned methods, which is the reversal predicted by the theory.
On all three platforms, declared closure rules largely show the direction of the error before model training.

Our contributions can be summarized as follows.
First, as a theory contribution, we identify and name the \emph{availability bias} in recommender system training and evaluation, and formalize it as the rejection-unavailability confound. 
Earlier work on stockouts has shown by simulation that ignoring products that sell out biases the estimated preferences \citep{musalem2010structural, lealvizcaino2026availability}. 
We derive this bias in closed form whenever earlier choices determine which items close, and show that the naive estimator of common practice converges to the true utility plus an availability shift. 
We also extend the analysis to evaluation, a stage absent from the stockout literature. We find that evaluation over the whole catalog changes measured accuracy by an amount that grows with the closed share of the catalog and with how differently a model ranks closed and open items.
Second, as the design artifact, we develop the \textit{active-set estimator} for recommender pipelines that are trained with negative sampling. It reconstructs availability from the lifecycle records of the items, and it trains and evaluates any model that scores user-item pairs over the items open at each choice.  
Building on the partial-likelihood theory of survival analysis \citep{cox1975partial, andersen1982cox}, we prove that the estimator is consistent even when demand closes items.
Third, as design knowledge, we identify the platforms that need the active-set estimator, namely those where demand decides which items close and closed items make up much of the whole catalog. We also find that such a platform should adopt the active-set estimator before using state features.
Finally, as a measurement contribution, we quantify the cost of ignoring the active set in training, evaluation, and model selection on three platforms that differ in how demand affects availability.
 \section{Related Work\label{sec:related}}

\subsection{Recommender Systems and Negative Sampling}
\label{sec:negative-sampling}

Recommender systems constitute a mature research topic in the information systems (IS) community \citep{adomavicius2005toward}, and the topic has been studied in two complementary streams.
The first studies the impact of recommendations on consumers and markets \citep{adomavicius2013recommender, lee2019recommender, zhou2024longitudinal}, while the second develops methods and evaluates them through computational experimentation \citep[e.g.,][]{yin2023diversity, li2024variety}.
Our paper belongs to the second stream.

Learning from users' interaction logs that record only the chosen items, a recommender algorithm often requires sampled negatives. 
Negative sampling is therefore central to recommender training and evaluation \citep{ma2026negative}. 
Static samplers draw negatives uniformly or by popularity \citep{rendle2009bpr,rendle2014improving}, dynamic samplers choose hard negatives, that is, unchosen items that the current model scores highly \citep{zhang2013dynamic}, and exposure-aware samplers use impression logs, which record the items shown to each user, and draw negatives from those not chosen \citep{ding2019reinforced}. 
All of these samplers draw from a candidate set (i.e., the pool of items that may serve as negatives in training or as ranked candidates in evaluation) and 
treat every item in it as available to the user, including the closed items that cause the availability bias.

\citet{sato2025unobserved} questions the membership of the candidate set but addresses the opposite error: unobserved negative items.
When the candidate set is built from the interaction log, an available item that no user in the log has chosen cannot enter the set, which degrades the trained model and inflates the measured accuracy.
This omission is corrected by inverse probability weighting (IPW), which weights each recorded item by the inverse of its probability of being recorded.
Since IPW only changes the weights of the items already in the candidate set, closed items (our focus) stay in the set.
Moreover, unobserved negative items tend to be rarely chosen, while closed items on a demand-depleted platform tend to be the most chosen items.
Therefore, IPW and our active set address different errors in the candidate set, and a recommender can simultaneously use both corrections.

\subsection{Availability in Recommender Systems\label{sec:availability-recsys}}

Most recommender research pays little attention to availability, because its common domains, such as music, movies, and social networks, have persistent catalogs. 
The other studies handle availability in two ways.

(i) \emph{Availability inherited from impression logs.} When impressions are recorded, as in many industrial-scale recommender systems \citep{wu2020mind,haldar2019applying}, the candidate set consists of the items shown to the user, and the logging system therefore enforces availability. 
Negatives taken from impressions have no availability bias, since platforms commonly show only available items. However, impressions cover only the items that were shown, while the retrieval stage of a recommender selects its short list from the whole catalog, including items never shown, such as new products. Retrieval models draw their training negatives from outside the impressions, commonly as in-batch negatives (i.e., the items chosen by other users in the same batch) without regard to availability \citep{yi2019sampling, wu2024effectiveness}, and they are evaluated on candidates beyond the items shown \citep{huang2020embedding, abdool2026applying}. Therefore, even on platforms that record impressions, our analysis applies to these negatives and candidates.

(ii) \emph{Exogenous availability.} Some studies account for availability, but such availability, to our knowledge, is exogenous. 
Examples include availability determined by release dates \citep{ji2023critical}, broadcast schedules \citep{chen2022weighing}, and fixed expiration dates \citep{borisyuk2017lijar}. 
In particular, \citet{ji2023critical} treat an item as available from its release onward. Since the provider sets the release date before any user can choose the item, this availability is exogenous. Their timeline protocol, which targets data leakage (i.e., the use of interactions that occur after a test instance), ranks for each test instance only the items released by that time.
Removing leakage leaves the availability bias in place, since an item that closed before a choice carries no information from after that choice.
\citet{rappaz2021liverec} design LiveRec for live streaming and treat a channel as available while it broadcasts. Since the streamer decides when to broadcast, independent of the viewers' choices, this availability is exogenous.
This line of work takes availability as given and does not consider demand-driven closure.

\subsection{Research Gap and Positioning\label{sec:research-gap}}

Few recommender studies account for demand-driven closure.
On DonorsChoose, \citet{song2022matching} estimate a structural model of returning donors and design a recommendation policy that maximizes total funding. They also note that treating unselected projects as rejections can mislead when a donor is unaware of most projects, and they model a latent awareness set. We study the same problem for unselected items that were already closed.
Several recommenders allocate limited stock across users, since items recommended to many users soon run out. They either take the preferences as estimated beforehand \citep{zhong2015stock} or learn them with a standard objective and add supply to the policy \citep{tanaka2026off} or to the training loss \citep{christakopoulou2017capacity}. None of them considers how logged closures bias these preferences.
Consequently, prior recommender studies have not characterized what a recommender learns when its candidate set ignores demand-driven closure, or the cost of this error. Our paper fills this research gap.

Our design draws on discrete choice theory. Choice models in marketing, economics, and operations recover the preferences behind choices, typically for a fixed set of products, and restrict each choice to the alternatives available to the decision maker. These alternatives are inferred as latent consideration sets \citep{shocker1991consideration, moe2006empirical, zhao2024direct}, drawn from observed availability that is independent of choices \citep{bruno2008structural}, or adjusted for products that sell out, since a stockout lowers the recorded sales of the sold-out product and raises those of its substitutes \citep{anupindi1998estimation, conlon2013demand, musalem2010structural}. When choices deplete availability, \citet{musalem2010structural} and \citet{lealvizcaino2026availability} quantify the bias of ignoring the depletion by simulation.

\begin{table}[htp]
\TABLE{Comparison with the literature.\label{tab:comparison}}{\small
\begin{tabular*}{\textwidth}{@{\extracolsep{\fill}} >{\raggedright\arraybackslash}p{0.32\textwidth} >{\raggedright\arraybackslash}p{0.17\textwidth} >{\raggedright\arraybackslash}p{0.13\textwidth} >{\raggedright\arraybackslash}p{0.16\textwidth} >{\raggedright\arraybackslash}p{0.12\textwidth} @{}}
\toprule
\textbf{Approach} & \textbf{Availability} & \textbf{How the bias is quantified} & \textbf{Guarantee of the correction} & \textbf{Evaluation candidates} \\
\midrule
\multicolumn{5}{@{}l}{\textit{Recommender systems}} \\
Most work, including negative sampling \citep{zhang2013dynamic} & ignored & --- & --- & whole catalog \\
\addlinespace
Timeline protocol \citep{ji2023critical} & exogenous (release times) & --- & --- & released items \\
\addlinespace
LiveRec \citep{rappaz2021liverec} & exogenous (broadcast times) & --- & --- & active set \\
\addlinespace
Capacity-constrained recommendation \citep{christakopoulou2017capacity} & demand-driven (assumed capacities) & --- & --- & whole catalog \\
\midrule
\multicolumn{5}{@{}l}{\textit{Choice models and demand estimation}} \\
Conditional logit \citep{mcfadden1974conditional} & exogenous (observed, taken as given) & --- & consistent, for observed choice sets & --- \\
\addlinespace
Demand estimation, exogenous availability \citep{bruno2008structural} & exogenous (retailer assortments) & empirical comparison & --- & --- \\
\addlinespace
Demand estimation, endogenous stockouts \citep{musalem2010structural} & demand-driven & simulation & verified in simulation & --- \\
\midrule
This paper & demand-driven & closed form & consistent, including demand closures & active set \\
\bottomrule
\end{tabular*}}{Note: A dash means that the approach does not address this aspect.}
\end{table}
 
\autoref{tab:comparison} compares our approach with selected existing approaches, where demand-driven availability is endogenous. The recommender approaches either take the candidate set as given or restrict it by release time or by availability, and they do not characterize the bias. The choice models characterize or correct the bias, study it under demand-driven availability by simulation, such as Bayesian estimation on simulated data \citep{musalem2010structural}, and have no evaluation stage. Our approach provides a closed-form characterization, a consistency guarantee, and evaluation over the active set under demand-driven availability.
 \section{Preliminaries and Theoretical Foundations\label{sec:theory}}

\subsection{Problem Formulation\label{sec:recommendation-as-choice}}

The platforms that we study share one catalog process, in which items are short-lived. An item enters the catalog, attracts demand for days or weeks, and closes permanently. An item closes when demand exhausts it, as with a filled job posting, a rented apartment, or a fully funded project. An item also closes when demand is too weak to keep it open. For example, an auction ends when no one bids before its countdown runs out, and a project expires when its goal is not reached by its deadline. Therefore, the closing time of an item depends on the demand that it received, and the choice sets of later users are an outcome of the choices of earlier users.

Formally, we write $\mathcal{S}$ for the \emph{whole catalog}, which is the set of all $K$ items ever posted, including those that have closed, and $\mathcal{A}_t \subseteq \mathcal{S}$ for the \emph{active set}, which contains the items that are posted by time $t$ and not closed before time $t$. The platform observes an interaction log $\{(u_n, c_n, t_n)\}_{n=1}^{N}$, where observation $n$ records that user $u_n$ chose item $c_n$ at time $t_n$ from the active set of that time, which we write $\mathcal{A}_n$. The log records only the chosen item, so the active set of each observation has to be reconstructed from the lifecycle records of the items. 
\autoref{sec:notation} summarizes the notation.
The recommendation task is to rank the items in the active set $\mathcal{A}_t$ for a user who arrives at a later time point $t$, so that the item that the user would choose is ranked at the top. To this end, the platform learns a model from the interaction log, and it evaluates the trained models on held-out interactions and selects one for deployment.

Following discrete choice theory \citep{mcfadden1974conditional, train2009}, we model each interaction as a choice under a conditional logit: each item $j$ has a true utility $v^0_j$, which is its appeal to the user, and the user chooses item $j$ from the active set $\mathcal{A}_n$ with probability $e^{v^0_j} / \sum_{k \in \mathcal{A}_n} e^{v^0_k}$.
The utilities can come from any model, such as a linear, neural, or graph-based model.
An estimator of the utilities scores each observed choice within a candidate set $\mathcal{C}_n$ and maximizes the conditional-logit log-likelihood over the $N$ observations,
\begin{equation}
\hat{\mathbf{v}} \;=\; \arg\max_{\mathbf{v}} \sum_{n=1}^{N} \Big[\, v_{c_n} \;-\; \log \sum_{k \in \mathcal{C}_n} e^{v_k} \Big],
\label{eq:estimator}
\end{equation}
with the utilities normalized to sum to zero, since choice data reveal only the differences between utilities. 
Intuitively, the estimator raises the utility of the chosen item and lowers the utilities of the other items in the candidate set, so an item that often appears in candidate sets without being chosen receives a low utility.

Given this formulation, the problem that we study in this paper is how to choose the candidate set $\mathcal{C}_n$ when the active set depends on the earlier choices. Specifically, we look for a candidate set under which (1) the estimated utilities $\hat{\mathbf{v}}$ converge to the true utilities $\mathbf{v}^0$ as the data grow; and (2) the accuracy measured in offline evaluation is the accuracy on the choice task that the recommender faces at deployment, in which every candidate is open. We compare two options for the candidate set, namely the whole catalog $\mathcal{S}$ and the active set $\mathcal{A}_n$.

The conditional logit stays correctly specified over a subset of the available alternatives that contains the chosen one \citep{crawford2021survey}, while over a superset, it is misspecified, since it then assigns a positive probability to items that could not be chosen. 
The active set is the largest such subset, and the whole catalog is a superset whenever some items have closed or are not yet posted.
Common recommender practice draws training negatives and evaluation candidates from the whole catalog $\mathcal{S}$ or a random subsample of $\mathcal{S}$. We call this practice the \emph{whole-catalog protocol}, and we call \autoref{eq:estimator} with $\mathcal{C}_n = \mathcal{S}$ the \emph{naive estimator}.

\subsection{Theoretical Characterization of the Availability Bias\label{sec:confound}}

When the candidate set of an observation contains items that were closed at the time of the choice, the estimator implicitly treats these unavailable alternatives as rejected ones, and we call this failure the \emph{rejection-unavailability confound}.
We state our results for one group of users who share the same utilities. We work in the \emph{endogenous-availability setting}, in which the active set at the time of each choice is fixed by what happened before it, including the earlier choices, so that closure may depend on demand in any way.
In this setting, the limit of the naive estimator depends on two quantities of each item $j$. Its \emph{exposure} $f_j$ is the long-run share of the group's observations in which $j$ is open, and its \emph{competition mass} $m_j$ is the harmonic mean of the denominator of the choice probability over those observations. Formally,
\begin{equation}
f_j := \lim_{N \to \infty} \frac{1}{N} \sum_{n=1}^{N} \mathds{1}\{j \in \mathcal{A}_n\} \quad \text{and} \quad
m_j := \lim_{N \to \infty} \frac{\sum_{n=1}^{N} \mathds{1}\{j \in \mathcal{A}_n\}}{\sum_{n=1}^{N} \mathds{1}\{j \in \mathcal{A}_n\} \big( \sum_{k \in \mathcal{A}_n} e^{v^0_k} \big)^{-1}}.
\label{eq:fm-def}
\end{equation}
The competition mass is large when $j$ faces many or strong rivals and small otherwise. The \emph{availability shift} of item $j$ is $b_j := \log(f_j / m_j)$, and the \emph{availability bias} of a pair of items $(j, k)$ is the difference of their shifts, $b_j - b_k$. We have the following result (see \autoref{sec:proof-confound} for the proof and its extensions).

\begin{proposition}[Rejection-Unavailability Confound]\label{prop:confound}
In the endogenous-availability setting, the naive estimator satisfies, almost surely as $N \to \infty$,
\begin{equation}
\hat{v}_j - \hat{v}_k \;\longrightarrow\; (v^0_j - v^0_k) \;+\; (b_j - b_k)
\label{eq:confound}
\end{equation}
for any two items $j$ and $k$. Therefore, the estimator is inconsistent whenever $b_j \neq b_k$, and it inverts the ranking of a pair with $v^0_j > v^0_k$ if and only if $v^0_j - v^0_k < b_k - b_j$.
\end{proposition}

\noindent\textbf{\autoref{prop:confound} in Plain Language.} A recommender that estimates item utilities over the whole catalog mixes two things for each item: its appeal and its availability. 
The availability shift of an item reflects how often it was open and how strong its rivals were while it was open.
Only the difference in this shift between two items, the availability bias, distorts their comparison. On a demand-depleted platform, the most attractive items tend to close first, receive low shifts, and obtain estimates below their true utilities. Such an item ranks below a less attractive one whenever its advantage in appeal is smaller than its disadvantage in availability.
Collecting more data does not correct this bias, since the shift reflects how items close, and a larger sample estimates the same shift with less noise.

Prior work quantified this bias by simulation \citep{musalem2010structural, lealvizcaino2026availability}, and our \autoref{prop:confound} gives it in closed form for any setting in which closures depend on earlier choices.
When availability is independent of the choices, the two parts of the shift (\autoref{eq:fm-def}) reduce to the two sources of the stockout bias described in the structural demand estimation literature \citep{bruno2008structural}.
Specifically, a low exposure reflects that the demand for an item is not recorded while the item is unavailable (censoring), and a low competition mass reflects the demand that an item gains from forced substitution while its rivals are closed \citep{conlon2013demand}.

\subsection{Implications: How the Availability Bias Affects Recommendations\label{sec:implications}}

We write $\rho$ for the covariance between the true utility of an item and its availability shift, and call it the \emph{demand-availability coupling},
\begin{equation}
\rho := \mathrm{Cov}_{j \in \mathcal{S}}\big(v^0_j,\, b_j\big).
\label{eq:coupling}
\end{equation}
A nonzero $\rho$ gives the bias a systematic direction, since availability is then an outcome of the same demand that is being estimated.
By \autoref{prop:confound}, the naive estimate of an item is its true utility plus its shift, up to a constant, so $\rho$ determines whether the naive estimates narrow or widen the differences between items.
On a demand-depleted platform, such as a crowdfunding site on which a project closes once it is fully funded, the most attractive items close first and receive the lowest shift ($\rho < 0$), so the naive estimates narrow the differences between attractive and unattractive items. When closure is sensitive enough to utility, the ranking inverts, and the platform would recommend a low-utility item that stays open ahead of a high-utility item that closes quickly.
On a demand-sustained platform, such as an auction site on which each bid extends an auction, the least attractive items close first and receive the lowest shift ($\rho > 0$), so the naive estimator understates the utility of these items and widens the differences, while it largely keeps the ranking.
Under schedule-driven closure with many items open together, the shift is nearly the same for all items, so $\rho \approx 0$, and the ranking is largely preserved.

A deployed recommender typically scores an item by its features, and for such a model, the bias also reaches the items that were never closed in the data. The model learns the shift as a property of the features that closed items share, so an open or newly posted item with these features receives a biased score. 
On a crowdfunding site, for example, donors favor the open projects that have already received donations, since earlier contributions carry information about the quality of a project \citep{yao2025revealed}, and the funded projects have received at least as many as the open projects. Since whole-catalog training treats the funded projects as rejected, the model gives the funding progress too little weight, or even a negative one, and it ranks an open project with many donations too low. 
 \section{Our Proposed Solution: The Active-Set Estimator\label{sec:estimator}}

\subsection{Design Requirements and the Active-Set Condition\label{sec:requirements}}

The confound derived in \autoref{sec:theory} places three requirements on a method that removes it. First, every training example must score its choice only among the items open at the time of the choice (R1), since, by \autoref{prop:confound}, the estimates remain biased at any sample size when the candidates include the closed items. 
Second, evaluation must rank the chosen item only among the items open at that time (R2), since every reported metric depends on the items in an evaluation group, and the platform selects its model by these metrics.
By \autoref{prop:eval}, closed items in an evaluation group, which compete with the chosen item as if the user had rejected them, change the measured accuracy by an amount that depends on the model, so they can change which model is selected.
Third, the method must work with any model that is trained by contrasting the chosen item with sampled negatives (R3), since the bias enters through the candidate set whatever the model, and model selection compares models of several families.

Together, R1 and R2 require what we call the \emph{active-set condition}: the candidate set $\mathcal{C}_n$ of every training example and every evaluation group contains only items of the active set at the time of the observation, $\mathcal{C}_n \subseteq \mathcal{A}_n$.
\autoref{fig:activeset} contrasts the resulting candidate set with the whole catalog for one choice.

\begin{figure}[htp]
\FIGURE
{\scalebox{0.88}{\definecolor{cgraph}{RGB}{56,78,134}    \definecolor{cfeat}{RGB}{182,101,35}    \definecolor{cbad}{RGB}{166,55,48}      \definecolor{cink}{RGB}{40,42,48}       \definecolor{cmut}{RGB}{118,120,126}    \begin{tikzpicture}[
  font=\sffamily\footnotesize, text=cink, x=1mm, y=1mm,
  openbar/.style={draw=cgraph!85, fill=cgraph!14, line width=0.7pt, rounded corners=1.5pt},
  closedbar/.style={draw=black!35, fill=black!6, line width=0.6pt, rounded corners=1.5pt},
  ghostbar/.style={draw=black!40, densely dashed, fill=none, line width=0.5pt, rounded corners=1.5pt},
  chosenbar/.style={draw=cfeat!95!black, fill=cfeat!22, rounded corners=1.5pt, line width=1.1pt},
  rowlab/.style={font=\sffamily\footnotesize\bfseries, text=cink!80, anchor=east},
  note/.style={font=\sffamily\scriptsize, text=cmut, anchor=west},
  rolenegative/.style={text=cgraph},
  roleabsent/.style={text=cmut},
  roleinvalid/.style={text=cbad, font=\sffamily\footnotesize\bfseries},
  rolechosen/.style={text=cfeat!85!black, font=\sffamily\footnotesize\bfseries},
  colhead/.style={align=center, anchor=south, font=\sffamily\footnotesize}
]
\def\tchoice{64}        \def\colA{118}     \def\colS{146}     \fill[cgraph!6, rounded corners=2pt] (\colA-12, -50) rectangle (\colA+12, -1);
\fill[cbad!5,   rounded corners=2pt] (\colS-15, -50) rectangle (\colS+15, -1);
\node[colhead] at (\colA, 0) {\textbf{Active set}\\[1pt] $\mathcal{C}_n \subseteq \mathcal{A}_n$};
\node[colhead] at (\colS, 0) {\textbf{Whole catalog}\\[1pt] $\mathcal{C}_n \subseteq \mathcal{S}$};
\fill[cgraph!7] (\tchoice-1.6, -50) rectangle (\tchoice+1.6, -1);
\draw[densely dashed, cgraph!70, line width=0.8pt] (\tchoice, -50) -- (\tchoice, -1);
\node[font=\sffamily\footnotesize\bfseries, text=cgraph, anchor=south] at (\tchoice, 0) {choice at $t$};
\node[rowlab] at (7, -6) {$P_1$};
\draw[closedbar] (9, -8) rectangle (28, -4);
\node[note] at (29, -6) {consumed by demand};
\node[roleabsent] at (\colA, -6) {---};
\node[roleinvalid] at (\colS, -6) {counted as rejected};
\node[rowlab] at (7, -14) {$P_2$};
\draw[openbar] (20, -16) rectangle (92, -12);
\node[rolenegative] at (\colA, -14) {negative};
\node[rolenegative] at (\colS, -14) {negative};
\node[rowlab] at (7, -22) {$P_3$};
\draw[closedbar] (14, -24) rectangle (46, -20);
\draw[ghostbar]  (46, -24) rectangle (84, -20);
\node[note] at (47, -22) {cut short};
\node[roleabsent] at (\colA, -22) {---};
\node[roleinvalid] at (\colS, -22) {counted as rejected};
\node[rowlab] at (7, -30) {$P_4$};
\draw[chosenbar] (30, -32) rectangle (96, -28);
\node[star, star points=5, fill=cfeat, draw=white, line width=0.5pt,
      minimum size=3.6mm, inner sep=0pt] at (\tchoice, -30) {};
\node[rolechosen] at (\colA, -30) {chosen};
\node[rolechosen] at (\colS, -30) {chosen};
\node[rowlab] at (7, -38) {$P_5$};
\draw[closedbar] (74, -40) rectangle (100, -36);
\node[roleabsent] at (\colA, -38) {---};
\node[roleinvalid] at (\colS, -38) {future item};
\node[rowlab] at (7, -46) {$P_6$};
\draw[openbar] (40, -48) rectangle (86, -44);
\node[rolenegative] at (\colA, -46) {negative};
\node[rolenegative] at (\colS, -46) {negative};
\draw[-{Stealth[length=2.4mm]}, cink!80, line width=0.8pt] (9, -53) -- (102, -53);
\node[note, anchor=south east] at (102, -52.6) {calendar time};
\node[note, anchor=north west] at (9, -54)
  {\tikz{\draw[openbar] (0,0) rectangle (3.5mm,2mm);} open at $t$\quad
   \tikz{\draw[closedbar] (0,0) rectangle (3.5mm,2mm);} not open at $t$\quad
   \tikz{\draw[ghostbar] (0,0) rectangle (3.5mm,2mm);} scheduled, not reached};
\end{tikzpicture}
 }}
{The active set and the whole catalog for one choice.\label{fig:activeset}}
{}
\end{figure}

\subsection{The Active-Set Estimator\label{sec:algorithm}}

We call \autoref{eq:estimator} with $\mathcal{C}_n = \mathcal{A}_n$, the active set of observation $n$, the \emph{active-set estimator}, and we use the same name for the four-step procedure of \autoref{alg:protocol}, which meets these requirements.
First, we construct the active set of each interaction from the lifecycle records of the items. Second, we train each model with negatives that are sampled only from the active set. Third, we evaluate the models on evaluation groups that are drawn from the active set as well. Fourth, we select the model to deploy by this evaluation.

\begin{algorithm}[htp]
\caption{The Active-Set Estimator}\label{alg:protocol}
\small
\begin{algorithmic}[1]
\Require Interaction log $\{(u_n, c_n, t_n)\}_{n=1}^{N}$, lifecycle records of every item, candidate models, number of negatives $M$
\State \textbf{Construction.} For every item, compute its closing time as the earliest time given by its closure rules. For every observation $n$, set the active set $\mathcal{A}_n$ to the items that are posted by $t_n$ and not yet closed before $t_n$.
\State \textbf{Training.} For every model and every training observation $n$, sample the negatives $D_n$ uniformly from the open rivals $\mathcal{A}_n \setminus \{c_n\}$, and minimize the loss of \autoref{eq:choice}.
\State \textbf{Evaluation.} For every held-out observation $n$, form the group $\{c_n\} \cup D_n$ with $M$ negatives $D_n$ sampled uniformly from $\mathcal{A}_n \setminus \{c_n\}$, rank its members by score, and compute the ranking metrics from the rank $r_n$ of the chosen item.
\State \textbf{Model selection.} Select the configuration of every model and the model to deploy by the metrics of the validation groups.
\end{algorithmic}
\end{algorithm}

The first two steps meet R1, since every training example scores its choice only among the items of the reconstructed active set. The last two steps meet R2, since every evaluation group, and therefore every metric that selects the model, comes from the same set. The steps meet R3 because they change only the candidates, so a practitioner adopts the estimator without changing the model, the loss, or the optimizer.

\subsection{Constructing the Active Set from Lifecycle Records\label{sec:reconstruction}}

Where an impression log records what each user was shown, the candidates can be drawn from the log, and the active-set condition then holds by construction. Most platforms, however, keep no such log, so we reconstruct the active set from lifecycle records and draw the candidates of training and evaluation from the reconstructed set. An item enters the active set at its posting time $s_j$, or at its first observed event where the platform logs no posting, and it leaves the active set when the first of its \emph{closure rules} applies. We consider three closure rules: (1) a schedule rule, which closes the item at its posted end $d_j$; (2) a capacity rule, which closes the item when the value committed to it reaches its capacity $g_j$, which on a unit-capacity item is the first interaction; and (3) a lapse rule, which closes the item once no event has arrived for a horizon $h_j$, which the platform may reset at every event, as with an auction countdown. Each rule depends only on the information available at the time when it applies, and the consistency guarantee of the estimator rests on this property, so the construction and its guarantee cover every platform that declares rules of this form.

The declared closure rules also indicate the sign of the demand-availability coupling before any model is trained.
A capacity rule first closes items that users want most, which is the demand-depleted case, while a lapse rule that resets at every event first closes items that users want least, which is the demand-sustained case. A schedule rule alone fixes the closing time before any demand arrives, so the covariance is close to zero. When a platform declares several rules, the sign depends on how many items each rule closes and on how far the utilities of those items are from the utilities of the open items.

\subsection{Training over the Active Set}

The training objective is the sampled conditional logit
\begin{equation}
\mathcal{L} = - \sum_{n} \log \frac{\exp\!\big(s(u_n, c_n)/\tau\big)}{\exp\!\big(s(u_n, c_n)/\tau\big) + \sum_{j \in D_n} \exp\!\big(s(u_n, j)/\tau\big)},
\label{eq:choice}
\end{equation}
summed over the training observations, where $s(u,j)$ is the score that any model assigns to user $u$ and item $j$, the negatives $D_n$ are sampled uniformly from the open rivals $\mathcal{A}_n \setminus \{c_n\}$, and $\tau$ is a temperature that scales the scores. The candidate set of the observation is $\mathcal{C}_n = \{c_n\} \cup D_n$.
\autoref{eq:choice} is the sampled form of the active-set estimator, with the score of a model in place of the utility of an item.

The objective has the same form as the InfoNCE loss of the self-supervised literature \citep{oord2018representation}, and minimizing \autoref{eq:choice} gives the maximum-likelihood estimator of the choice model over the sampled candidate set.
The pairwise loss \citep{rendle2009bpr}, with one negative, and the full softmax, with every candidate, are special cases of this objective, so the restriction applies to both losses.

\subsection{Evaluation and Model Selection over the Active Set}

We draw every evaluation group from the active set, as in training. For a held-out observation $n$, we form the evaluation group $\mathcal{C}_n = \{c_n\} \cup D_n$, with the negatives $D_n$ drawn from the open rivals, and rank its members by score, where the rank $r_n$ of the chosen item is one plus the number of negatives that score above $c_n$.

Both metrics that we report, namely the normalized discounted cumulative gain (NDCG@$k$) and the hit rate (HR@$k$), are functions of this rank alone. HR@$k$ is the share of test choices whose chosen item ranks among the top $k$, and NDCG@$k$ also gives more credit the higher the chosen item ranks. The reported metrics therefore describe how highly a model ranks the chosen item among a fixed number $M$ of items open at the time of the choice, which keeps the number of rivals the same for every choice, although the number of open items changes over time. Since every negative in $\mathcal{C}_n$ competes with the chosen item for rank, the measured number depends on the items in the group.
Choosing when to stop training (early stopping) and choosing the settings of a model (hyperparameter search) have the same dependence, since they use the same rank metrics on validation groups, so we draw the validation groups from the active set as well.

\subsection{Theoretical Properties of Our Solution\label{sec:properties}}

We establish two theoretical properties, which correspond to the two goals of \autoref{sec:recommendation-as-choice}. We prove the first, the consistency of the active-set estimator, in \autoref{sec:proof-consistency}, where we also extend it to sampled negatives, and we extend it to covariates in \autoref{sec:proof-covariates}. We prove the second, the distortion of evaluation over the whole catalog, together with its consequence for model selection, in \autoref{sec:proof-evaluation}.

\begin{proposition}[Consistency of the Active-Set Estimator]\label{prop:consistency}
In the endogenous-availability setting, suppose that every two items are linked by a chain of items that are open together with positive long-run frequency. Then, almost surely, the active-set estimator exists and is unique for all sufficiently large $N$, and $\hat{\mathbf{v}} \to \mathbf{v}^0$, regardless of how closure depends on past choices. The result also holds with a uniform sample of negatives from each active set, and with utilities that are a well-specified linear function of covariates that vary among the items open together.
\end{proposition}

\noindent\textbf{\autoref{prop:consistency} in Plain Language.} When each choice is compared only with the items that were open at that time, the recommender learns the true attractiveness of every item as the data grow, regardless of how strongly closure depends on demand. The only requirement is that items overlap in time, so that every item is compared with every other item, directly or through other items. The estimator applies the partial-likelihood principle of survival analysis \citep{cox1975partial}, where each choice is scored only within the items still open, as each event is scored only within the subjects still at risk. Its consistency follows from the counting-process theory of the Cox model, in which the set at risk may depend on past events \citep{andersen1982cox}.

\begin{proposition}[Evaluation Distortion under a Whole-Catalog Group]\label{prop:eval}
For a held-out observation $n$ and any model, let the active-set group and the whole-catalog group draw $M$ negatives uniformly from $\mathcal{A}_n \setminus \{c_n\}$ and from $\mathcal{S} \setminus \{c_n\}$, respectively. Let $\kappa_n$ be the closed share of the whole catalog $\mathcal{S} \setminus \{c_n\}$, where every item outside $\mathcal{A}_n$, including an item not yet posted, counts as closed, and let $P^{\mathrm{A}}_n$ and $P^{\mathrm{C}}_n$ be the fractions of the open rivals and of the closed items that the model places above $c_n$. Then, conditional on the history and the chosen item, (i) the expected ranks satisfy
\begin{equation}
\mathbb{E}\big[\, r^{\mathrm{naive}} \,\big] - \mathbb{E}\big[\, r^{\mathrm{active}} \,\big] \;=\; M\, \kappa_n \big( P^{\mathrm{C}}_n - P^{\mathrm{A}}_n \big),
\label{eq:eval-identity}
\end{equation}
with or without replacement, and (ii) with replacement, every metric that is nonincreasing in the rank has an expectation that is no higher under the whole-catalog group when $P^{\mathrm{C}}_n \geq P^{\mathrm{A}}_n$, and no lower when $P^{\mathrm{C}}_n \leq P^{\mathrm{A}}_n$.
\end{proposition}

\noindent\textbf{\autoref{prop:eval} in Plain Language.} When the candidates of evaluation come from the whole catalog, the measured accuracy of a model changes by an amount that depends on two things, namely how large the closed share of the whole catalog is and how the model rates the closed items relative to the open ones. A model that estimates utility well ranks the closed items of a demand-depleted platform high, since those items were attractive, so its measured accuracy falls, while on a demand-sustained platform, where the closed items are the unattractive ones, its measured accuracy rises. Since this change differs across models, it can also reverse the order of two models, as we show in \autoref{sec:proof-evaluation}.

\subsection{Validation with a Simulation Study\label{sec:simulation}}

\begin{figure}[htp]
\FIGURE{
\includegraphics[width=0.85\linewidth]{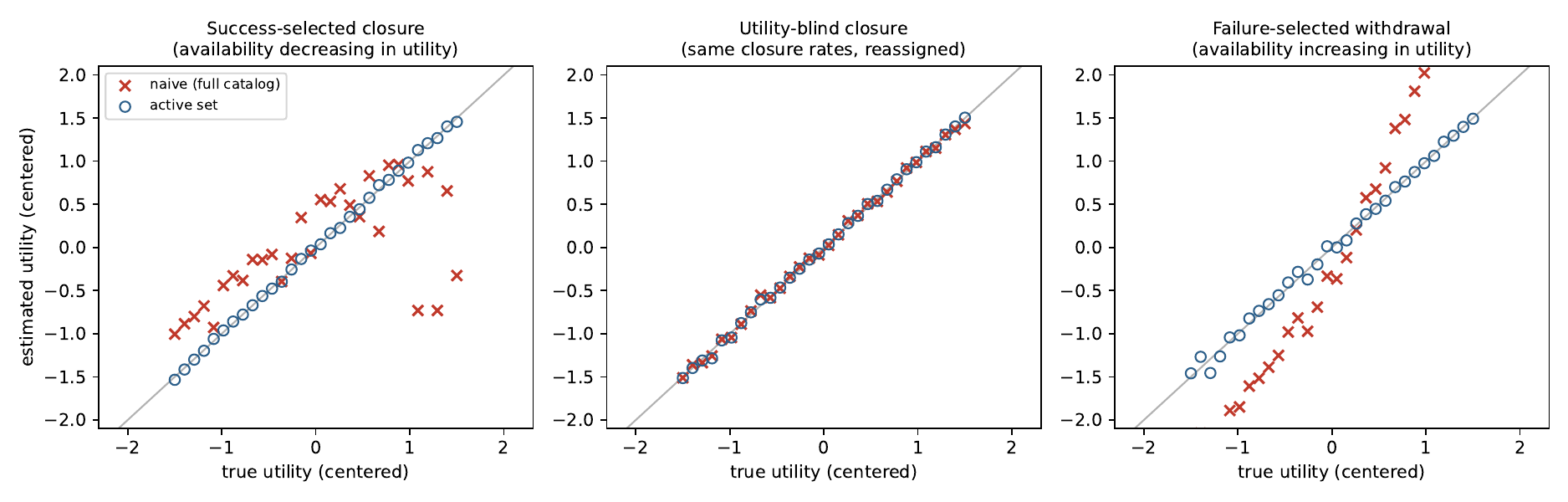}
}
{Naive and active-set estimates of the utilities under three closure regimes.\label{fig:simprop1}}
{Estimates from one seed, centered. \autoref{sec:simulation-study} provides the simulation protocol and further checks.
}
\end{figure}

To verify \autoref{prop:confound} and \autoref{prop:consistency} in a controlled setting, in which the true utilities are known, we simulate a catalog of $30$ items and sequential choosers under three \emph{closure regimes}: (1) success-selected closure, in which an item closes once its choices reach its capacity, which is demand-depleted ($\rho < 0$); (2) utility-blind closure, in which closure times are assigned to items at random, with a covariance close to zero ($\rho \approx 0$); and (3) failure-selected closure, in which an item is withdrawn after a long run of arrivals that do not choose it, which is demand-sustained ($\rho > 0$).
We fit the naive estimator and the active-set estimator to the same simulated choices, and \autoref{fig:simprop1} plots each estimate versus the true utility, with one panel per regime, so an estimator that recovers the true utilities places every item on the diagonal. \autoref{sec:simulation-study} provides the design of the simulation.

We find that the naive estimator is biased in the direction that \autoref{prop:confound} predicts whenever closure depends on utility. Under success-selected closure (left panel), the naive estimates are flatter than the diagonal, with a fitted slope of $.52$, and several of the best items fall below items of medium utility. The reason is that the items that demand closes quickly spend much of the time closed, and the naive estimator counts every closed period as a rejection. As a result, a median of $84$ of the $435$ item pairs across five seeds are inverted, and most of them are pairs that the limit itself inverts, so more data would not remove these inversions.
Under utility-blind closure (middle panel), the naive estimates lie on the diagonal (slope $.99$, at most one inversion), so unavailability that is unrelated to utility leaves only a small bias.
Under failure-selected closure (right panel), the naive estimates are steeper than the diagonal (slope $1.93$) and keep nearly every ordering, since the worst items are withdrawn most often, so their closed periods count as rejections and lower their estimates further.

The active-set estimator, meanwhile, recovers the true utilities in all three closure regimes, as \autoref{prop:consistency} predicts, and it also does so with $1$ and $5$ sampled negatives and with a linear utility class, as reported in \autoref{sec:simulation-checks}.
Therefore, we confirm in the simulation both the bias of the naive estimator and the consistency of the active-set estimator.

\subsection{Summary of Our Proposed Solution and Its Technical Novelty\label{sec:solution-summary}}

To summarize, our solution is the active-set estimator, which applies the active set in training and in evaluation, including the selection of the model to deploy, and it has the following three advantages. First, it removes the availability bias with a guarantee, since the estimated utilities converge to the true utilities regardless of how closure depends on demand. Second, it applies to any model that is trained with sampled negatives, since it changes only the candidates. Third, it needs only the lifecycle records that platforms already keep, without an impression log, an arrival model, propensity weights, or an imputation of the censored demand. 

In terms of technical novelty, our solution differs from the existing approaches in three aspects. First, the recommender approaches that restrict candidates to available items treat availability as exogenous \citep{rappaz2021liverec}, while our solution allows demand to determine availability, and we obtain its consistency guarantee by connecting negative sampling in recommender systems with the partial-likelihood theory of survival analysis \citep{cox1975partial, andersen1982cox}. Although demand selects which items stay open, the active set of each choice is fixed by the history before that choice, so scoring each choice over its active set keeps the likelihood valid. Second, demand estimation with stockouts corrects the choice set of a structural demand model for a given set of products \citep{bruno2008structural, conlon2013demand}, while our solution works with sampled negatives and with any model, so that it extends to new users and new items. Third, negative samplers act within a candidate set that is taken as given \citep{zhang2013dynamic}, while our solution acts on the candidate set itself, and it applies the same correction to training and evaluation. To our knowledge, it is the first approach that removes the availability bias in both training and evaluation with a consistency guarantee under endogenous availability.
 \section{Experimental Design\label{sec:datasets-design}}

After establishing the theoretical properties of our solution, we evaluate it empirically on three platforms on which demand determines when an item closes.
We design the experiments to answer four questions: (1) how much whole-catalog evaluation changes the measured accuracy of a method, and whether the change has the direction that \autoref{prop:eval} predicts; (2) how much accuracy a method loses when it is trained on the whole catalog, which is the bias of \autoref{prop:confound}; (3) whether these changes come from the closed items in the candidate set, as the theory describes; and (4) what the bias costs a platform that selects its model for deployment.
DonorsChoose is the primary platform, while Mercari and Swoopo test the boundary conditions of the theory, since the three platforms differ in how demand affects availability.

\subsection{Datasets and Model-Free Evidence\label{sec:datasets}}

For each platform, we describe its mechanism, the reason it suits our study, and the sample that we use, while \autoref{sec:datasets-features} provides the processing and descriptive details.

\paragraph{DonorsChoose.}
The primary dataset comes from DonorsChoose.org, a U.S.\ education-crowdfunding platform, where public-school teachers post classroom projects, each with a free-text essay, a dollar goal, and a fundraising window of roughly four months.
A project closes at the earlier of its scheduled deadline and the moment its accumulated gifts reach its goal. The platform suits our study, since its log records both demand-caused and schedule-caused closures, and since its release contains the lifecycle records of every project, from which we reconstruct the active set.
We use the 2018 release \citep{donorschoose2018}, which spans January 2013 to April 2018, and we define a choice event as a donor's first donation to a project. In total, the sample contains $3.96$M choice events by $2.00$M donors in a catalog of $1.11$M projects.

\paragraph{Mercari.}
MerRec is the public release of the log of Mercari's U.S.\ consumer-to-consumer marketplace \citep{li2024merrec}, which contains sessionized shopping events by over $5$M users on over $80$M single-unit listings across six months of 2023 (May to October).
A purchase closes its listing, so a sale is a demand-caused closure, and the choice set of a purchase is the set of listings still on offer. The platform suits our study as a second demand-depleted platform on which most listings are still open, so the theory predicts a small bias.
To keep the computation tractable, we analyze a subsample of the release, which contains $347{,}626$ purchases of July and August 2023 by $227{,}590$ buyers, over a catalog of $6.79$M listings.

\paragraph{Swoopo.}
Swoopo was a pay-to-bid auction site for new consumer electronics, where every bid costs a fee, raises the price by a fixed increment, and extends the auction countdown, and an auction ends when no one bids before the end of the countdown. The choice set of a bid is the set of auctions still running.
The platform suits our study as a demand-sustained platform, since availability is created by demand and ends when demand stops, which is the opposite of the selection on DonorsChoose and Mercari.
We use a public release that provides the complete bid stream of $7{,}353$ auctions that ran between October 1 and December 12, 2009 \citep{byers2010information}, and we define a choice event as a bidder's first bid in an auction. The sample contains $247{,}005$ choice events by $59{,}995$ bidders.

\paragraph{Model-free evidence of endogenous availability.} 

\begin{figure}[htp]
\FIGURE{\includegraphics[width=0.85\linewidth]{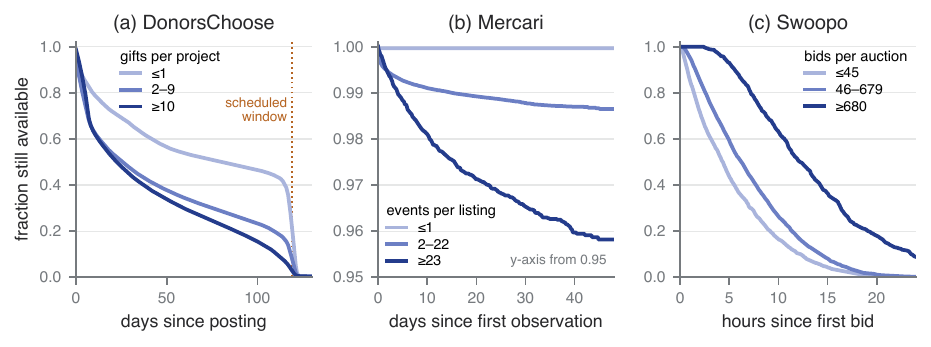}}
{Demand and availability on each platform.\label{fig:demand-selection}}
{Kaplan-Meier fraction of items still available by time since entering the catalog, for the bottom quarter, the middle, and the top tenth of items by logged interactions. Items still open at the end of the validation window are censored.
}
\end{figure}

Before fitting any model, we examine whether the availability of an item depends on its demand on the three platforms.
\autoref{fig:demand-selection} shows the relation between demand and availability on each platform, where we observe that, on DonorsChoose, the projects with the most gifts close soonest, and the projects with the fewest gifts stay open until they expire at the end of the scheduled window. On Mercari, sales close few listings within seven weeks, but the ordering is the same as on DonorsChoose, since the listings in the top tenth by events are the ones that sell, while the listings seen once rarely find a buyer. On Swoopo, the auctions with the most bids stay open longest, since each bid extends the countdown.

The share of the whole catalog that is unavailable at a choice also differs across the platforms, since it is $94.6\%$ on DonorsChoose, $15.0\%$ on Mercari, and $99.4\%$ on Swoopo, averaged over the validation events.
Therefore, availability depends on demand on all three platforms, in opposite directions on the demand-depleted and the demand-sustained platforms, and most of the whole-catalog candidates are unavailable on DonorsChoose and Swoopo.

\subsection{Compared Methods and Evaluation Protocols\label{sec:experimental-design}}

\paragraph{Compared methods.}

We compare two no-learning benchmarks and four learned methods. The two benchmarks are fixed rules, where Random ranks candidates at random and does not depend on the protocol, and Popularity ranks a candidate by the interactions that it received before the time $t$ of the choice.
LightGBM \citep{ke2017lightgbm} and FinalMLP \citep{mao2023finalmlp} score the features of a user-item pair.
PinSage \citep{ying2018graph} is a graph model that was deployed for recommendation on a graph of three billion nodes.
LiveRec \citep{rappaz2021liverec} is a sequence model for live streaming, and it is the only compared method whose original design ranks items within a time-varying availability set.
We describe how each method works and the measures that we take to ensure a fair comparison in \autoref{sec:technical-details}.

\paragraph{Training and evaluation protocols.}
We compare the methods in one cell of a larger design.
Our experiments vary two protocol factors, namely where training draws its negatives and where evaluation draws its candidates, each from the active set or the whole catalog, and \autoref{tab:protocol-design} presents the four resulting cells.
In the \emph{no-distortion} cell, both stages use the active set, so this cell is the correct protocol. In the \emph{evaluation-distortion} cell, only the evaluation draws from the whole catalog, and in the \emph{training-distortion} cell, only the training does, while the \emph{end-to-end distortion} cell combines the two. The other tables label the four cells Correct, Eval., Train., and Both. 

\begin{table}[htp]
\TABLE{The four cells of the protocol design.\label{tab:protocol-design}}{
\begin{tabular*}{\textwidth}{l@{\extracolsep{\fill}} ll @{}}
\toprule
& \multicolumn{2}{c}{\textbf{Evaluation candidates}} \\
\cmidrule{2-3}
\textbf{Training negatives} & Active set & Whole catalog \\
\midrule
Active set & 
\makecell[lt]{No distortion (Correct)\\ (method comparison, \autoref{sec:method-comparison})} & 
\makecell[lt]{Evaluation distortion (Eval.)\\ (evaluation effect, \autoref{sec:protocol-distortion})} \\
\addlinespace
Whole catalog & 
\makecell[lt]{Training distortion (Train.)\\ (estimation effect, \autoref{sec:training-distortion})} & 
\makecell[lt]{End-to-end distortion (Both)\\ (combined effect, \autoref{sec:training-distortion})} \\
\bottomrule
\end{tabular*}}{Note: Each cell gives its name, its short label in the other tables, the effect it measures, and the section that reports it.}
\end{table}
 
In our data, whole-catalog training draws its negatives from the items posted within the fitted data (the training and validation windows in the final fit), and whole-catalog evaluation draws its candidates from every item in the data, including the items posted after the choice, as is common practice \citep{krichene2020sampled, ji2023critical}. As a robustness check, we also use the \emph{as-of-$t$ catalog}, in which both stages draw from the items posted by the time $t$ of the interaction, with closure ignored, so its only unavailable candidates are closed items.

\paragraph{Evaluation metrics.}
Evaluation is a ranking task. For each held-out choice event, we form a fixed evaluation group, namely the chosen item plus $99$ negatives drawn from the active set, and every method ranks the same candidates.
On Swoopo, a bid in the test window has a median of $17$ other running auctions, so a group contains the chosen auction and nine running auctions.
We report NDCG@$10$ as the primary metric, and the hit rate at the same cutoff as a check in \autoref{sec:additional-results}.
On Swoopo, a cutoff of $10$ would span the whole group, so we report NDCG@$5$.
On DonorsChoose, we also report the share of donation dollars captured by the top ten recommendations of each evaluation group, which is the hit rate at ten with each group weighted by the donor's total gifts to the project.
We fit every learned method with five seeds and report the mean, with the standard deviation across seeds reported in table notes. We state the direction of a change only when its resampling interval excludes zero and the five seeds agree in sign.
\autoref{sec:technical-details} provides every formula and the resampling procedure.

\subsection{Theoretical Predictions\label{sec:predictions}}

The platforms differ in how demand relates to the availability of an item, and together they cover the full range of cases distinguished by the theory.
\autoref{tab:closure-rules} lists, for each cause of closing on each platform,
whether it closes items of high or low utility, its prevalence, and the predicted direction of the change under whole-catalog evaluation, by cause and for the platform overall.
A capacity rule closes the items that users favor, namely the funded projects on DonorsChoose and the sold listings on Mercari, so we expect a model to rate these closed items above the open rivals, and \autoref{prop:eval} then predicts a downward bias. A deadline on the projects that funding left open, a lapse, or a countdown closes the items that users did not choose, namely the expired projects, the listings that lapse after $60$ days without an observed event, and the auctions on which bidding stopped, so we expect a model to rate these closed items below the open rivals, only slightly so for the inferred lapse on Mercari, and \autoref{prop:eval} then predicts an upward bias. DonorsChoose and Mercari each have both kinds of closure, which allows us to compare the two causes directly.

\begin{table}[htp]
\TABLE{Causes of closing and the predicted direction of the evaluation change on each platform.\label{tab:closure-rules}}{
\setlength{\tabcolsep}{4pt}
\begin{tabular*}{\textwidth}{l@{\extracolsep{\fill}} l l r l l @{}}
\toprule
\textbf{Platform}             & \textbf{Cause of closing} & \textbf{Closed items} & \textbf{Prevalence} & \textbf{Direction by cause} & \textbf{Overall direction} \\
\midrule
\multirow{2}{*}{DonorsChoose} & funded                    & high utility      & $61.1\%$            & downward $\downarrow$       & \multirow{2}{*}{downward $\downarrow$} \\
                              & expired                   & low utility       & $18.5\%$            & upward $\uparrow$           & \\
\addlinespace
\multirow{2}{*}{Mercari}      & sold                      & high utility      & $1.0\%$             & downward $\downarrow$       & \multirow{2}{*}{downward $\downarrow$, small} \\
                              & lapsed (inferred)         & low utility       & $10.0\%$            & upward $\uparrow$, weak     & \\
\addlinespace
Swoopo                        & bidding stopped           & low utility       & $92.7\%$            & upward $\uparrow$           & upward $\uparrow$ \\
\bottomrule
\end{tabular*}}{Note: Prevalence is the share of the whole catalog closed by the cause, averaged over the validation events. Mercari records no listing status, so a lapse is inferred after $60$ days without an observed event. Items not yet posted are $15.0\%$, $4.0\%$, and $6.7\%$ of the whole catalog on the three platforms.}
\end{table}
 
The last column of the table shows the direction that we predict for the whole catalog of each platform, where each cause is weighted by its prevalence and by how far a model places its closed items from the open rivals. On DonorsChoose, the funded projects are three times as prevalent as the expired ones, so we predict a downward bias overall. On Mercari, we expect a model to rate the lapsed listings much like the many listings still open and the sold listings far higher, so we predict a downward bias that is small, since $85\%$ of the whole catalog is still open. On Swoopo, the single cause gives an upward bias.
The items not yet posted are unselected by any closure rule, while the open rivals are the items that the rules have left open, so we expect the unposted items to add to the overall direction of each platform.
We obtain these directions from the closure rules and the prevalence of each cause, without any fitted model, and we check them for every method in the experiments.

These directions are for models without state features. With such features, a model sees a closed item at its final values, such as a goal raised in full, and rates it high, so by \autoref{prop:eval}, we expect a larger and downward change.
Popularity and PinSage also use the accumulated interactions of an item, as a score or through the graph, so on Swoopo, where an ended auction has its complete count of bidders, we expect a downward change for both.
For whole-catalog training, \autoref{prop:confound} implies a loss of accuracy under either sign of the coupling, which we expect to be small without state features and, with them, large only where open items reach the final values of closed ones, as with a count of bidders.
 \section{Experimental Results\label{sec:results}}

\subsection{Method Comparison under the Correct Protocol\label{sec:method-comparison}}
To establish the correctly measured value of every method, with which the other three cells are compared, we first compare the methods in the no-distortion (Correct) cell of the protocol design.
\autoref{tab:distortion-replication} reports the results, where the Correct column of each platform shows the comparison at the primary cutoff, and the three columns next to it (Eval., Train., and Both) show the relative change in the other three cells, while \autoref{sec:additional-results} reports the raw values and the hit rate.

\begin{table}[htp]
\TABLE{Protocol distortion on the three platforms.\label{tab:distortion-replication}}{\setlength{\tabcolsep}{3pt}\small
\begin{tabular*}{\textwidth}{l@{\extracolsep{\fill}} rrrr @{\hskip 14pt} rrrr @{\hskip 14pt} rrrr @{}}
\toprule
& \multicolumn{4}{c}{\textbf{DonorsChoose}} & \multicolumn{4}{c}{\textbf{Mercari}} & \multicolumn{4}{c}{\textbf{Swoopo}} \\
\cmidrule(r){2-5}\cmidrule(r){6-9}\cmidrule{10-13}
\textbf{Method} & Correct & Eval. & Train. & Both  & Correct & Eval. & Train. & Both  & Correct & Eval. & Train. & Both \\
\midrule
Random          & $.045$  & $0$   & $0$    & $0$   & $.045$  & $0$   & $0$    & $0$   & $.295$  & $0$   & $0$    & $0$ \\
Popularity      & $.206$  & $-59$ & $0$    & $-59$ & $.045$  & $-19$ & $0$    & $-19$ & $.740$  & $-53$ & $0$    & $-53$ \\
\addlinespace
LightGBM        & $.689$  & $-2$  & $-1$   & $-1$  & $.367$  & $-1$  & $0$    & $-1$  & $.539$  & $+11$ & $-2$   & $+20$ \\
FinalMLP        & $.687$  & $-1$  & $-1$   & $-1$  & $.379$  & $-1$  & $0$    & $-2$  & $.540$  & $+17$ & $-3$   & $+19$ \\
PinSage & $.648$ & $-6$ & $-10$ & $+3$ & $.354$ & $-1$ & $0$ & $0$ & $.725$ & $-21$ & $-63$ & $+19$ \\
LiveRec         & $.691$  & $-1$  & $-2$   & $0$   & $.417$  & $-1$  & $0$    & $-1$  & $.563$  & $+14$ & $-5$   & $+20$ \\
\bottomrule
\end{tabular*}}{Note: Correct is NDCG@10 (NDCG@5 on Swoopo), and the other columns are relative changes (in percent) in the cells of \autoref{tab:protocol-design}, for the models without state features. Means over five seeds, with a standard deviation of at most $.004$ for Correct and $1.4$ percentage points for the changes, except for PinSage on Swoopo ($.019$ and $7.8$ points).}
\end{table}
 
We find that the leading method differs across the platforms. On DonorsChoose, LiveRec, LightGBM, and FinalMLP reach nearly the same NDCG, $.691$, $.689$, and $.687$, while the graph method PinSage reaches only $.648$, since interactions are sparse per donor and every test project is new, so the interaction record alone contains too little information for a graph encoder.
On Mercari, the sequence model LiveRec leads with $.417$, and on Swoopo, Popularity has the highest mean, $.740$, since it scores an auction by its count of earlier bidders, which the learned methods in this comparison do not receive as a feature.
Therefore, no single method is the most accurate on every platform, and we use these correct values as the reference for the other three cells.

\subsection{Effect of Whole-Catalog Evaluation\label{sec:protocol-distortion}}

To answer the first question, we evaluated the models that were trained under the correct protocol on candidates from the whole catalog, which is the Eval.\ column of \autoref{tab:distortion-replication}.
We find that the direction of the change follows the demand-availability coupling of each platform. On DonorsChoose, the change is downward for every method other than Random, where Popularity loses $59\%$ of its correct value and the learned methods lose $1\%$ to $6\%$. On Mercari, the four learned methods decline by only $1\%$, since the whole catalog is mostly open. Because the change is larger on DonorsChoose, where most of the whole catalog has closed, than on Mercari, this result also suggests why the bias has received little attention in domains with persistent catalogs, where the share of closed items is smaller still. On Swoopo, the change is upward for LightGBM, FinalMLP, and LiveRec, by $11\%$ to $17\%$, since the auctions that have ended are the ones on which bidding stopped, and a model that rates them below the open rivals ranks the chosen item higher.
Popularity and PinSage fall on Swoopo, by $53\%$ and $21\%$, as predicted for the two methods that use the count of earlier bidders of an auction, as a score or through the graph, since an ended auction has its complete count.
Therefore, whole-catalog evaluation misstates the accuracy of the methods in the direction that \autoref{prop:eval} predicts, and evaluation over the active set removes this error.

\subsection{Effect of Whole-Catalog Training\label{sec:training-distortion}}

To answer the second question, we trained each learned method with negatives drawn uniformly from the whole catalog, as in common practice, while we kept its tuned configuration unchanged and evaluated it on the active-set groups.
We find that the learned methods lose between $0\%$ and $5\%$ of their correct value on the three platforms, except PinSage, which loses $10\%$ on DonorsChoose and $63\%$ on Swoopo.
The cost is small, as expected for features that are fixed when an item is posted, while the cost is larger for models whose inputs show the state of an item, which on Swoopo include the graph of PinSage.

When both stages use the whole catalog, which is the end-to-end distortion (Both) cell, the two violations combine, and we find that the pipeline can overstate the accuracy of models that are trained on the wrong candidates. On DonorsChoose and Mercari, the reported values of the learned methods are within $3\%$ of the correct ones. On Swoopo, the pipeline overstates accuracy by about a fifth for every learned method, including PinSage, whose naively trained model loses $63\%$ of the correct value.
Therefore, training over the active set avoids a loss of up to $63\%$ of accuracy, and this loss stays hidden when evaluation uses the whole catalog as well.

\subsection{Tests of the Mechanism\label{sec:mechanism}}

To answer the third question, we recall that the theory explains the changes on the three platforms by the items in the whole catalog that were closed at the time of the choice. The share of those items determines the size of the error, and how highly the model rates them determines its direction.
We test this explanation in two ways: with the cause of closing, which tests the direction, and with the prevalence and strength of the closed items, which tests the size.

\paragraph{Direction: test by cause of closing.}\label{sec:closure-cause}
In the test by cause of closing, we ask whether the direction of the distortion follows the reason a candidate became unavailable.
Full funding closes projects that donors favored, and deadline expiry closes projects that donors did not choose, so the cause of closing sorts unavailable candidates by the same quantity that models estimate, namely the utility of a project to donors. We scored the same trained models again on the same test interactions under two further candidate sets, namely the funded-only set, which draws all $99$ negatives from funded-closed projects, and the expired-only set, which draws them from expired projects.
By \autoref{prop:eval}, a model that estimates utility well ranks funded-closed negatives high and expired negatives low, so its reported number should fall below the correct value under funded-only sets and rise above it under expired-only sets.

\begin{table}[htp]
\TABLE{Changes in the reported accuracy by cause of closing.\label{tab:closure-cause}}{\small
\begin{tabular*}{\textwidth}{l@{\extracolsep{\fill}} rrr rrr rr @{}}
\toprule
& \multicolumn{3}{c}{\textbf{DonorsChoose}} & \multicolumn{3}{c}{\textbf{Mercari}} & \multicolumn{2}{c}{\textbf{Swoopo}} \\
\cmidrule(r){2-4}\cmidrule(r){5-7}\cmidrule{8-9}
\textbf{Method} & Correct & Funded & Expired & Correct & Sold & Lapsed & Correct & Ended \\
\midrule
Random     & $.045$    & $0.0$     & $0.0$     & $.045$    & $0.0$     & $0.0$     & $.295$       & $0.0$ \\
Popularity & $.206$    & $-69.7$   & $-2.6$    & $.045$    & $-100.0$  & $0.0$     & $.740$       & $-55.3$ \\
\addlinespace
LightGBM   & $.689$    & $-3.1$    & $+3.3$    & $.367$    & $-25.9$   & $-3.4$    & $.539$       & $+11.9$ \\
FinalMLP   & $.687$    & $-1.7$    & $+3.2$    & $.379$    & $-25.5$   & $-3.1$    & $.540$       & $+17.7$ \\
PinSage    & $.648$ & $-8.8$ & $+9.4$ & $.354$ & $-29.2$ & $-3.4$ & $.725$ & $-23.3$ \\
LiveRec    & $.691$    & $-1.6$    & $+3.1$    & $.417$    & $-21.7$   & $-2.2$    & $.563$       & $+14.9$ \\
\bottomrule
\end{tabular*}}{Note: Correct is NDCG@10 (NDCG@5 on Swoopo), and the other columns are relative changes (in percent) when every negative was closed by the named cause. Means over five seeds, with a standard deviation of at most $2.0$ percentage points for the changes, except for PinSage on Swoopo ($7.9$ points).}
\end{table}
 
\autoref{tab:closure-cause} reports the results, where we observe that both signs appear on DonorsChoose. Under funded-only sets, every method that estimates utility declines, Popularity by $70\%$, PinSage by $9\%$, and LightGBM, FinalMLP, and LiveRec by $2\%$ to $3\%$. Under expired-only sets, LightGBM, FinalMLP, and LiveRec increase by $3\%$, and PinSage by $9\%$, while Popularity declines slightly, since its score is a count of past donations, which is an imperfect proxy for utility.

On the other two platforms, we find that the changes of the learned methods match our predictions with one exception.
On Swoopo, the set of ended auctions raises the reported value of LightGBM, FinalMLP, and LiveRec by $12\%$ to $18\%$, in line with the closure rule. The same set lowers the reported value of PinSage by $23\%$, as we expected for a method that rates
ended auctions above open ones through the bidders in its graph.
On Mercari, the set of sold listings lowers the reported values of the four learned methods by $22\%$ to $29\%$, as predicted. The exception is the set of lapsed listings, which lowers these values by $2\%$ to $3\%$, where we predicted a small rise.
The decrease is much smaller than under the sold listings. 
In summary, on all three platforms, the direction of the bias follows how the models rate the closed negatives, in line with \autoref{prop:eval}. 
With the two causes on DonorsChoose, we also establish the mechanism within a single dataset, consistent with the closure regimes of the controlled simulation in \autoref{sec:simulation}.

\paragraph{Size: prevalence times strength.} To test whether the theory also predicts the size of the distortion, we use \autoref{prop:eval}, which expresses the expected change in the rank of the chosen item through two factors of each group of closed items, namely its share of the whole catalog (prevalence) and how much more often the model places its items above the chosen item than the open rivals (strength).
We measured both factors on the validation window and compared the change that they predict with the change observed on the test window, as reported in \autoref{sec:additional-results}.
We find that the predicted change has the sign of the observed change for every method on every platform, and the predicted size is within about a quarter of the observed size in $12$ of the $15$ comparisons of method and platform.
Therefore, the prevalence and strength, which we measured before the test window, largely predict both the direction and size of the distortion.

\subsection{The Role of State Features\label{sec:state-inputs}}

How highly a model rates closed candidates depends on its features, and some features show the state of an item at the time of the choice. On DonorsChoose, they are the share of the goal raised, the time since posting, and the time to the deadline of a project, while on Swoopo, the only such feature is the count of earlier bidders of an auction. 
To examine how these features affect the distortion, we added them to every learned method on DonorsChoose and Swoopo, each with its own configuration search, and repeated the experiments, as reported in \autoref{tab:state-inputs}.

\begin{table}[htp]
\TABLE{Protocol distortion for the models with state features.\label{tab:state-inputs}}{\setlength{\tabcolsep}{4pt}\small
\begin{tabular*}{\textwidth}{l@{\extracolsep{\fill}} rrrrrr rrrrr @{}}
\toprule
& \multicolumn{6}{c}{\textbf{DonorsChoose}} & \multicolumn{5}{c}{\textbf{Swoopo}} \\
\cmidrule(r){2-5}\cmidrule(r){6-7}\cmidrule(lr){8-11}\cmidrule{12-12}
\textbf{Method} & Correct & Eval. & Train. & Both  & Funded & Expired & Correct & Eval. & Train. & Both  & Ended \\
\midrule
Random          & $.045$  & $0$   & $0$    & $0$   & $0$    & $0$     & $.295$  & $0$   & $0$    & $0$   & $0$ \\
Popularity      & $.206$  & $-59$ & $0$    & $-59$ & $-70$  & $-3$    & $.740$  & $-53$ & $0$    & $-53$ & $-55$ \\
\addlinespace
LightGBM        & $.799$  & $-44$ & $-5$   & $+18$ & $-22$  & $+8$    & $.828$  & $-49$ & $-58$  & $+3$  & $-50$ \\
FinalMLP        & $.798$  & $-89$ & $-5$   & $+18$ & $-16$  & $+14$   & $.825$  & $-48$ & $-52$  & $+1$  & $-50$ \\
PinSage & $.771$ & $-65$ & $-14$ & $+21$ & $-33$ & $+1$ & $.815$ & $-36$ & $-34$ & $+14$ & $-37$ \\
LiveRec         & $.788$  & $-38$ & $-6$   & $+17$ & $-25$  & $-12$   & $.827$  & $-40$ & $-59$  & $-1$  & $-42$ \\
\bottomrule
\end{tabular*}}{Note: Layout as in \autoref{tab:distortion-replication} and \autoref{tab:closure-cause}, for the models with state features. Means over five seeds, with a standard deviation of at most $.004$ for Correct and $8.0$ percentage points for the changes, except for PinSage under Eval.\ on DonorsChoose ($12.7$ points).}
\end{table}
 
We find that the state features raise accuracy under the correct protocol, from $.689$ in the main results to $.799$ for LightGBM on DonorsChoose and from $.539$ to $.828$ on Swoopo, and they also enlarge the change under whole-catalog evaluation. On DonorsChoose, the direction stays downward, while the size grows from $2\%$ to $44\%$ for LightGBM, from $1\%$ to $38\%$ for LiveRec, and from $6\%$ to $65\%$ for PinSage. On Swoopo, the direction reverses, as whole-catalog evaluation raises the reported value of LightGBM by $11\%$ without the count and lowers it by $49\%$ with the count, and with the count, it also lowers the reported values of FinalMLP, LiveRec, and PinSage by $36\%$ to $48\%$.
The models with the count thus change as Popularity does, since an ended auction has the largest count.
The largest change, $89\%$ for FinalMLP on DonorsChoose, comes mostly from projects not yet posted at the time of the choice, and we explain this cell and the negative change of LiveRec under the expired-only set in \autoref{sec:additional-results}.

The state features enlarge the training-side cost in the same way. Under whole-catalog training, LightGBM, FinalMLP, and LiveRec lose $5\%$ to $6\%$ on DonorsChoose and $52\%$ to $59\%$ on Swoopo with the state features, compared with at most $5\%$ without them, while PinSage loses $14\%$ and $34\%$, compared with $10\%$ and $63\%$ without these features.
In the whole catalog, closed items have the final values of these features and appear only as negatives, so the availability shift is attributed to these features. A pipeline that uses the whole catalog in both stages, meanwhile, does not reveal this loss, since its reported values are $17\%$ to $21\%$ above the correct ones on DonorsChoose and between $1\%$ below and $14\%$ above the correct ones on Swoopo.
To summarize, the state features enlarge the changes under whole-catalog evaluation and under whole-catalog training on both platforms, with one exception. On Swoopo, PinSage loses less under whole-catalog training with the count than without the count, since its graph already contains the earlier bidders of each auction. As a result, models that use the accumulated demand of an item depend most on the active-set estimator.

\subsection{Model Selection and Deployment Loss\label{sec:model-selection}}

To answer the fourth question, we ask which model a platform would deploy under each cell of the protocol design. 
In the scope of this analysis, model selection covers two decisions, namely which method to use and whether the method receives the state features. We call each combination of a method and its features a model, so LightGBM with the state features and LightGBM without the state features are two different models.
In each cell, the platform selects the model with the highest NDCG. 
For the selected model, \autoref{tab:selection} shows its method, its use of the state features, and two values, namely the NDCG reported in its cell and its actual NDCG under active-set evaluation.
Active-set evaluation measures the actual accuracy, since a deployed model faces a choice task in which every candidate is open.
The deployment loss is the relative difference in the actual NDCG between the model selected in a distortion cell (Eval., Train., or Both) and the model selected in the Correct cell.

\begin{table}[htp]
\TABLE{Model selection under each cell of the protocol design.\label{tab:selection}}{\setlength{\tabcolsep}{4pt}\small
\begin{tabular*}{\textwidth}{ll@{\extracolsep{\fill}} lc rrr @{}}
\toprule
& & \multicolumn{2}{c}{\textbf{Model selection decision}} & \multicolumn{2}{c}{\textbf{Performance}} & \textbf{Deployment} \\
\cmidrule(r){3-4} \cmidrule{5-6}
\textbf{Platform} & \textbf{Cell} & Selected method & State features & Reported & Actual & \textbf{loss (\%)} \\
\midrule
DonorsChoose & Correct & LightGBM & yes & $.799$ & $.799$ & $0$   \\
             & Eval.   & LiveRec  & no  & $.685$ & $.691$ & $-14$ \\
             & Train.  & LightGBM & yes & $.760$ & $.760$ & $-5$  \\
             & Both    & LightGBM & yes & $.942$ & $.760$ & $-5$  \\
\addlinespace
Swoopo       & Correct & LightGBM & yes & $.828$ & $.828$ & $0$   \\
             & Eval.               & LiveRec & no & $.643$ & $.563$ & $-32$ \\
             & Train.              & Popularity & n/a & $.740$ & $.740$ & $-11$ \\
             & Both                & PinSage & yes & $.931$ & $.535$ & $-35$ \\
\bottomrule
\end{tabular*}}{Note: Reported and Actual are the NDCG of the selected model in its cell and under active-set evaluation. The loss is relative to the model selected in the Correct cell. On Mercari, every cell selects LiveRec.}
\end{table}
 
On DonorsChoose, whole-catalog evaluation leads the platform to drop the state features. Under the correct protocol, the best model is LightGBM with the state features ($.799$). Under whole-catalog evaluation, the models with the state features report at most $.487$, so the platform selects LiveRec without these features ($.685$). The actual NDCG of this model is $.691$, a deployment loss of $14\%$, and its top ten recommendations capture $84\%$ of the donation dollars, compared with $91\%$ under the correct protocol. Whole-catalog training keeps the state features and selects LightGBM, at a deployment loss of $5\%$. A pipeline that uses the whole catalog in both stages selects the same model and reports $.942$, which is $24\%$ above its actual NDCG of $.760$.

The platform reaches the same decision when it keeps LightGBM, its most accurate method. Under whole-catalog evaluation, LightGBM reports $.448$ with the state features and $.676$ without these features, so the platform would drop the features. The deployed model is again $14\%$ less accurate, and its top ten recommendations capture $83\%$ of the donation dollars, compared with $91\%$, which is $9\%$ fewer donation dollars. Under the as-of-$t$ catalog (\autoref{sec:additional-results}), LightGBM still reports less with the state features ($.643$) than without these features ($.676$), so this decision does not depend on the projects not yet posted. Across all models, the as-of-$t$ catalog selects FinalMLP with the state features, at a deployment loss below $1\%$.

On Swoopo, whole-catalog evaluation also drops the state feature, namely the count of earlier bidders, and selects LiveRec without it, at a loss of $32\%$. Under whole-catalog training, every model of the four learned methods performs worse than Popularity, which has no training stage, so the platform would deploy Popularity, at a loss of $11\%$. The pipeline that uses the whole catalog in both stages selects PinSage with the count, at a loss of $35\%$, and it reports $.931$ for this model, whose value under active-set evaluation is $.535$.
On Mercari, which has no state features, every cell selects LiveRec, since no learned method changes by more than $2\%$ in any cell.
Therefore, on the two platforms where most of the whole catalog is closed, the model selected under whole-catalog evaluation is $14\%$ and $32\%$ less accurate than the model selected under the correct protocol. The model selected under whole-catalog training is $5\%$ and $11\%$ less accurate.

\subsection{Robustness Checks\label{sec:robustness}}

We check the robustness of these results in two ways, as reported in \autoref{sec:additional-results}. 
First, we check whether the same pattern can be observed when using a different performance metric. We find that the hit rate changes in the same direction as NDCG in every cell, on the three platforms and in both versions of the models.

Second, we repeated the experiment under the as-of-$t$ catalog, which contains only items posted by the time of the choice, so it separates the closed items from the items not yet posted. We observe that the changes under as-of-$t$ evaluation keep their directions on the three platforms, with and without the state features.

\subsection{Summary of the Results\label{sec:results-summary}}

To summarize, we answer the four questions of \autoref{sec:datasets-design} as follows. First, whole-catalog evaluation misstates the accuracy of a learned method by up to $89\%$ (up to $29\%$ without the items not yet posted) on DonorsChoose. For models without state features, the sign of the error follows the demand-availability coupling, as it is downward on the demand-depleted DonorsChoose and upward for the learned methods (other than PinSage) on the demand-sustained Swoopo. 
Second, under whole-catalog training, the learned methods lose at most $5\%$ of their accuracy without state features, apart from PinSage, and up to $59\%$ with state features. 
Third, the changes come from closed items in the candidate set, since their direction follows the cause of closing, and their size is largely predicted by the prevalence and strength of these items. 
Fourth, a platform that selects its model under whole-catalog evaluation would deploy a less accurate model on DonorsChoose and Swoopo, where it drops the state features, while the selected model is unchanged on Mercari.

Taken together, these results support the three design requirements.
Violating R2 misstates accuracy on all three platforms and changes the selected model on DonorsChoose and Swoopo, and violating R1 lowers the accuracy of the learned methods on these two platforms. R3 holds by construction, as the estimator changes only the candidates and ran unchanged with four model families.
 \section{Discussion and Conclusions\label{sec:discuss}}

\subsection{Managerial Implications}

On DonorsChoose, where most of the whole catalog is closed, whole-catalog evaluation lowers the reported accuracy of the models with state features by $38\%$ to $89\%$, and by $13\%$ to $29\%$ without the projects not yet posted, while these models differ from one another by at most $4\%$ under the correct protocol.
Therefore, on such a platform, the validity of the protocol affects reported accuracy more than the choice of method, and the active-set condition, which the theory derives, is a precondition for a valid accuracy measurement.

For operators of platforms, our findings lead to three prescriptions. First, an operator should check whether demand decides when its items close, which the declared closure rules and the share of closed items in the whole catalog already show before any model is trained. Second, where demand closes items, the operator should train, evaluate, and select its models over the active set, since an evaluation over the whole catalog misstates the accuracy of every learned model, and for the models with state features, the error is large enough to change the selected model.
This prescription is also safe to adopt where closure is exogenous, since it then reduces to the availability filtering of prior systems.
Third, the operator should log the lifecycle of every item, namely its posting time, its closing time, and the rule that closed it (a scheduled end, a capacity, or a lapse), since these fields are sufficient to reconstruct the active set at the time of every choice, and where feasible, the operator should log impressions as well.
A platform that records impressions needs these prescriptions only where it draws candidates from outside the impressions, which is the case for retrieval models and offline evaluation, and a platform that cannot reconstruct the active set offline can log a random sample of the available but unshown items with each request \citep{abdool2026applying}.

For teams that compare vendors or models, our findings suggest one question to ask, namely whether the reported numbers were computed only over the items available at each interaction time.
On a platform where demand causes closure, vendors who cannot answer yes to this question may report biased numbers.

Finally, once the active set is in place, the state features, such as the share of a goal raised, raise accuracy for LightGBM by $16\%$ on DonorsChoose, as shown in \autoref{tab:state-inputs}. Without the active set, they can make a model worse than the same model without these features. Therefore, a platform should adopt the active set before it adds such features.
In theory, an indicator of closure, which takes one value for all open items, lets a model that is trained on the whole catalog approach the active-set estimate, as we show in \autoref{sec:proof-covariates}, while evaluation candidates still have to be restricted to the active set.
With regularization and early stopping, however, the closed items keep a positive weight in the training objective as rejected alternatives, so the platform should still train over the active set.

\subsection{Research Implications\label{sec:research-implications}}

Our study contributes to design science research in IS as a nascent design theory \citep{gregor2013positioning}, since the active-set condition, the bias that its violation produces, and the consistency guarantee of the active-set estimator together prescribe how to build a class of systems. In our design, the kernel theory yields the requirements for the artifact \citep{walls1992building}.

The active-set condition applies to any marketplace whose inventory is consumed and time-bounded, such as job boards and rentals, wherever demand causes a large share of the closures, since closure caused by demand produces the confound.
The condition also applies to empirical choice studies on such platforms. When the choice set is assembled from the catalog or from a snapshot of listings taken at another time, closed alternatives enter as rejected ones, and the reconstruction from lifecycle records applies unchanged.

Our findings also have implications for how recommender methods are compared in research. On catalogs with closing items, comparisons that evaluate over the whole catalog may rank methods differently from their order by accuracy at deployment, since the error differs across methods, so we suggest that such comparisons report their results over the active set.

\subsection{Limitations and Future Work\label{sec:limitations}}

Our work has three limitations. 
First, regarding platform coverage, the demand-depleted case with a large closed share is measured on one platform, DonorsChoose, while on the second demand-depleted platform, Mercari, $85\%$ of the whole catalog is open and most closures are lapses, so the distortion is small. The prescriptions above are stated generally, and their transfer to other demand-depleted domains, such as job boards and rentals, rests on the mechanism established on the three platforms.
Second, since our focus is on recommender training and evaluation from historical interaction logs, findings are reported based on observational data. Estimating the causal lift of a recommender requires a deployed logging policy or a field experiment with a partner platform, which is beyond the scope of the current work.
Third, our guarantees assume that choices follow a conditional logit over the active set, and \autoref{sec:proof-consistency} states the cases in which this assumption fails, such as a transient shock that is common across users. We leave such extensions to possible future work.

Another direction for future work is demand allocation. When users follow earlier users, demand concentrates on a few items that close early while comparable items remain open, and a recommender that knows the active set and the utilities of its items could direct users to high-utility items that have attracted little demand so far.

\subsection{Concluding Remarks\label{sec:conclude}}

In this paper, we studied recommendation on platforms whose catalog is consumed by demand, where the best items disappear first. On such platforms, standard training and evaluation implicitly treat unavailable items as rejected ones, and we formalized this availability bias as the rejection-unavailability confound. To remove the bias, we designed the active-set estimator, which reconstructs the active set from the lifecycle records of the items and scores each choice over that set.

Our findings provide platform operators with a measurement protocol and a set of design prescriptions for marketplaces whose inventory is consumed and time-bounded. They also point the research community toward availability as an important property of recommender training and evaluation.

\bibliographystyle{informs2014}
\bibliography{refs}

\begin{thebibliography}{21}
\providecommand{\natexlab}[1]{#1}
\providecommand{\url}[1]{\texttt{#1}}
\providecommand{\urlprefix}{URL }

\bibitem[{Andersen \protect\BIBand{} Gill(1982)}]{andersen1982cox}
Andersen PK, Gill RD (1982) Cox's regression model for counting processes: A
  large sample study. \emph{The Annals of Statistics} 10(4):1100--1120.

\bibitem[{Byers et~al.(2010)Byers, Mitzenmacher, \protect\BIBand{}
  Zervas}]{byers2010information}
Byers JW, Mitzenmacher M, Zervas G (2010) Information asymmetries in
  pay-per-bid auctions. \emph{Proceedings of the 11th ACM Conference on
  Electronic Commerce}, 1--12.

\bibitem[{DonorsChoose(2018)}]{donorschoose2018}
DonorsChoose (2018) Data science for good: {DonorsChoose.org}. Kaggle dataset,
  \url{https://www.kaggle.com/datasets/donorschoose/io}.

\bibitem[{Fiedler(1973)}]{fiedler1973algebraic}
Fiedler M (1973) Algebraic connectivity of graphs. \emph{Czechoslovak
  Mathematical Journal} 23(2):298--305,
  \urlprefix\url{http://dx.doi.org/10.21136/CMJ.1973.101168}.

\bibitem[{Ford(1957)}]{ford1957solution}
Ford LR (1957) Solution of a ranking problem from binary comparisons. \emph{The
  American Mathematical Monthly} 64(8):28--33.

\bibitem[{Hall \protect\BIBand{} Heyde(1980)}]{hall1980martingale}
Hall P, Heyde CC (1980) \emph{Martingale Limit Theory and Its Application} (New
  York: Academic Press).

\bibitem[{Hamilton et~al.(2017)Hamilton, Ying, \protect\BIBand{}
  Leskovec}]{hamilton2017inductive}
Hamilton W, Ying Z, Leskovec J (2017) Inductive representation learning on
  large graphs. \emph{Advances in Neural Information Processing Systems},
  volume~30.

\bibitem[{He et~al.(2020)He, Deng, Wang, Li, Zhang, \protect\BIBand{}
  Wang}]{he2020lightgcn}
He X, Deng K, Wang X, Li Y, Zhang Y, Wang M (2020) {LightGCN}: Simplifying and
  powering graph convolution network for recommendation. \emph{Proceedings of
  the 43rd International ACM SIGIR Conference on Research and Development in
  Information Retrieval}, 639--648.

\bibitem[{Hunter(2004)}]{hunter2004mm}
Hunter DR (2004) {MM} algorithms for generalized {Bradley-Terry} models.
  \emph{The Annals of Statistics} 32(1):384--406.

\bibitem[{Kang \protect\BIBand{} McAuley(2018)}]{kang2018self}
Kang WC, McAuley J (2018) Self-attentive sequential recommendation.
  \emph{Proceedings of the 2018 IEEE International Conference on Data Mining},
  197--206.

\bibitem[{Ke et~al.(2017)Ke, Meng, Finley, Wang, Chen, Ma, Ye,
  \protect\BIBand{} Liu}]{ke2017lightgbm}
Ke G, Meng Q, Finley T, Wang T, Chen W, Ma W, Ye Q, Liu TY (2017) {LightGBM}: A
  highly efficient gradient boosting decision tree. \emph{Advances in Neural
  Information Processing Systems}, volume~30, 3146--3154.

\bibitem[{Krichene \protect\BIBand{} Rendle(2020)}]{krichene2020sampled}
Krichene W, Rendle S (2020) On sampled metrics for item recommendation.
  \emph{Proceedings of the 26th ACM SIGKDD International Conference on
  Knowledge Discovery and Data Mining}, 1748--1757.

\bibitem[{Li et~al.(2025)Li, Din, Tan, London, Chen, \protect\BIBand{}
  Daptardar}]{li2024merrec}
Li L, Din ZA, Tan Z, London S, Chen T, Daptardar A (2025) {MerRec}: A
  large-scale multipurpose {Mercari} dataset for consumer-to-consumer
  recommendation systems. \emph{Proceedings of the 31st ACM SIGKDD Conference
  on Knowledge Discovery and Data Mining}, 2371--2382.

\bibitem[{Mao et~al.(2023)Mao, Zhu, Su, Cai, Li, \protect\BIBand{}
  Dong}]{mao2023finalmlp}
Mao K, Zhu J, Su L, Cai G, Li Y, Dong Z (2023) {FinalMLP}: An enhanced
  two-stream {MLP} model for {CTR} prediction. \emph{Proceedings of the AAAI
  Conference on Artificial Intelligence} 37(4):4552--4560.

\bibitem[{McFadden(1978)}]{mcfadden1978modeling}
McFadden D (1978) Modelling the choice of residential location. Karlqvist A,
  Lundqvist L, Snickars F, Weibull JW, eds., \emph{Spatial Interaction Theory
  and Planning Models}, 75--96 (Amsterdam: North-Holland).

\bibitem[{Rappaz et~al.(2021)Rappaz, McAuley, \protect\BIBand{}
  Aberer}]{rappaz2021liverec}
Rappaz J, McAuley J, Aberer K (2021) Recommendation on live-streaming
  platforms: Dynamic availability and repeat consumption. \emph{Proceedings of
  the 15th ACM Conference on Recommender Systems}, 390--399.

\bibitem[{Shehzad \protect\BIBand{} Jannach(2023)}]{shehzad2023everyone}
Shehzad F, Jannach D (2023) Everyone's a winner! {O}n hyperparameter tuning of
  recommendation models. \emph{Proceedings of the 17th ACM Conference on
  Recommender Systems}, 652--657.

\bibitem[{Train(2009)}]{train2009}
Train KE (2009) \emph{Discrete Choice Methods with Simulation} (Cambridge
  University Press), 2nd edition.

\bibitem[{White(1982)}]{white1982maximum}
White H (1982) Maximum likelihood estimation of misspecified models.
  \emph{Econometrica} 50(1):1--25.

\bibitem[{Wong(1986)}]{wong1986theory}
Wong WH (1986) Theory of partial likelihood. \emph{The Annals of Statistics}
  14(1):88--123.

\bibitem[{Ying et~al.(2018)Ying, He, Chen, Eksombatchai, Hamilton,
  \protect\BIBand{} Leskovec}]{ying2018graph}
Ying R, He R, Chen K, Eksombatchai P, Hamilton WL, Leskovec J (2018) Graph
  convolutional neural networks for web-scale recommender systems.
  \emph{Proceedings of the 24th ACM SIGKDD International Conference on
  Knowledge Discovery and Data Mining}, 974--983.

\end{thebibliography}


\begin{thebibliography}{62}
\providecommand{\natexlab}[1]{#1}
\providecommand{\url}[1]{\texttt{#1}}
\providecommand{\urlprefix}{URL }

\bibitem[{Abbasi et~al.(2024)Abbasi, Parsons, Pant, Sheng, \protect\BIBand{}
  Sarker}]{abbasi2024pathways}
Abbasi A, Parsons J, Pant G, Sheng ORL, Sarker S (2024) Pathways for design
  research on artificial intelligence. \emph{Information Systems Research}
  35(2):441--459.

\bibitem[{Abdool et~al.(2026)Abdool, Banerjee, Paul, Kim, Liu, Xu, Yu, Gao,
  Ouyang, Gao, He, Moyerman, \protect\BIBand{} Katariya}]{abdool2026applying}
Abdool M, Banerjee S, Paul M, Kim D, Liu X, Xu B, Yu T, Gao H, Ouyang K, Gao H,
  He L, Moyerman S, Katariya S (2026) Applying embedding-based retrieval to
  {Airbnb} search. arXiv preprint arXiv:2601.06873.

\bibitem[{Adomavicius et~al.(2013)Adomavicius, Bockstedt, Curley,
  \protect\BIBand{} Zhang}]{adomavicius2013recommender}
Adomavicius G, Bockstedt JC, Curley SP, Zhang J (2013) Do recommender systems
  manipulate consumer preferences? {A} study of anchoring effects.
  \emph{Information Systems Research} 24(4):956--975.

\bibitem[{Adomavicius \protect\BIBand{} Tuzhilin(2005)}]{adomavicius2005toward}
Adomavicius G, Tuzhilin A (2005) Toward the next generation of recommender
  systems: a survey of the state-of-the-art and possible extensions. \emph{IEEE
  Transactions on Knowledge and Data Engineering} 17(6):734--749.

\bibitem[{{Airbnb}(2026)}]{airbnb2026q4}
{Airbnb} (2026) Fourth quarter and full-year 2025 shareholder letter.
  \url{https://s26.q4cdn.com/656283129/files/doc_financials/2025/q4/Airbnb_Q4-2025-Shareholder-Letter-Final.pdf}.

\bibitem[{Andersen \protect\BIBand{} Gill(1982)}]{andersen1982cox}
Andersen PK, Gill RD (1982) Cox's regression model for counting processes: A
  large sample study. \emph{The Annals of Statistics} 10(4):1100--1120.

\bibitem[{Anupindi et~al.(1998)Anupindi, Dada, \protect\BIBand{}
  Gupta}]{anupindi1998estimation}
Anupindi R, Dada M, Gupta S (1998) Estimation of consumer demand with stock-out
  based substitution: An application to vending machine products.
  \emph{Marketing Science} 17(4):406--423.

\bibitem[{Borisyuk et~al.(2017)Borisyuk, Zhang, \protect\BIBand{}
  Kenthapadi}]{borisyuk2017lijar}
Borisyuk F, Zhang L, Kenthapadi K (2017) {LiJAR}: A system for job application
  redistribution towards efficient career marketplace. \emph{Proceedings of the
  23rd ACM SIGKDD International Conference on Knowledge Discovery and Data
  Mining}, 1397--1406.

\bibitem[{Bruno \protect\BIBand{} Vilcassim(2008)}]{bruno2008structural}
Bruno HA, Vilcassim NJ (2008) Research note---structural demand estimation with
  varying product availability. \emph{Marketing Science} 27(6):1126--1131.

\bibitem[{Byers et~al.(2010)Byers, Mitzenmacher, \protect\BIBand{}
  Zervas}]{byers2010information}
Byers JW, Mitzenmacher M, Zervas G (2010) Information asymmetries in
  pay-per-bid auctions. \emph{Proceedings of the 11th ACM Conference on
  Electronic Commerce}, 1--12.

\bibitem[{Chen et~al.(2022)Chen, Ally, Santana, \protect\BIBand{}
  Ali}]{chen2022weighing}
Chen E, Ally M, Santana E, Ali S (2022) Weighing dynamic availability and
  consumption for {Twitch} recommendations. \emph{KDD 2022 Workshop on Online
  and Adaptive Recommender Systems}.

\bibitem[{Christakopoulou et~al.(2017)Christakopoulou, Kawale,
  \protect\BIBand{} Banerjee}]{christakopoulou2017capacity}
Christakopoulou K, Kawale J, Banerjee A (2017) Recommendation with capacity
  constraints. \emph{Proceedings of the 2017 ACM on Conference on Information
  and Knowledge Management}, 1439--1448.

\bibitem[{Conlon \protect\BIBand{} Mortimer(2013)}]{conlon2013demand}
Conlon CT, Mortimer JH (2013) Demand estimation under incomplete product
  availability. \emph{American Economic Journal: Microeconomics} 5(4):1--30.

\bibitem[{Cox(1975)}]{cox1975partial}
Cox DR (1975) Partial likelihood. \emph{Biometrika} 62(2):269--276.

\bibitem[{Crawford et~al.(2021)Crawford, Griffith, \protect\BIBand{}
  Iaria}]{crawford2021survey}
Crawford GS, Griffith R, Iaria A (2021) A survey of preference estimation with
  unobserved choice set heterogeneity. \emph{Journal of Econometrics}
  222(1):4--43.

\bibitem[{Ding et~al.(2019)Ding, Quan, He, Li, \protect\BIBand{}
  Jin}]{ding2019reinforced}
Ding J, Quan Y, He X, Li Y, Jin D (2019) Reinforced negative sampling for
  recommendation with exposure data. \emph{Proceedings of the Twenty-Eighth
  International Joint Conference on Artificial Intelligence}, 2230--2236
  (International Joint Conferences on Artificial Intelligence Organization).

\bibitem[{DonorsChoose(2018)}]{donorschoose2018}
DonorsChoose (2018) Data science for good: {DonorsChoose.org}. Kaggle dataset,
  \url{https://www.kaggle.com/datasets/donorschoose/io}.

\bibitem[{DonorsChoose(2025)}]{donorschoose2025anniversary}
DonorsChoose (2025) The top moments from 25 years of {DonorsChoose}.
  \url{https://blog.donorschoose.org/articles/25th-anniversary-top-moments}.

\bibitem[{Einav et~al.(2016)Einav, Farronato, \protect\BIBand{}
  Levin}]{einav2016peer}
Einav L, Farronato C, Levin J (2016) Peer-to-peer markets. \emph{Annual Review
  of Economics} 8(1):615--635.

\bibitem[{Gomez-Uribe \protect\BIBand{} Hunt(2015)}]{gomezuribe2015netflix}
Gomez-Uribe CA, Hunt N (2015) The {Netflix} recommender system: Algorithms,
  business value, and innovation. \emph{ACM Transactions on Management
  Information Systems} 6(4):13:1--13:19.

\bibitem[{Grbovic \protect\BIBand{} Cheng(2018)}]{grbovic2018real}
Grbovic M, Cheng H (2018) Real-time personalization using embeddings for search
  ranking at {Airbnb}. \emph{Proceedings of the 24th ACM SIGKDD International
  Conference on Knowledge Discovery and Data Mining}, 311--320.

\bibitem[{Gregor \protect\BIBand{} Hevner(2013)}]{gregor2013positioning}
Gregor S, Hevner AR (2013) Positioning and presenting design science research
  for maximum impact. \emph{MIS Quarterly} 37(2):337--355.

\bibitem[{Haldar et~al.(2019)Haldar, Abdool, Ramanathan, Xu, Yang, Duan, Zhang,
  Barrow-Williams, Turnbull, Collins, \protect\BIBand{}
  Legrand}]{haldar2019applying}
Haldar M, Abdool M, Ramanathan P, Xu T, Yang S, Duan H, Zhang Q,
  Barrow-Williams N, Turnbull BC, Collins BM, Legrand T (2019) Applying deep
  learning to {Airbnb} search. \emph{Proceedings of the 25th ACM SIGKDD
  International Conference on Knowledge Discovery and Data Mining}, 1927--1935.

\bibitem[{He et~al.(2020)He, Deng, Wang, Li, Zhang, \protect\BIBand{}
  Wang}]{he2020lightgcn}
He X, Deng K, Wang X, Li Y, Zhang Y, Wang M (2020) {LightGCN}: Simplifying and
  powering graph convolution network for recommendation. \emph{Proceedings of
  the 43rd International ACM SIGIR Conference on Research and Development in
  Information Retrieval}, 639--648.

\bibitem[{Hevner et~al.(2004)Hevner, March, Park, \protect\BIBand{}
  Ram}]{hevner2004design}
Hevner AR, March ST, Park J, Ram S (2004) Design science in information systems
  research. \emph{MIS Quarterly} 28(1):75--105.

\bibitem[{Horton(2017)}]{horton2017effects}
Horton JJ (2017) The effects of algorithmic labor market recommendations:
  Evidence from a field experiment. \emph{Journal of Labor Economics}
  35(2):345--385.

\bibitem[{Huang et~al.(2020)Huang, Sharma, Sun, Xia, Zhang, Pronin,
  Padmanabhan, Ottaviano, \protect\BIBand{} Yang}]{huang2020embedding}
Huang JT, Sharma A, Sun S, Xia L, Zhang D, Pronin P, Padmanabhan J, Ottaviano
  G, Yang L (2020) Embedding-based retrieval in {Facebook} search.
  \emph{Proceedings of the 26th ACM SIGKDD International Conference on
  Knowledge Discovery \& Data Mining}, 2553--2561.

\bibitem[{Ji et~al.(2023)Ji, Sun, Zhang, \protect\BIBand{} Li}]{ji2023critical}
Ji Y, Sun A, Zhang J, Li C (2023) A critical study on data leakage in
  recommender system offline evaluation. \emph{ACM Transactions on Information
  Systems} 41(3):75:1--75:27.

\bibitem[{Ke et~al.(2017)Ke, Meng, Finley, Wang, Chen, Ma, Ye,
  \protect\BIBand{} Liu}]{ke2017lightgbm}
Ke G, Meng Q, Finley T, Wang T, Chen W, Ma W, Ye Q, Liu TY (2017) {LightGBM}: A
  highly efficient gradient boosting decision tree. \emph{Advances in Neural
  Information Processing Systems}, volume~30, 3146--3154.

\bibitem[{Koren(2008)}]{koren2008factorization}
Koren Y (2008) Factorization meets the neighborhood: a multifaceted
  collaborative filtering model. \emph{Proceedings of the 14th ACM SIGKDD
  International Conference on Knowledge Discovery and Data Mining}, 426--434.

\bibitem[{Krichene \protect\BIBand{} Rendle(2020)}]{krichene2020sampled}
Krichene W, Rendle S (2020) On sampled metrics for item recommendation.
  \emph{Proceedings of the 26th ACM SIGKDD International Conference on
  Knowledge Discovery and Data Mining}, 1748--1757.

\bibitem[{Leal-Vizca\'{i}no et~al.(2026)Leal-Vizca\'{i}no, Merino,
  \protect\BIBand{} {Mu\~{n}oz-Rodriguez}}]{lealvizcaino2026availability}
Leal-Vizca\'{i}no R, Merino JJ, {Mu\~{n}oz-Rodriguez} E (2026) Product
  availability and taste bias in discrete choice. \emph{Applied Economics
  Letters} 33(18):3480--3485.

\bibitem[{Lee \protect\BIBand{} Hosanagar(2019)}]{lee2019recommender}
Lee D, Hosanagar K (2019) How do recommender systems affect sales diversity?
  {A} cross-category investigation via randomized field experiment.
  \emph{Information Systems Research} 30(1):239--259.

\bibitem[{Li et~al.(2025)Li, Din, Tan, London, Chen, \protect\BIBand{}
  Daptardar}]{li2024merrec}
Li L, Din ZA, Tan Z, London S, Chen T, Daptardar A (2025) {MerRec}: A
  large-scale multipurpose {Mercari} dataset for consumer-to-consumer
  recommendation systems. \emph{Proceedings of the 31st ACM SIGKDD Conference
  on Knowledge Discovery and Data Mining}, 2371--2382.

\bibitem[{Li \protect\BIBand{} Tuzhilin(2024)}]{li2024variety}
Li P, Tuzhilin A (2024) When variety seeking meets unexpectedness:
  Incorporating variety-seeking behaviors into design of unexpected recommender
  systems. \emph{Information Systems Research} 35(3):1257--1273.

\bibitem[{Ma et~al.(2026)Ma, Xie, Meng, Feng, Du, Sun, Kang, \protect\BIBand{}
  Meng}]{ma2026negative}
Ma H, Xie R, Meng L, Feng F, Du X, Sun X, Kang Z, Meng X (2026) Negative
  sampling in recommendation: A survey and future directions. \emph{ACM
  Transactions on Information Systems} 44(4):82:1--82:44.

\bibitem[{Mao et~al.(2023)Mao, Zhu, Su, Cai, Li, \protect\BIBand{}
  Dong}]{mao2023finalmlp}
Mao K, Zhu J, Su L, Cai G, Li Y, Dong Z (2023) {FinalMLP}: An enhanced
  two-stream {MLP} model for {CTR} prediction. \emph{Proceedings of the AAAI
  Conference on Artificial Intelligence} 37(4):4552--4560.

\bibitem[{McFadden(1974)}]{mcfadden1974conditional}
McFadden D (1974) Conditional logit analysis of qualitative choice behavior.
  Zarembka P, ed., \emph{Frontiers in Econometrics}, 105--142 (New York:
  Academic Press).

\bibitem[{Moe(2006)}]{moe2006empirical}
Moe WW (2006) An empirical two-stage choice model with varying decision rules
  applied to internet clickstream data. \emph{Journal of Marketing Research}
  43(4):680--692.

\bibitem[{Musalem et~al.(2010)Musalem, Olivares, Bradlow, Terwiesch,
  \protect\BIBand{} Corsten}]{musalem2010structural}
Musalem A, Olivares M, Bradlow ET, Terwiesch C, Corsten D (2010) Structural
  estimation of the effect of out-of-stocks. \emph{Management Science}
  56(7):1180--1197.

\bibitem[{Padmanabhan et~al.(2022)Padmanabhan, Fang, Sahoo, \protect\BIBand{}
  Burton-Jones}]{padmanabhan2022machine}
Padmanabhan B, Fang X, Sahoo N, Burton-Jones A (2022) Editor's comments:
  Machine learning in information systems research. \emph{MIS Quarterly}
  46(1):iii--xix.

\bibitem[{Rai(2017)}]{rai2017diversity}
Rai A (2017) Editor's comments: Diversity of design science research. \emph{MIS
  Quarterly} 41(1):iii--xviii.

\bibitem[{Rappaz et~al.(2021)Rappaz, McAuley, \protect\BIBand{}
  Aberer}]{rappaz2021liverec}
Rappaz J, McAuley J, Aberer K (2021) Recommendation on live-streaming
  platforms: Dynamic availability and repeat consumption. \emph{Proceedings of
  the 15th ACM Conference on Recommender Systems}, 390--399.

\bibitem[{Rendle \protect\BIBand{} Freudenthaler(2014)}]{rendle2014improving}
Rendle S, Freudenthaler C (2014) Improving pairwise learning for item
  recommendation from implicit feedback. \emph{Proceedings of the 7th ACM
  International Conference on Web Search and Data Mining}, 273--282.

\bibitem[{Rendle et~al.(2009)Rendle, Freudenthaler, Gantner, \protect\BIBand{}
  Schmidt-Thieme}]{rendle2009bpr}
Rendle S, Freudenthaler C, Gantner Z, Schmidt-Thieme L (2009) {BPR}: Bayesian
  personalized ranking from implicit feedback. \emph{Proceedings of the
  Twenty-Fifth Conference on Uncertainty in Artificial Intelligence}, 452--461.

\bibitem[{Sato(2025)}]{sato2025unobserved}
Sato M (2025) Unobserved negative items in recommender systems: Challenges and
  solutions for evaluation and learning. \emph{Proceedings of the 19th ACM
  Conference on Recommender Systems}, 1317--1321.

\bibitem[{Shocker et~al.(1991)Shocker, Ben-Akiva, Boccara, \protect\BIBand{}
  Nedungadi}]{shocker1991consideration}
Shocker AD, Ben-Akiva M, Boccara B, Nedungadi P (1991) Consideration set
  influences on consumer decision-making and choice: Issues, models, and
  suggestions. \emph{Marketing Letters} 2(3):181--197.

\bibitem[{Song et~al.(2022)Song, Li, \protect\BIBand{}
  Sahoo}]{song2022matching}
Song Y, Li Z, Sahoo N (2022) Matching returning donors to projects on
  philanthropic crowdfunding platforms. \emph{Management Science}
  68(1):355--375.

\bibitem[{Tanaka et~al.(2026)Tanaka, Kishimoto, Kawagishi, Narita, Yamamoto,
  Shimizu, \protect\BIBand{} Saito}]{tanaka2026off}
Tanaka K, Kishimoto R, Kawagishi B, Narita Y, Yamamoto Y, Shimizu N, Saito Y
  (2026) Off-policy learning with limited supply. \emph{Proceedings of the ACM
  Web Conference 2026}, 5908--5919.

\bibitem[{Train(2009)}]{train2009}
Train KE (2009) \emph{Discrete Choice Methods with Simulation} (Cambridge
  University Press), 2nd edition.

\bibitem[{van~den Oord et~al.(2018)van~den Oord, Li, \protect\BIBand{}
  Vinyals}]{oord2018representation}
van~den Oord A, Li Y, Vinyals O (2018) Representation learning with contrastive
  predictive coding. arXiv preprint arXiv:1807.03748.

\bibitem[{Walls et~al.(1992)Walls, Widmeyer, \protect\BIBand{}
  El~Sawy}]{walls1992building}
Walls JG, Widmeyer GR, El~Sawy OA (1992) Building an information system design
  theory for vigilant {EIS}. \emph{Information Systems Research} 3(1):36--59.

\bibitem[{Wu et~al.(2020)Wu, Qiao, Chen, Wu, Qi, Lian, Liu, Xie, Gao, Wu,
  \protect\BIBand{} Zhou}]{wu2020mind}
Wu F, Qiao Y, Chen JH, Wu C, Qi T, Lian J, Liu D, Xie X, Gao J, Wu W, Zhou M
  (2020) {MIND}: A large-scale dataset for news recommendation.
  \emph{Proceedings of the 58th Annual Meeting of the Association for
  Computational Linguistics}, 3597--3606.

\bibitem[{Wu et~al.(2024)Wu, Wang, Gao, Chen, Fu, \protect\BIBand{}
  Qiu}]{wu2024effectiveness}
Wu J, Wang X, Gao X, Chen J, Fu H, Qiu T (2024) On the effectiveness of sampled
  softmax loss for item recommendation. \emph{ACM Transactions on Information
  Systems} 42(4):98:1--98:26.

\bibitem[{Yao et~al.(2025)Yao, Lin, \protect\BIBand{} Wu}]{yao2025revealed}
Yao J, Lin M, Wu DJ (2025) Revealed wisdom of the crowd: Bids predict loan
  quality. \emph{Management Science} 71(10):8127--8148.

\bibitem[{Yi et~al.(2019)Yi, Yang, Hong, Cheng, Heldt, Kumthekar, Zhao, Wei,
  \protect\BIBand{} Chi}]{yi2019sampling}
Yi X, Yang J, Hong L, Cheng DZ, Heldt L, Kumthekar A, Zhao Z, Wei L, Chi E
  (2019) Sampling-bias-corrected neural modeling for large corpus item
  recommendations. \emph{Proceedings of the 13th ACM Conference on Recommender
  Systems}, 269--277.

\bibitem[{Yin et~al.(2023)Yin, Fang, Chen, \protect\BIBand{}
  Sheng}]{yin2023diversity}
Yin K, Fang X, Chen B, Sheng ORL (2023) Diversity preference-aware link
  recommendation for online social networks. \emph{Information Systems
  Research} 34(4):1398--1414.

\bibitem[{Ying et~al.(2018)Ying, He, Chen, Eksombatchai, Hamilton,
  \protect\BIBand{} Leskovec}]{ying2018graph}
Ying R, He R, Chen K, Eksombatchai P, Hamilton WL, Leskovec J (2018) Graph
  convolutional neural networks for web-scale recommender systems.
  \emph{Proceedings of the 24th ACM SIGKDD International Conference on
  Knowledge Discovery and Data Mining}, 974--983.

\bibitem[{Zhang et~al.(2013)Zhang, Chen, Wang, \protect\BIBand{}
  Yu}]{zhang2013dynamic}
Zhang W, Chen T, Wang J, Yu Y (2013) Optimizing top-{N} collaborative filtering
  via dynamic negative item sampling. \emph{Proceedings of the 36th
  International ACM SIGIR Conference on Research and Development in Information
  Retrieval}, 785--788.

\bibitem[{Zhao et~al.(2024)Zhao, Xue, Song, \protect\BIBand{}
  Karahanna}]{zhao2024direct}
Zhao X, Xue L, Song P, Karahanna E (2024) Direct communication and two-sided
  matching quality on a digital platform: A perspective of choice based on
  consideration set. \emph{Information Systems Research} 35(2):629--641.

\bibitem[{Zhong et~al.(2015)Zhong, Jin, Yang, Yan, Zhang, \protect\BIBand{}
  Li}]{zhong2015stock}
Zhong W, Jin R, Yang C, Yan X, Zhang Q, Li Q (2015) Stock constrained
  recommendation in {Tmall}. \emph{Proceedings of the 21st ACM SIGKDD
  International Conference on Knowledge Discovery and Data Mining}, 2287--2296.

\bibitem[{Zhou et~al.(2024)Zhou, Zhang, \protect\BIBand{}
  Adomavicius}]{zhou2024longitudinal}
Zhou M, Zhang J, Adomavicius G (2024) Longitudinal impact of preference biases
  on recommender systems' performance. \emph{Information Systems Research}
  35(4):1634--1656.

\end{thebibliography}

\clearpage
\setcounter{page}{1}\renewcommand{\thepage}{ec\arabic{page}}
\setcounter{section}{0}\setcounter{footnote}{0}

\makeatletter
\renewcommand\thesection{\Roman{section}}\renewcommand\thesubsection{\thesection.\arabic{subsection}}\renewcommand\thesubsubsection{\thesubsection.\arabic{subsubsection}}\renewcommand*{\theHsection}{OA.\thesection}\renewcommand*{\theHsubsection}{OA.\thesubsection}\renewcommand*{\theHsubsubsection}{OA.\thesubsubsection}\def\OA@number#1{\@ifundefined{c@#1}{}{\setcounter{#1}{0}\@addtoreset{#1}{section}\expandafter\def\csname the#1\endcsname{\thesection.\arabic{#1}}\expandafter\def\csname theH#1\endcsname{OA.\thesection.\arabic{#1}}}}\OA@number{table}\OA@number{figure}\OA@number{equation}\OA@number{theorem}\OA@number{lemma}\OA@number{proposition}\OA@number{corollary}\OA@number{assumption}\OA@number{definition}\OA@number{fact}\OA@number{remark}\def\sectionecautorefname{Part}\def\subsectionecautorefname{Part}\def\subsubsectionecautorefname{Part}\makeatother

{\noindent\raggedright\fontsize{15}{18}\selectfont\bfseries Online Appendix: When the Best Items Disappear First: Availability Bias in Recommender Systems\par}
\medskip

\makeatletter
\let\mb@orig@citep\citep
\let\mb@orig@citet\citet
\let\mb@orig@citealp\citealp
\let\mb@orig@citealt\citealt
\def\citep{\let\@citex\mb@@citex\let\@newciteauxhandle\@auxoutec\mb@orig@citep}
\def\citet{\let\@citex\mb@@citex\let\@newciteauxhandle\@auxoutec\mb@orig@citet}
\def\citealp{\let\@citex\mb@@citex\let\@newciteauxhandle\@auxoutec\mb@orig@citealp}
\def\citealt{\let\@citex\mb@@citex\let\@newciteauxhandle\@auxoutec\mb@orig@citealt}
\makeatother

This online appendix provides the notation in \autoref{sec:notation}, the proofs of the theoretical results in \autoref{sec:proofs}, the design and additional checks of the simulation study in \autoref{sec:simulation-study}, the datasets and features in \autoref{sec:datasets-features}, the implementation details in \autoref{sec:technical-details}, and additional results in \autoref{sec:additional-results}.

\section{Notation\label{sec:notation}}

\autoref{tab:notation} summarizes the notation of the paper.

\begin{table}[htp]
\TABLE{Summary of notation.\label{tab:notation}}{\small
\begin{tabular*}{\textwidth}{l@{\extracolsep{\fill}} l @{}}
\toprule
\textbf{Symbol} & \textbf{Meaning} \\
\midrule
\multicolumn{2}{l}{\emph{Choice setting}}\\
$\mathcal{S}$, $K$ & catalog of all items ever posted; number of items \\
$\mathcal{A}_t$, $\mathcal{A}_n$ & active set at time $t$; active set of observation $n$ \\
$n$, $N$ & index of an observation; number of observations \\
$c_n$, $t_n$, $u_n$ & chosen item, time, and user of observation $n$ \\
$v^0_j$, $\hat{v}_j$ & true and estimated utility of item $j$ \\
$\mathcal{C}_n$ & candidate set of observation $n$ \\
\addlinespace
\multicolumn{2}{l}{\emph{Confound}}\\
$f_j$ & exposure, the long-run share of observations in which item $j$ is open \\
$m_j$ & competition mass, the harmonic mean of the denominator of the choice probability while item $j$ is open \\
$b_j$ & availability shift, $\log(f_j / m_j)$ \\
$\rho$ & demand-availability coupling, $\mathrm{Cov}(v^0_j, b_j)$ \\
\addlinespace
\multicolumn{2}{l}{\emph{Estimator and evaluation}}\\
$s_j$, $d_j$, $g_j$, $h_j$ & posting time, posted end, capacity, and lapse horizon of item $j$ \\
$s(u, j)$, $\tau$ & score of a model for user $u$ and item $j$; temperature \\
$D_n$, $M$ & sampled negatives of observation $n$; number of negatives \\
$r_n$ & rank of the chosen item in the evaluation group of observation $n$ \\
$\kappa_n$ & closed share of the whole catalog at observation $n$ \\
$P^{\mathrm{A}}_n$, $P^{\mathrm{C}}_n$ & fractions of the open rivals and of the closed items that score above $c_n$ \\
\addlinespace
\multicolumn{2}{l}{\emph{Proofs}}\\
$Z_{\mathcal{A}}(\mathbf{v})$ & logit normalizer, $\sum_{k \in \mathcal{A}} e^{v_k}$ \\
$N_j$, $q_j$ & number of observations that choose item $j$; limiting choice share of item $j$ \\
$\mathcal{F}_t$, $\mathcal{H}_n$ & history before time $t$; history before $t_n$ together with the sampled negatives \\
$\boldsymbol{\pi}_n(\mathbf{v})$ & choice probabilities of the model on $\mathcal{A}_n$ \\
$V_0$ & sum-to-zero subspace, $\{\mathbf{u} : \sum_j u_j = 0\}$ \\
$C$, $T$ & number of cohorts; number of observations in a block \\
$x_j$, $g_{\theta}$ & covariates of item $j$; utility function with parameter $\theta$ \\
$\theta^0$, $\theta^*$, $\hat{\theta}_N$ & true, pseudo-true, and estimated parameters \\
$X$, $\Sigma$ & covariate matrix; covariance of the covariates under the choice probabilities \\
\bottomrule
\end{tabular*}}{}
\end{table}
  \section{Proofs of the Theoretical Results\label{sec:proofs}}

\subsection{Proof of the Confound Result\label{sec:proof-confound}}

We use the setting of the main text, in which a catalog $\mathcal{S}$ of $K$ items has true utilities $\mathbf{v}^0 = (v^0_1, \dots, v^0_K)$, and each observation $n = 1, \dots, N$ is a choice $c_n$ at time $t_n$ from the active set $\mathcal{A}_n$ of that time, with $|\mathcal{A}_n| \geq 2$, and the choice follows the conditional logit, $\Pr(c_n = j \mid \mathcal{A}_n) = e^{v^0_j} / Z_{\mathcal{A}_n}(\mathbf{v}^0)$ for every $j \in \mathcal{A}_n$. Here, $Z_{\mathcal{A}}(\mathbf{v}) = \sum_{k \in \mathcal{A}} e^{v_k}$ is the logit normalizer over a set $\mathcal{A} \subseteq \mathcal{S}$. We write $\mathds{1}_{nj} = \mathds{1}\{j \in \mathcal{A}_n\}$ for the indicator that item $j$ was available at observation $n$, and $N_j = \sum_{n=1}^{N} \mathds{1}\{c_n = j\}$ for the number of observations choosing $j$.

Consistent with conventions in the choice model literature, estimators in this \OAunit{} fix the location of the utilities by the normalization $\sum_j v_j = 0$, and every result is a statement about the gaps $v_j - v_k$. Every limit of a random quantity in this part is an almost-sure limit, and the arrow $\to$ denotes almost-sure convergence as the number of observations $N$ grows.

The naive estimator treats every observation as a choice from the whole catalog (i.e., it takes the candidate set $\mathcal{C}_n = \mathcal{S}$). Its log-likelihood is $\ell(\mathbf{v}) = \sum_{n=1}^{N} [ v_{c_n} - \log Z_{\mathcal{S}}(\mathbf{v}) ]$, and the estimator is its maximizer, $\hat{\mathbf{v}} = \arg\max_{\mathbf{v}} \ell(\mathbf{v})$, under the sum-to-zero normalization. 
The estimator has a closed form, as stated in 
\autoref{fact:naive-closed}.

\begin{fact}[Closed Form of the Naive Estimator, \citealp{train2009}, Section~3.7.1]\label{fact:naive-closed}
Suppose every item has been chosen at least once, so that $N_j \geq 1$ for all $j \in \mathcal{S}$.\footnote{The condition holds almost surely for all large samples once every item has positive exposure, and without it the likelihood has no maximizer.} Then the naive estimator exists, is unique under the normalization, and equals $\hat{v}_j = \log N_j - K^{-1} \sum_{k \in \mathcal{S}} \log N_k$.
\end{fact}

\begin{assumption}[Predictability]\label{asm:predictable}
Observations occur at increasing times $t_n$. Let $\mathcal{F}_{t}$ collect everything that occurred before time $t$ (i.e., all past choices and all availability changes). Each active set $\mathcal{A}_n$ is $\mathcal{F}_{t_n}$-measurable. Given $\mathcal{F}_{t_n}$, the choice $c_n$ follows the conditional logit over $\mathcal{A}_n$ at the true utilities, $\Pr(c_n = j \mid \mathcal{F}_{t_n}) = e^{v^0_j} / Z_{\mathcal{A}_n}(\mathbf{v}^0)$ for every $j \in \mathcal{A}_n$, so the history affects the choice only through the active set.
\end{assumption}

\begin{assumption}[Cohort Replication]\label{asm:window}
The $K$ items of $\mathcal{S}$ are item types. Each cohort contains one copy of every type with the same true utility and is observed over a block of $T$ consecutive observations. The blocks are independent and identically distributed, and within a block an item may close in any way that depends on the earlier choices in that block. Every item is available at some observation of the block with positive probability. The estimators pool the copies of a type into one parameter, and limits are taken as the number of cohorts $C$ grows, with $N = CT$ observations in the sample.
\end{assumption}

We refer to Assumptions \ref{asm:predictable} and \ref{asm:window} together as the endogenous-availability setting. The exposure, the competition mass, the availability shift, and the availability bias are defined in \autoref{sec:confound}. 

\begin{lemma}[Limiting Choice Share under Demand-Endogenous Availability]\label{lem:share}
Under \autoref{asm:predictable} and \autoref{asm:window}, the limits in \autoref{eq:fm-def} exist, with $f_j > 0$ for every item, and the observed choice share of every item converges almost surely to its \emph{limiting choice share} $q_j := \lim_{N \to \infty} N_j / N = e^{v^0_j} f_j / m_j$, so that $\log q_j = v^0_j + b_j$.
\end{lemma}

\begin{proof}{Proof of \autoref{lem:share}.}
Under \autoref{asm:predictable}, given everything that occurred before observation $n$, the chance of choosing item $j$ is the conditional-logit probability when $j$ is available and zero otherwise, $p_{nj} := \Pr(c_n = j \mid \mathcal{F}_{t_n}) = \mathds{1}_{nj}\, e^{v^0_j} / Z_{\mathcal{A}_n}(\mathbf{v}^0)$.
The average of these conditional probabilities over the sample factors as
\begin{equation}
\frac{1}{N}\sum_{n=1}^{N} p_{nj} \;=\; \underbrace{e^{v^0_j}}_{\text{attractiveness}} \cdot \underbrace{\frac{\sum_{n=1}^{N} \mathds{1}_{nj}}{N}}_{\text{exposure}} 
\bigg/ \underbrace{\frac{\sum_{n=1}^{N} \mathds{1}_{nj}}{\sum_{n=1}^{N} \mathds{1}_{nj}\, Z_{\mathcal{A}_n}(\mathbf{v}^0)^{-1}}}_{\text{competition mass}}.
\label{eq:share-factor}
\end{equation}

Under \autoref{asm:window}, each sum in \autoref{eq:fm-def} is a sum of $C$ independent, identically distributed, and bounded block totals. The strong law of large numbers therefore gives both limits, and the competition mass is a ratio of two such limits with a positive denominator. Moreover, $f_j > 0$ because every item is available somewhere in a block with positive probability. Taking limits in \autoref{eq:share-factor} then gives $\frac{1}{N}\sum_{n} p_{nj} \to e^{v^0_j} f_j / m_j$. The observed choices minus these probabilities, $\mathds{1}\{c_n = j\} - p_{nj}$, are bounded prediction errors with conditional mean zero given $\mathcal{F}_{t_n}$, so their running average vanishes by the martingale strong law \citep[Theorem~2.18]{hall1980martingale}. Hence $N_j/N = \frac{1}{N}\sum_n \mathds{1}\{c_n = j\}$ has the same limit $e^{v^0_j} f_j / m_j$, and the logarithm of this quotient is $v^0_j + \log(f_j / m_j)$. \Halmos
\end{proof}

\begin{proof}{Proof of \autoref{prop:confound}.} 
\emph{Step 1. Limiting shares.} By \autoref{lem:share}, the observed share of every item converges almost surely to its limiting choice share $q_j = e^{v^0_j} f_j / m_j$. Beyond the replication of \autoref{asm:window}, this step requires only that availability is fixed by the past, regardless of the reason items become unavailable.

\emph{Step 2. Closed form.} By \autoref{fact:naive-closed}, the estimated gap equals the log-ratio of the choice counts, $\hat{v}_j - \hat{v}_k = \log(N_j/N_k)$, at every sample size at which every item has been chosen. By Step 1, $N_j/N_k \to q_j/q_k$, so the estimated gap converges to $\log(q_j/q_k) = (v^0_j - v^0_k) + (b_j - b_k)$, which is \autoref{eq:confound}. \Halmos
\end{proof}

By \autoref{eq:confound}, a constant shift leaves every gap at its true value, and a shift that is nondecreasing in utility preserves every ranking and shrinks no gap, while a shift that decreases in utility compresses the gaps of the better items and inverts the pairs whose true gap is smaller than the availability gap.

The analysis applies in turn to each group of users with common utilities. When the sequence of arriving groups is fixed by the past and is part of the blocks of \autoref{asm:window}, and every item is available to every group with positive probability, the proof of \autoref{lem:share} holds for the observations of one group. Since each group has its own availability shift, groups with the same utilities that are active at different times receive different estimated utilities.

\subsection{Consistency of the Active-Set Estimator\label{sec:proof-consistency}}

In the notation of this \OAunit, the active-set estimator of the main text, with candidate set $\mathcal{C}_n = \mathcal{A}_n$, is $\hat{\mathbf{v}}_N = \arg\max_{\mathbf{v} \in V_0} \ell_N(\mathbf{v})$. 
Here, the objective is $\ell_N(\mathbf{v}) = \sum_{n=1}^{N} [ v_{c_n} - \log Z_{\mathcal{A}_n}(\mathbf{v}) ]$, and the sum-to-zero subspace is $V_0 = \{\mathbf{u} \in \mathbb{R}^K : \sum_j u_j = 0\}$.
The active-set estimator has no closed form, since the normalizer varies across observations, and we therefore prove its consistency from the first-order condition.
Let $\boldsymbol{\pi}_n(\mathbf{v})$ collect the conditional choice probabilities $e^{v_j}/Z_{\mathcal{A}_n}(\mathbf{v})$ that the logit assigns at $\mathbf{v}$ to the items $j \in \mathcal{A}_n$, and zero to the items outside $\mathcal{A}_n$, so that $\boldsymbol{\pi}_n(\mathbf{v}^0)$ is the true law of the choice.

Since identification rests on which items are ever compared with each other, we define the co-availability graph, whose connectivity is the chain condition of \autoref{prop:consistency}. 
Connectivity of this graph bounds the curvature of the objective on the sum-to-zero subspace from below, which is the second step of the consistency proof, and it corresponds to the connected comparison structure that identifies the utilities of paired-comparison models \citep{ford1957solution, hunter2004mm} and to the positive definite information matrix of the Cox model \citep[Condition~D]{andersen1982cox}.

\begin{definition}[The Co-availability Graph]\label{def:coavail}
The \emph{co-availability graph} has the items of $\mathcal{S}$ as vertices and an edge between items $j$ and $k$ whenever the two appear together in active sets with limiting frequency bounded away from zero, that is, $\lim_{N \to \infty} N^{-1} \sum_{n=1}^{N} \mathds{1}\{j, k \in \mathcal{A}_n\} > 0$, where the limit exists almost surely by the cohort-average argument of \autoref{lem:share}.
\end{definition}

\begin{proof}{Proof of \autoref{prop:consistency}.}
The estimator of the statement is $\hat{\mathbf{v}}_N$, the chain condition is connectivity of the co-availability graph of \autoref{def:coavail}, and the two extensions named in the last sentence are \autoref{cor:sampled} and \autoref{prop:inductive}(i).

The objective $\ell_N$ is the log partial likelihood of the choice sequence. The estimator is consistent by the concavity argument for the Cox partial likelihood \citep{andersen1982cox}, which has three steps. First, the active set is fixed by the history before $t_n$. The gradient of the objective at $\mathbf{v}^0$ is a sum of prediction errors $\mathbf{e}_{c_n} - \boldsymbol{\pi}_n(\mathbf{v}^0)$, each the indicator vector of the observed choice minus its probability vector given the past. Each error is bounded and has mean zero given the past, and the average of the errors converges to zero by the martingale strong law \citep[Theorem~2.18]{hall1980martingale}. Second, the objective is concave, and connectivity of the co-availability graph bounds its curvature away from zero near $\mathbf{v}^0$ on the sum-to-zero subspace, by the algebraic-connectivity bound on connected graphs \citep{fiedler1973algebraic}. Third, a concave objective with these two properties has a unique maximizer inside every neighborhood of $\mathbf{v}^0$ for all sufficiently large $N$.
The first step fails for the naive estimator. With $\mathcal{S}$ in place of $\mathcal{A}_n$, the conditional mean of $\mathbf{e}_{c_n}$ given the past is not the vector of conditional-logit probabilities over the whole catalog at $\mathbf{v}^0$. The prediction errors therefore have a nonzero conditional mean, and their average converges to a nonzero limit whenever the shifts of \autoref{prop:confound} differ across items. \Halmos
\end{proof}

The scope of the guarantee follows from the proof, which places no restriction on how $\mathcal{A}_n$ depends on past choices. Closure may deterministically remove the most chosen items, as a funding goal does, without affecting the argument, since every such dependence is fixed by the history before $t_n$ and every factor of the objective conditions on that history. 
The argument requires that the choice probabilities given the observed history are those of the conditional logit over the active set, so every determinant of closure that also shifts utilities must lie in $\mathcal{F}_{t_n}$ and be captured by the utilities. 
This requirement is violated by a transient shock common across users, and by differences in tastes across users that enter the utilities neither through group-specific utilities nor through observed user covariates.

We next extend the guarantee to sampled negatives, where the training objective scores the chosen item alongside a uniform sample of negatives from $\mathcal{A}_n$, and the estimator remains consistent under this sampling.

\begin{corollary}[Consistency under Sampled Negatives]\label{cor:sampled}
In the setting of \autoref{prop:consistency}, let $D_n$ be a uniform random $M$-subset of $\mathcal{A}_n \setminus \{c_n\}$, $1 \leq M \leq |\mathcal{A}_n| - 1$, drawn independently of the choice noise, and let the estimator maximize $\sum_{n} \big[\, v_{c_n} - \log Z_{\mathcal{C}_n}(\mathbf{v}) \,\big]$ over $V_0$ with candidate set $\mathcal{C}_n = \{c_n\} \cup D_n$. If the co-availability graph of \autoref{def:coavail} is connected, the conclusion of \autoref{prop:consistency} holds for this estimator.
\end{corollary}

\begin{proof}{Proof of \autoref{cor:sampled}.}
Let $\mathcal{H}_n$ collect the history $\mathcal{F}_{t_n}$, the earlier sampled sets $D_1, \dots, D_{n-1}$, and the candidate set $\mathcal{C}_n$. Every $j \in \mathcal{C}_n$ generates the candidate set $\mathcal{C}_n$ with the same probability $\binom{|\mathcal{A}_n| - 1}{M}^{-1}$. 
By Bayes' rule, the conditional law of $c_n$ given $\mathcal{H}_n$ is the conditional logit over $\mathcal{C}_n$ at $\mathbf{v}^0$, which is the uniform conditioning property \citep{mcfadden1978modeling}. The family $(\mathcal{H}_n)$ is increasing, each history containing the one before it, since $c_n$ and $D_n$ are known by time $t_{n+1}$. The first step of the proof of \autoref{prop:consistency} therefore applies with $\mathcal{C}_n$ in place of $\mathcal{A}_n$ and $\mathcal{H}_n$ in place of $\mathcal{F}_{t_n}$. 
The curvature bound of the second step applies to the co-availability graph of the candidate sets. This graph is connected whenever the graph of \autoref{def:coavail} is connected, since two items available together at observation $n$ enter the same candidate set with probability bounded away from zero, as each open item is chosen with a probability bounded away from zero and the draw is uniform. The second and third steps then apply unchanged.
\Halmos
\end{proof}

\subsection{Covariates and Learned Utility Functions\label{sec:proof-covariates}}

Each item has a covariate vector $x_j \in \mathbb{R}^d$, a class $\{ g_{\theta} : \theta \in \Theta \}$ maps covariates to utilities, and the estimators of the preceding parts are unchanged except that $v_j = g_{\theta}(x_j)$. Well-specification means $v^0_j = g_{\theta^0}(x_j)$ for some $\theta^0 \in \Theta$, and $b_j = \log(f_j / m_j)$ denotes the availability shift. 
The \emph{pseudo-true} parameter $\theta^*$ is the value that the naive fit converges to, which is the best that the class can do when it is made to fit the confounded limiting choice shares, and it is the Kullback-Leibler projection of quasi-maximum-likelihood theory \citep{white1982maximum}. 

Part (i) of \autoref{prop:inductive} below uses the following setup. Under the active-set estimator, the covariates of item $j$ at observation $n$ form a vector $x_{nj}$ with $\|x_{nj}\| \leq B$ that is fixed by the history before $t_n$. The linear class $g_{\theta}(x) = \theta^{\top} x$ is well specified when the choice of observation $n$ follows the conditional logit over $\mathcal{A}_n$ with utilities $\theta^{0\top} x_{nj}$ given that history. Let $V_N(\theta) = N^{-1} \sum_{n=1}^{N} \mathrm{Cov}_{\boldsymbol{\pi}_n(\theta)}(x_n)$ be the average covariance matrix of the covariates within the active sets, each taken under the choice probabilities of the logit at $\theta$, where $x_n$ denotes the covariate vector of an item that is drawn from $\mathcal{A}_n$ with these probabilities. For the linear class, the covariates must vary among the items that are open together, and \autoref{asm:variation} states this requirement. We call a well-specified nonlinear class \emph{regular} if $\Theta$ is compact, $g_{\theta}$ is continuous in $\theta$, and the normalized objective $N^{-1} \ell_N(\theta)$ converges almost surely, uniformly on $\Theta$, to a population objective with a unique maximizer.

\begin{assumption}[Covariate Variation]\label{asm:variation}
The smallest eigenvalue of $V_N(\theta^0)$ is at least a constant $\lambda > 0$ for all sufficiently large $N$, almost surely.
\end{assumption}

\begin{proposition}[Covariate and Learned Utility Classes]\label{prop:inductive}
In the endogenous-availability setting, let $v_j = g_{\theta}(x_j)$.
(i) Under the active-set estimator with a well-specified class, $\hat{\theta}_N \to \theta^0$ almost surely for a regular nonlinear class, and for the linear class under \autoref{asm:variation}, $\hat{\theta}_N$ also exists and is unique for all sufficiently large $N$.
(ii) Under the whole-catalog protocol with time-invariant covariates $x_j$ and the linear class $g_{\theta}(x_j) = \theta^{\top} x_j$, the pseudo-true parameter is $\theta^0 + \gamma$ if $b_j = \gamma^{\top} x_j$ up to a common constant, and in general it is $\theta^0 + \Sigma^{-1} \mathrm{Cov}(x, b)$ to first order, with $\Sigma$ and the covariance taken under the model-implied choice distribution.
\end{proposition}

\begin{proof}{Proof of \autoref{prop:inductive}.}
\emph{(i)} For the linear class, we give the three steps of the proof of \autoref{prop:consistency} in full, with $\theta$ in place of the utility vector. Write $L_N(\theta) = N^{-1} \sum_{n} \big[ \theta^{\top} x_{n c_n} - \log \sum_{j \in \mathcal{A}_n} e^{\theta^{\top} x_{nj}} \big]$ and $\bar{x}_n(\theta) = \sum_{j \in \mathcal{A}_n} \pi_{nj}(\theta)\, x_{nj}$. \emph{Step 1.} The gradient at the truth is $\nabla L_N(\theta^0) = N^{-1} \sum_n \big( x_{n c_n} - \bar{x}_n(\theta^0) \big)$. The active set and the covariates of observation $n$ are fixed by the history before $t_n$, and the choice follows $\boldsymbol{\pi}_n(\theta^0)$ given that history. Each term therefore has mean zero given the past and norm at most $2B$, and the martingale strong law gives $\nabla L_N(\theta^0) \to \mathbf{0}$ almost surely. \emph{Step 2.} $L_N$ is concave with Hessian $-V_N(\theta)$. Take $\theta$ with $\|\theta - \theta^0\| \leq \delta$. The exponent $\theta^{\top} x_{nj}$ and the logarithm of the normalizer each differ from their values at $\theta^0$ by at most $B\delta$, so $\pi_{nj}(\theta) \geq e^{-2B\delta}\, \pi_{nj}(\theta^0)$ for every open item. For a unit vector $\mathbf{u}$, the variance of $\mathbf{u}^{\top} x_n$ under $\boldsymbol{\pi}_n(\theta)$ equals $\min_{c} \sum_{j \in \mathcal{A}_n} \pi_{nj}(\theta)\, (\mathbf{u}^{\top} x_{nj} - c)^2$, which is at least $e^{-2B\delta}$ times the same minimum under $\boldsymbol{\pi}_n(\theta^0)$. Averaging over the observations, $\mathbf{u}^{\top} V_N(\theta)\, \mathbf{u} \geq e^{-2B\delta}\, \mathbf{u}^{\top} V_N(\theta^0)\, \mathbf{u} \geq e^{-2B\delta} \lambda$ for all sufficiently large $N$. Write $\lambda_\delta = e^{-2B\delta} \lambda$. \emph{Step 3.} Fix $\varepsilon \in (0, \delta]$. For a vector $\mathbf{u}$ with $\|\mathbf{u}\| = \varepsilon$, Taylor's theorem and the two steps give $L_N(\theta^0 + \mathbf{u}) - L_N(\theta^0) \leq \|\nabla L_N(\theta^0)\|\, \varepsilon - \tfrac{1}{2} \lambda_\delta\, \varepsilon^2$, which is at most $-\lambda_\delta \varepsilon^2 / 4$ once $\|\nabla L_N(\theta^0)\| < \lambda_\delta \varepsilon / 4$, that is, for all sufficiently large $N$. For a vector $\mathbf{w}$ with $\|\mathbf{w}\| > \varepsilon$, the point $\theta^0 + (\varepsilon / \|\mathbf{w}\|)\, \mathbf{w}$ lies on this sphere and on the segment from $\theta^0$ to $\theta^0 + \mathbf{w}$, so concavity gives $L_N(\theta^0 + \mathbf{w}) < L_N(\theta^0)$. Every maximizer therefore lies in the ball of radius $\varepsilon$ around $\theta^0$. A maximizer exists, because $L_N$ is continuous on this compact ball, and it is unique, because $L_N$ is strictly concave there by Step 2. Since $\varepsilon$ is arbitrary, $\hat{\theta}_N \to \theta^0$ almost surely. The argument uses no property of the catalog, and its only limit condition is the eigenvalue bound of \autoref{asm:variation}.

For a nonlinear class, the objective need not be concave.
Fix $\theta \in \Theta$, and let $h_n(\theta) = g_{\theta}(x_{c_n}) - \log Z_{\mathcal{A}_n}(g_{\theta})$ be the logarithm of the probability that the class assigns at $\theta$ to the choice of observation $n$, so that $\ell_N(\theta) = \sum_{n=1}^{N} h_n(\theta)$. Because $\mathcal{A}_n$ is $\mathcal{F}_{t_n}$-measurable and the conditional law of the choice is the logit at $\theta^0$, the conditional mean of $h_n(\theta) - h_n(\theta^0)$ given $\mathcal{F}_{t_n}$ is the negative of the Kullback-Leibler divergence between the choice probabilities over $\mathcal{A}_n$ at $\theta^0$ and at $\theta$, which is at most zero. With bounded utilities, as on a finite catalog, these differences are bounded, and by the martingale strong law, their average over the sample differs from the average of their conditional means by a quantity that converges to zero. The population objective at $\theta$ is therefore at most its value at $\theta^0$, so $\theta^0$ maximizes the population objective, and it is the unique maximizer by the definition of a regular class. This step uses only the time order of \autoref{asm:predictable}, regardless of how closure depends on past choices.
Under the uniform convergence of a regular class, the argmax argument \citep{wong1986theory} gives $\hat{\theta}_N \to \theta^0$ almost surely. For classes with parameter symmetries, where no parameter is a unique maximizer, uniqueness and convergence are understood at the level of the utility function $g_{\theta}$ and the induced choice probabilities. The conclusion applies to the maximizer of the objective, and finding this maximizer is left to the optimizer.

\emph{(ii)} The limiting choice shares $q_j = e^{v^0_j} f_j / m_j$ of \autoref{lem:share} sum to one, since every observation chooses one item. Hence $\mathbf{q} = \mathrm{softmax}(\mathbf{v}^0 + \mathbf{b})$, where $\mathrm{softmax}(\mathbf{v})$ denotes the vector with entries $e^{v_j} / \sum_k e^{v_k}$. Let $X$ be the $K \times d$ matrix whose rows are the item covariates and $\mathbf{p}(\theta) = \mathrm{softmax}(X\theta)$. The naive objective divided by $N$ converges to $\sum_j q_j \log p_j(\theta)$. For the linear class, the naive population problem is concave in $\theta$, with stationarity condition $\sum_j q_j x_j = \sum_j p_j(\theta)\, x_j$. At the optimum, the fitted logit reproduces the average covariates of the chosen items, the moment-matching property of the multinomial logit \citep[Chapter~3]{train2009}. If $\mathbf{b} = X\gamma$ up to a common constant, then $\mathbf{q} = \mathrm{softmax}\big(X(\theta^0 + \gamma)\big)$, and $\theta^* = \theta^0 + \gamma$ solves the condition, uniquely when the model-implied feature covariance is positive definite. In general, we expand the condition to first order in $\mathbf{b}$ around $p^0 = \mathrm{softmax}(X\theta^0)$. The left side is $\mathbb{E}_{p^0}[x] + \mathrm{Cov}_{p^0}(x, b) + O(\|\mathbf{b}\|^2)$, and the right side is $\mathbb{E}_{p^0}[x] + \Sigma\, (\theta^* - \theta^0) + O(\|\theta^* - \theta^0\|^2)$ with $\Sigma = \mathrm{Cov}_{p^0}(x)$. Solving gives $\theta^* = \theta^0 + \Sigma^{-1} \mathrm{Cov}_{p^0}(x, b) + O(\|\mathbf{b}\|^2)$. \Halmos
\end{proof}

Part (i) requires neither a fixed catalog nor \autoref{asm:window}, so the items of every observation may be new, and the covariates may include values that change over time, such as the funding of an item up to $t_n$.
Part (ii) locates the training-side cost of the whole catalog in the features, since closed items are often separable by their features, such as recency, and the availability shift is then attributed to the coefficients of such proxy features.

Part (ii) describes a model whose features do not change over time, while many models also receive state features, and the next result treats the simplest case, in which the indicator of closure is itself a feature.

\begin{proposition}[A Feature That Shows Closure]\label{prop:closure-input}
Let the covariates $x_{nj}$ of \autoref{prop:inductive}(i) be defined for every item of the candidate set $\mathcal{C}_n \supseteq \mathcal{A}_n$, let $z_{nj} = \mathds{1}\{j \notin \mathcal{A}_n\}$ indicate a closed item, and consider the whole-catalog objective with utilities $\theta^{\top} x_{nj} + \beta z_{nj}$,
\begin{equation}
\ell^{\mathcal{S}}_N(\theta, \beta) \;=\; \sum_{n=1}^{N} \Big[ \theta^{\top} x_{n c_n} - \log \Big( \sum_{j \in \mathcal{A}_n} e^{\theta^{\top} x_{nj}} + e^{\beta} \sum_{j \in \mathcal{C}_n \setminus \mathcal{A}_n} e^{\theta^{\top} x_{nj}} \Big) \Big],
\label{eq:closure-input}
\end{equation}
where the active-set objective $\ell_N(\theta)$ is the same sum without the second term inside the logarithm. If the candidate set of at least one observation contains a closed item, then, for every $\theta$, $\ell^{\mathcal{S}}_N(\theta, \beta)$ is strictly decreasing in $\beta$, with $\ell^{\mathcal{S}}_N(\theta, \beta) < \ell_N(\theta)$ and $\ell^{\mathcal{S}}_N(\theta, \beta) \to \ell_N(\theta)$ as $\beta \to -\infty$. Therefore, the whole-catalog objective has no maximizer, its supremum is the maximum of the active-set objective, and when the active-set estimator $\hat{\theta}_N$ is unique, every sequence $(\theta_k, \beta_k)$ along which $\ell^{\mathcal{S}}_N$ approaches its supremum has $\beta_k \to -\infty$ and $\theta_k \to \hat{\theta}_N$.
\end{proposition}

\begin{proof}{Proof of \autoref{prop:closure-input}.}
The chosen item is open, so $z_{n c_n} = 0$ and the objective has the form of \autoref{eq:closure-input}. The second term inside the logarithm is positive for an observation whose candidate set contains a closed item, it increases in $\beta$, and it tends to zero as $\beta \to -\infty$, which gives the first three claims. They imply $\sup_{\theta, \beta} \ell^{\mathcal{S}}_N = \max_{\theta} \ell_N$, and no pair $(\theta, \beta)$ attains this value. Let $(\theta_k, \beta_k)$ be a sequence along which $\ell^{\mathcal{S}}_N$ approaches the supremum. Since $\ell_N(\theta_k) > \ell^{\mathcal{S}}_N(\theta_k, \beta_k)$, the values $\ell_N(\theta_k)$ approach the maximum of $\ell_N$. A concave function with a unique maximizer has bounded upper level sets, so $\theta_k$ is bounded and each of its limit points maximizes $\ell_N$. Hence $\theta_k \to \hat{\theta}_N$. Suppose $\beta_k \geq \bar{\beta}$ along a subsequence. Then $\ell_N(\theta_k) - \ell^{\mathcal{S}}_N(\theta_k, \beta_k) \geq \ell_N(\theta_k) - \ell^{\mathcal{S}}_N(\theta_k, \bar{\beta})$, and the right side converges to $\ell_N(\hat{\theta}_N) - \ell^{\mathcal{S}}_N(\hat{\theta}_N, \bar{\beta}) > 0$ along that subsequence, while the left side converges to zero. Hence $\beta_k \to -\infty$. \Halmos
\end{proof}

In other words, a whole-catalog model that receives the indicator of closure fits best by giving every closed item an unboundedly low score, and in that limit it is the active-set estimator. With $\beta$ held at a finite value, as regularization and early stopping do in practice, the closed items stay in the objective with weight $e^{\beta}$, so the objective equals the naive objective at $\beta = 0$ and approaches the active-set objective as $\beta \to -\infty$.

User covariates leave part (i) of \autoref{prop:inductive} unchanged, since with $v = g_{\theta}(x_u, x_j)$ the conditional law of the choice given the user and the history is still correctly specified at $\theta^0$. In part (ii), the limiting shares become a mixture over the arriving users. When the users who arrive depend on the items that are open, each type of user has its own shift, as discussed in \autoref{sec:proof-confound}.

\subsection{Evaluation and Model Selection under a Whole-Catalog Group\label{sec:proof-evaluation}}

Fix a held-out observation $n$ with chosen item $c_n \in \mathcal{A}_n$ and a model that assigns a score $s(u_n, j)$ to every item $j$ for the user $u_n$ of the observation. An evaluation group adds $M$ negatives to the chosen item and ranks it by $r_n = 1 + \#\{\text{negatives } j : s(u_n, j) > s(u_n, c_n)\}$. Write $\kappa_n = |\mathcal{S} \setminus \mathcal{A}_n| / (K - 1)$ for the closed share of the whole catalog, $P^{\mathrm{A}}_n$ for the fraction of the open rivals $\mathcal{A}_n \setminus \{c_n\}$ that score above $c_n$, and $P^{\mathrm{C}}_n$ for the fraction of the closed items $\mathcal{S} \setminus \mathcal{A}_n$ that score above $c_n$. A uniform draw from the whole catalog $\mathcal{S} \setminus \{c_n\}$ is a closed item with probability $\kappa_n$, so it scores above $c_n$ with probability $p_n = (1 - \kappa_n)\, P^{\mathrm{A}}_n + \kappa_n\, P^{\mathrm{C}}_n$.

\begin{proof}{Proof of \autoref{prop:eval}.}
The number of negatives above $c_n$ has mean $M P^{\mathrm{A}}_n$ under the active-set group and $M p_n$ under the whole-catalog group, with or without replacement. Since $p_n - P^{\mathrm{A}}_n = \kappa_n (P^{\mathrm{C}}_n - P^{\mathrm{A}}_n)$, this gives (i). For (ii), with replacement the two counts are binomial with $M$ trials and success probabilities $P^{\mathrm{A}}_n$ and $p_n$. A binomial count is stochastically increasing in its success probability, so the rank under the whole-catalog group is stochastically larger when $P^{\mathrm{C}}_n \geq P^{\mathrm{A}}_n$ and smaller when $P^{\mathrm{C}}_n \leq P^{\mathrm{A}}_n$. \Halmos
\end{proof}

The same argument compares two models. For a model $s$, write $P^{\mathrm{A}}_{n,s}$, $P^{\mathrm{C}}_{n,s}$, and $p_{n,s}$ for its two fractions and their mixture at observation $n$.

\begin{proposition}[Comparison of Two Models under a Whole-Catalog Group]\label{prop:compare}
For a held-out observation $n$ with $0 < \kappa_n < 1$ and two models $a$ and $a'$, let each group draw its $M$ negatives with replacement. Conditional on the history and the chosen item, the whole-catalog group gives model $a$ an expected value at least as high as that of model $a'$, for every metric that is nonincreasing in the rank, if and only if $p_{n,a} \leq p_{n,a'}$, that is, $(1 - \kappa_n) ( P^{\mathrm{A}}_{n,a} - P^{\mathrm{A}}_{n,a'} ) + \kappa_n ( P^{\mathrm{C}}_{n,a} - P^{\mathrm{C}}_{n,a'} ) \leq 0$.
If $P^{\mathrm{A}}_{n,a} < P^{\mathrm{A}}_{n,a'}$, the whole-catalog group reverses the active-set order if and only if
\begin{equation}
P^{\mathrm{C}}_{n,a} - P^{\mathrm{C}}_{n,a'} \;>\; \frac{1 - \kappa_n}{\kappa_n}\, \big( P^{\mathrm{A}}_{n,a'} - P^{\mathrm{A}}_{n,a} \big),
\label{eq:reversal}
\end{equation}
and two models with $P^{\mathrm{C}}_{n,a} = P^{\mathrm{C}}_{n,a'}$ keep their active-set order.
\end{proposition}

\begin{proof}{Proof of \autoref{prop:compare}.}
By the proof of \autoref{prop:eval}, the number of negatives that model $s$ places above the chosen item under the whole-catalog group is binomial with $M$ trials and success probability $p_{n,s}$, and it is stochastically increasing in $p_{n,s}$. The expected value of a metric that is nonincreasing in the rank is therefore nonincreasing in $p_{n,s}$, and the expected rank is strictly increasing in it, which gives the first claim. \autoref{eq:reversal} rearranges $p_{n,a} > p_{n,a'}$. With equal fractions on the closed items, $p_{n,a} - p_{n,a'} = (1 - \kappa_n)(P^{\mathrm{A}}_{n,a} - P^{\mathrm{A}}_{n,a'})$. \Halmos
\end{proof}

The whole catalog can be divided into more classes, such as the closed items of each cause and the items not yet posted. The probability $p_{n,s}$ is then the average of the model's fractions over the classes, weighted by their shares of the whole catalog. For the mean rank over a set of held-out observations, the average of $p_{n,a} - p_{n,a'}$ over that set decides the comparison, since the expected rank is $1 + M p_{n,s}$ with or without replacement.

The previous results concern one observation. Model selection averages a metric over a validation period, and the next result extends the comparison to this average and to the selected model.

Consider a validation period of held-out observations $n = 1, \dots, N$ at increasing times $t_n$ and a finite set $\mathcal{Q}$ of models, such as the configurations of the compared methods or the epochs of one training run. Every model is fixed before the period begins, and the score of an item for the user of observation $n$ may depend on the history before $t_n$, as with a state feature. Let $m$ be a metric that maps a rank to $[0, 1]$ and does not increase in the rank, such as HR@$k$ and NDCG@$k$. For a model $s$, write $r^{\mathrm{active}}_n(s)$ and $r^{\mathrm{naive}}_n(s)$ for the rank of the chosen item in the active-set group and in the whole-catalog group of \autoref{prop:eval}, where each group draws its $M$ negatives with replacement and independently of everything else. As in \autoref{asm:predictable}, $\mathcal{F}_t$ collects everything that occurred before time $t$, and we let it also contain the negatives drawn before $t$. These draws have no effect on the platform, so the conditional law of every choice stays the same.

The \emph{deployment accuracy} of model $s$ at observation $n$ is its expected metric on the choice task of that moment, with $M$ rivals drawn from the open items, $\mu_n(s) = \mathbb{E}[\, m(r^{\mathrm{active}}_n(s)) \mid \mathcal{F}_{t_n}]$, where the expectation is taken over the arriving user, the choice, and the negatives. Its average over the period is $\bar{\mu}_N(s) = N^{-1} \sum_{n=1}^{N} \mu_n(s)$. The \emph{distortion} of the whole-catalog group at observation $n$ is $\Delta_n(s) = \mathbb{E}[\, m(r^{\mathrm{naive}}_n(s)) - m(r^{\mathrm{active}}_n(s)) \mid \mathcal{F}_{t_n}]$, with average $\bar{\Delta}_N(s)$ over the period. Validation computes the averages $\hat{\mu}^{\mathrm{active}}_N(s) = N^{-1} \sum_{n=1}^{N} m(r^{\mathrm{active}}_n(s))$ and $\hat{\mu}^{\mathrm{naive}}_N(s) = N^{-1} \sum_{n=1}^{N} m(r^{\mathrm{naive}}_n(s))$, and it selects a model $\hat{s}^{\mathrm{active}}_N$ or $\hat{s}^{\mathrm{naive}}_N$ with the highest average, with ties broken in any way. The \emph{deployment loss} of a selected model $\hat{s}$ is $\max_{s \in \mathcal{Q}} \bar{\mu}_N(s) - \bar{\mu}_N(\hat{s})$.

\begin{proposition}[Evaluation and Model Selection over a Validation Period]\label{prop:selection}
In the setup above, the following hold almost surely as $N \to \infty$.
(i) For every model $s \in \mathcal{Q}$, $\hat{\mu}^{\mathrm{active}}_N(s) - \bar{\mu}_N(s) \to 0$, and $\mathbb{E}[\hat{\mu}^{\mathrm{active}}_N(s)] = \mathbb{E}[\bar{\mu}_N(s)]$ for every $N$.
(ii) For every model $s \in \mathcal{Q}$, $\hat{\mu}^{\mathrm{naive}}_N(s) - \bar{\mu}_N(s) - \bar{\Delta}_N(s) \to 0$. The distortion $\Delta_n(s)$ is nonpositive if $P^{\mathrm{C}}_{n,s} \geq P^{\mathrm{A}}_{n,s}$ for every possible user and chosen item, and nonnegative if $P^{\mathrm{C}}_{n,s} \leq P^{\mathrm{A}}_{n,s}$ for every possible user and chosen item. For the rank itself, the corresponding distortion is $M\, \mathbb{E}[\kappa_n (P^{\mathrm{C}}_{n,s} - P^{\mathrm{A}}_{n,s}) \mid \mathcal{F}_{t_n}]$.
(iii) The deployment loss of $\hat{s}^{\mathrm{active}}_N$ converges to zero. If one model $s^*$ exceeds every other model in $\bar{\mu}_N$ by a margin $\eta > 0$ for all sufficiently large $N$, then $\hat{s}^{\mathrm{active}}_N = s^*$ for all sufficiently large $N$. If one model $s'$ exceeds every other model in $\bar{\mu}_N + \bar{\Delta}_N$ by a margin $\eta > 0$ for all sufficiently large $N$, then $\hat{s}^{\mathrm{naive}}_N = s'$ for all sufficiently large $N$, and its deployment loss is the deployment loss of $s'$.
\end{proposition}

\begin{proof}{Proof of \autoref{prop:selection}.}
\emph{(i)} Fix a model $s$, and let $\xi_n = m(r^{\mathrm{active}}_n(s)) - \mu_n(s)$. The user, the choice, and the negatives of observation $n$ occur before $t_{n+1}$, so $\xi_n$ is $\mathcal{F}_{t_{n+1}}$-measurable, and $\mathbb{E}[\xi_n \mid \mathcal{F}_{t_n}] = 0$ by the definition of $\mu_n(s)$. The terms $\xi_n$ are therefore bounded martingale differences, and their running average converges to zero almost surely by the martingale strong law \citep[Theorem~2.18]{hall1980martingale}, which gives the convergence. Taking expectations in $\mathbb{E}[\xi_n \mid \mathcal{F}_{t_n}] = 0$ gives $\mathbb{E}[m(r^{\mathrm{active}}_n(s))] = \mathbb{E}[\mu_n(s)]$ for every $n$, and averaging over $n$ gives the unbiasedness.

\emph{(ii)} The same argument, applied to $m(r^{\mathrm{naive}}_n(s)) - \mu_n(s) - \Delta_n(s)$, gives the convergence. Conditional on $\mathcal{F}_{t_n}$, the user, and the chosen item, part (ii) of \autoref{prop:eval} gives an expected metric under the whole-catalog group that is no higher than under the active-set group when $P^{\mathrm{C}}_{n,s} \geq P^{\mathrm{A}}_{n,s}$ and no lower when $P^{\mathrm{C}}_{n,s} \leq P^{\mathrm{A}}_{n,s}$. If one of the two conditions holds for every possible user and chosen item, averaging over them keeps the sign, which gives the sign of $\Delta_n(s)$. For the rank, part (i) of \autoref{prop:eval} gives the conditional difference $M \kappa_n (P^{\mathrm{C}}_{n,s} - P^{\mathrm{A}}_{n,s})$, and averaging over the user and the chosen item gives the stated distortion.

\emph{(iii)} Since $\mathcal{Q}$ is finite, part (i) gives $\varepsilon_N = \max_{s \in \mathcal{Q}} |\hat{\mu}^{\mathrm{active}}_N(s) - \bar{\mu}_N(s)| \to 0$. Let $s^{\circ}_N$ be a model with the highest $\bar{\mu}_N$. Since $\hat{s}^{\mathrm{active}}_N$ has the highest validation average, $\bar{\mu}_N(\hat{s}^{\mathrm{active}}_N) \geq \hat{\mu}^{\mathrm{active}}_N(\hat{s}^{\mathrm{active}}_N) - \varepsilon_N \geq \hat{\mu}^{\mathrm{active}}_N(s^{\circ}_N) - \varepsilon_N \geq \bar{\mu}_N(s^{\circ}_N) - 2 \varepsilon_N$, so the deployment loss is at most $2 \varepsilon_N$, which converges to zero. Under the margin condition, once $2 \varepsilon_N < \eta$, every other model $s$ has $\hat{\mu}^{\mathrm{active}}_N(s) \leq \bar{\mu}_N(s) + \varepsilon_N \leq \bar{\mu}_N(s^*) - \eta + \varepsilon_N < \bar{\mu}_N(s^*) - \varepsilon_N \leq \hat{\mu}^{\mathrm{active}}_N(s^*)$, so the selection is $s^*$. The same argument, with $\hat{\mu}^{\mathrm{naive}}_N$ in place of $\hat{\mu}^{\mathrm{active}}_N$, $\bar{\mu}_N + \bar{\Delta}_N$ in place of $\bar{\mu}_N$, and part (ii) in place of part (i), gives $\hat{s}^{\mathrm{naive}}_N = s'$ for all sufficiently large $N$. \Halmos
\end{proof}

The proposition uses only the time order of \autoref{asm:predictable}, so it holds for any choice model and any closure rule, without \autoref{asm:window}. Part (iii) is the sample counterpart of \autoref{prop:compare}. Whole-catalog selection prefers a model $s'$ to a model $s$ for all sufficiently large $N$ when $\bar{\Delta}_N(s') - \bar{\Delta}_N(s)$ exceeds $\bar{\mu}_N(s) - \bar{\mu}_N(s')$ by a positive margin, that is, when the difference in distortion outweighs the difference in deployment accuracy, and the deployment loss that \autoref{sec:model-selection} measures is the loss of this selection. \autoref{sec:model-selection} reports this loss relative to the deployment accuracy of the best model.

The deployment accuracy $\bar{\mu}_N$ refers to the choices of the logged period, with the history held at its observed course, which is the standard target of offline evaluation. The model selected on the validation period is fixed before the test period, so part (i), applied to the test period, shows that the test average estimates the deployment accuracy of the selected model over that period. Carrying this estimate to a later period of deployment requires two kinds of stability: the conditional law of the choice given the features of the model, whose stability is more plausible when features such as the time since posting or the progress toward a goal capture predictable change, and the mix of choice tasks, such as the number and strength of the open rivals and the mix of users. Under a stationarity condition such as \autoref{asm:window}, with scores that depend only on the history of the current cohort, both hold, and $\bar{\mu}_N(s)$ converges to a constant, which then also describes later periods of the same process. For the rank itself, $(r^{\mathrm{active}}_n(s) - 1)/M$ has conditional mean $P^{\mathrm{A}}_{n,s}$ given the history, the user, and the chosen item, so the active-set group estimates without bias the share of all open rivals that the model places above the chosen item, which describes the full ranking among the open items. For HR@$k$ and NDCG@$k$, the target is the metric of a group with $M$ sampled rivals, since a sampled top-$k$ metric is not an unbiased estimate of its full-ranking version \citep{krichene2020sampled}.

\section{Design and Additional Checks of the Simulation Study\label{sec:simulation-study}}

\subsection{Design\label{sec:simulation-design}}

We simulate a catalog of $30$ items with utilities evenly spaced on $[-1.5, 1.5]$, which faces $150$ sequential choosers per episode over $500$ episodes and five seeds, and we fit the naive and the active-set estimators to the same simulated choices under each closure regime. Under success-selected closure, an item closes upon reaching its capacity (the funding-goal analogue). 
Each item's capacity is drawn once per seed, uniformly from two to twelve choices and independently of utility and of the other items. Under utility-blind closure, the simulated closure times are reassigned to items at random. Under failure-selected closure, an item is withdrawn after $20$ consecutive unchosen arrivals (the slow-mover delisting analogue).

An episode is one availability history, since closure resets at its start. A seed regenerates the whole dataset, including the capacities, and the five seeds give the median and range of each statistic.

\subsection{Checks of the Propositions\label{sec:simulation-checks}}

In all three regimes, the naive estimates match the limit of \autoref{prop:confound} computed from the simulated availability sets, up to finite-count noise. The naive fits with $1$, $5$, and $20$ negatives sampled uniformly from the whole catalog give the same estimates as the fit over the whole catalog (a slope of $.52$ under success-selected closure in each case). Under success-selected closure, a median of $84$ of the $435$ item pairs are inverted ($46$ to $134$ across the five seeds). The limit itself inverts $71$ of the $435$ pairs by a gap above $.1$.
Under failure-selected closure, the naive estimates have a median of four inversions, compared with three for the active-set estimator, since every gap widens and the ordering is kept. Under utility-blind closure, the active-set estimator has a smaller error than the naive estimator in every seed (median root-mean-square error $.029$ compared with $.036$).

The active-set estimates recover the true utilities in every regime, with inversions at noise level, which checks \autoref{prop:consistency}. Active-set fits with $M \in \{1, 5\}$ sampled negatives also recover the true utilities, which checks \autoref{cor:sampled}. We extend the check to \autoref{prop:inductive}(ii) with covariate fits. 
In these fits, we refit the same simulated choices with a linear utility class. With the measured shift included as a feature, the naive fit matches the predicted pseudo-true parameter $\theta^0 + \gamma = (1, 1)$, with a median fit of $(1.00, 1.00)$, while the active-set fit stays at the true $(1, 0)$.
 \section{Datasets and Features\label{sec:datasets-features}}

\subsection{DonorsChoose: Data Release and Processing\label{sec:donorschoose-data}}

We use the snapshot that the platform released in May 2018 \citep{donorschoose2018}, with $4.69$M donations, $1.11$M projects, and $2.12$M donors. The snapshot contains projects posted from January 2013 to May 1, 2018, and donations through May 9, 2018.
The status field records the outcome, where $74.5$\% of the projects were fully funded, $21.7$\% expired, and $3.8$\% were still open at the snapshot.

\paragraph{Processing decisions.}
We turn the release into choice data with five rules. First, we keep the $98.3$\% of donations whose donor and project both appear in the donor and project tables. Second, the posting date, scheduled end, closing date, and closing cause of each project come from the platform's record, which is the only source of the closing date, since the donation file covers part of each project's funding. Funding progress as of a donation is the share of the goal raised by the recorded gifts. Third, we drop the donations dated outside their project's open period and the projects with a missing or inconsistent closing date, which are $0.1$\% of donations and $20$ projects. Fourth, a choice event is a donor's first donation to a project, while the later donations of the same donor to the same project, which are $13.7$\% of donations, remain in the donor's history and in the project's funding record. Fifth, a project still open at the snapshot stays open to the end of the data. The analyzed window ends on April 30, 2018, since the project table contains no project posted after May 1.
Averaged over the validation events, as in \autoref{tab:closure-rules}, $6.4$\% of the projects posted to date are open at a choice event.

Since project dates contain no time of day, we include a project in the active set of a donation at time $t$ only if the release shows that it was open at $t$, which holds in two cases. In the first case, the day of $t$ lies after the posting date of the project and before its closing date. In the second case, a recorded donation to the project falls at or before $t$ on its posting date, or at or after $t$ on its closing date.

In the week of October 9, 2017, inside the analyzed window, the platform replaced two of its five resource categories with eleven finer ones. We keep the earlier five categories for the whole window, and a project posted from that week on receives its category from a classifier of the requested-resource text. We train the classifier on the projects posted before the end of the fitted data, and it recovers the recorded category of $92.5$\% of the later projects posted before the change.

\subsection{Mercari: Data Release and Processing\label{sec:mercari-data}}

MerRec is the public release of Mercari's interaction log \citep{li2024merrec}, in six monthly partitions from May to October 2023. One row is one event of one user on one listing, with a timestamp and the attributes of the listing. The release contains $1.27$B events by $5.57$M users on $82.6$M listings, and $0.09$\% of the events are completed purchases ($1{,}124{,}263$ rows). The release records no posting time and no listing status.

\paragraph{Processing decisions.}
We analyze the purchases of July and August 2023, the two middle months, so that the release covers two months before and two months after the analyzed period. We construct the choice data in five steps. First, a choice event is a completed purchase in these two months by any user of the release, the first per buyer and listing, while the other event types serve only to date a listing. Second, a listing enters the catalog at its first observed event by any user in the six months, and we treat this time as its posting time. Third, a listing closes at its first observed purchase by any user, while a listing with no observed purchase closes $60$ days after its last observed event in the six months, and we call such a listing lapsed. Since the platform keeps a sold listing on display, and $91$\% of sold listings receive later events, we ignore every event after the first purchase. Fourth, we keep a purchase only if the listing's first observed event precedes the purchase and comes from a user other than the buyer, to ensure that the listing was observably available before the arrival of the buyer. This step keeps $347{,}626$ of the $374{,}086$ purchases. Fifth, to keep the computation tractable, the candidates other than the chosen listing come from a fixed one-in-ten sample of the listings, drawn by listing identifier. The sample contains $6.48$M listings first observed before the end of the test window, and a chosen listing outside the sample enters the candidate set of its own choice event only. The release records the time of every event, and we determine the active set as of the time $t$ of each purchase, with $t$ measured in seconds.

We set the lapse period to $60$ days because the release covers two months before and two months after the analyzed period, so a period of $60$ days without events is observable in full for every listing. The release does not record why a lapsed listing received no further events. Of the sampled listings first observed before August 18, the first day of the test window, $1.1$\% were sold by that day, $11.9$\% had lapsed, and $87.0$\% were open.
The construction rests on three assumptions. First, the first observed event is an upper bound on the posting time, since the release covers part of the platform's users. Second, a listing counts as available until a purchase appears in the release or the $60$-day rule closes it, so a listing sold to a user outside the release remains a candidate until its lapse. Third, the price field contains one value per listing, and we treat it as the price at the time of purchase.

\subsection{Swoopo: Data Release and Processing\label{sec:swoopo-data}}

The public release of the Swoopo data has two files \citep{byers2010information}. The outcomes file lists $121{,}419$ auctions that ended between August 2008 and December 2009, each with its product, retail value, and final price, and the trace file records $2.05$M bids on $7{,}353$ auctions by $60{,}537$ users from October 1 to December 12, 2009, each with the time of the bid and the countdown at the bid. Each bid costs a fee of $60$ cents and raises the price by the auction's increment ($12$ cents for $71$\% of the traced auctions).
The traced auctions are $34$\% of the $21{,}350$ auctions that ended in the trace period. They include no beginner auctions, more click-only auctions ($48$\% compared with $27$\%), and lower retail values (median \$$60$ compared with \$$100$) than the untraced auctions.

\paragraph{Processing decisions.}
We treat the traced auctions as the catalog, since every observed choice is a choice among these auctions, and choices within a subset of the alternatives identify the utilities of that subset. A choice event is a user's first bid on an auction, at the time of that bid, and the user's later bids on the same auction, which are $88$\% of all bids, do not form further choice events. We keep a choice event only if another user had already bid on the auction, to ensure that the auction was observably open before the arrival of the bidder. This step keeps $247{,}005$ of the $254{,}403$ first bids. An auction opens at its first traced bid and closes at the time of its final bid plus the countdown left at that bid, so every traced auction closes because bidding stopped. We determine the active set as of the time $t$ of each bid, with $t$ measured in seconds.
The extensions from bids make up a larger share of the lifetime of an auction when more bidders compete in the auction, where this share ranges from under one percent for the auctions with few bids to the entire lifetime for the auctions with the most bids, with a median of $9\%$.

\subsection{Data Summary and Temporal Partitions\label{sec:data-summary}}

\autoref{tab:data} places the three samples side by side, with the windows of each dataset, the choice events in each, and the fixed evaluation groups of the active-set estimator. On every platform, a choice event is a user's first interaction with an item, and later interactions with the same item remain in the user's history.

\begin{table}[htp]
\TABLE{Summary statistics of the three datasets.\label{tab:data}}{\setlength{\tabcolsep}{3pt}\footnotesize
\begin{tabular*}{\textwidth}{>{\raggedright\arraybackslash}p{1.25in}@{\extracolsep{\fill}} >{\raggedright\arraybackslash}p{1.2in} >{\raggedright\arraybackslash}p{1.15in} >{\raggedright\arraybackslash}p{1.15in} @{}}
\toprule
 & \textbf{DonorsChoose} & \textbf{Mercari} & \textbf{Swoopo} \\
\midrule
\multicolumn{4}{l}{\emph{Platform and availability mechanism}} \\
Domain & K--12 classroom funding & secondhand consumer goods & new consumer electronics \\
Item; interaction & classroom project; donation & single-unit listing; shopping event & auction; bid, each extending the countdown \\
Availability ends by & full funding, else expiry & the purchase, else an inferred lapse after $60$ days without an observed event & demand stopping \\
\addlinespace
\multicolumn{4}{l}{\emph{Analyzed sample}} \\
Period & Jan 2013--Apr 2018 
       & Jul--Aug 2023 
       & Oct--Dec 2009 \\
Choice events & $3{,}956{,}284$ first donations 
              & $347{,}626$ purchases 
              & $247{,}005$ first bids \\
Users & $1{,}997{,}392$ donors 
      & $227{,}590$ buyers 
      & $59{,}995$ bidders \\
Items in the catalog & $1{,}109{,}976$ projects 
                     & $6{,}788{,}861$ listings 
                     & $7{,}353$ auctions \\
Median value & \$$25$ donation 
             & \$$21$ purchase 
             & \$$1.20$ bid spend; final price $19$\% of retail \\
Train / validation / test & 2013-01-01 to 2016-04-30 / to 2017-04-30 / to 2018-04-30 
                          & 2023-07-01 to 08-03 / to 08-17 / to 08-31 
                          & 2009-10-01 to 11-21 / to 12-01 / to 12-12 \\
Choice events by window & $2{,}086$K / $880$K / $990$K 
                        & $187$K / $83$K / $77$K 
                        & $184$K / $37$K / $26$K \\
Evaluation groups (val / test); negatives $M$ & $880{,}397$ / $990{,}058$; $99$ 
                                              & $83{,}393$ / $76{,}936$; $99$ 
                                              & $36{,}274$ / $24{,}845$; $9$ \\ 
\addlinespace
\multicolumn{4}{l}{\emph{User history}} \\
Median interactions per user (IQR) & $1$ ($1$--$1$) choice events 
                                   & $1$ ($1$--$1$) choice events 
                                   & $2$ ($1$--$4$) choice events \\
Users with one interaction only & $77.5$\% 
                                & $80.7$\% 
                                & $38.4$\% \\
Interactions from repeat users & $59.3$\% 
                               & $45.8$\% 
                               & $90.7$\% \\
\addlinespace
\multicolumn{4}{l}{\emph{Item lifetime and closure }} \\
Scheduled window & ${\approx}4$ months & none & countdown, extended by each bid \\
Items closed within the window & $96.3$\%; $3.7$\% still open at the end of the validation window 
                               & $13.0$\% ($1.1$\% sold, $11.9$\% lapsed); $87.0$\% still open at the end of the validation window 
                               & $99.6$\%; $0.4$\% still running at the end of the validation window \\
Closures by cause & $75.8$\% funded (selects high utility); the rest expired at the deadline 
                  & $8.5$\% sold (selects high utility); the rest lapsed, inferred after $60$ days without an observed event (selects low utility) 
                  & $100$\%, bidding stopped (selects low utility) \\
Closed share of the whole catalog & $94.6$\% ($61.1$\% funded, $18.5$\% expired, $15.0$\% not yet posted) 
                                  & $15.0$\% ($1.0$\% sold, $10.0$\% lapsed, $4.0$\% not yet observed) 
                                  & $99.4$\% ($92.7$\% ended, $6.7$\% not yet opened) \\
Median observed lifetime (IQR) & $17$ d ($5$--$51$), funded projects 
                               & $19.7$ d ($3.8$--$59.0$) from first observation to sale, listings sold in the two windows 
                               & $6.2$ h ($2.9$--$10.6$) from first bid to close \\
\bottomrule
\end{tabular*}}{Note: The user-history and closure rows describe the training and validation windows. Medians with interquartile ranges in parentheses.}
\end{table}
 
We split every dataset by calendar time into a training, a validation, and a test window, and we fit every method in two stages on every dataset. In the tuning stage, we fit every configuration of the method on the training window and select the configuration with the highest accuracy on the validation window. In the final stage, we refit the selected configuration on the training and validation windows together and score the test window once.

\autoref{fig:demand-selection} uses the items that entered the catalog in the training and validation windows of each dataset. The Mercari panel uses a one-percent sample of the listings, closed at the first sale to any buyer, and the Swoopo panel times an auction from its first traced bid.

On DonorsChoose, the validation and test windows are the last two years of the analyzed window, May 2016 to April 2017 and May 2017 to April 2018, so the two windows have the same length and cover the same months of the year.
On Swoopo, they are the last $21$ days of the traces, with ten days of validation followed by eleven days of test. On Mercari, the training window runs from July 1 to August 3, 2023, and the validation and test windows are the two weeks that follow, August 4 to 17 and August 18 to 31.

\subsection{Feature Inventory and Preparation\label{sec:feature-inventory}}

Every learned method draws on the same information, namely everything known at the time of the choice, and each method takes an input in the form that suits the method.

\paragraph{Feature inventory.}
We prepare the features of the three datasets under one set of typed groups, so that every method
uses the same kind of inventory on every platform, and \autoref{tab:feature-groups} consolidates the three inventories under these groups. DonorsChoose supports every group, including pair-level geography, while Mercari and Swoopo have no user attributes and no geography, so feature-based methods run on item content and history dynamics there.

\begin{table}[htp]
\TABLE{Feature inventory of each dataset.\label{tab:feature-groups}}{\setlength{\tabcolsep}{3pt}\footnotesize
\begin{tabular*}{\textwidth}{l@{\extracolsep{\fill}} >{\raggedright\arraybackslash}p{0.62in} >{\raggedright\arraybackslash}p{1.22in} >{\raggedright\arraybackslash}p{1.18in} >{\raggedright\arraybackslash}p{1.12in} @{}}
\toprule
\textbf{Source} & \textbf{Group} & \textbf{DonorsChoose} & \textbf{Mercari} & \textbf{Swoopo} \\
\midrule
\multirow[t]{8}{*}{Item} & text & project short description (frozen sentence embedding) & item name, category path, and brand & item name and description \\
\addlinespace
& categorical & project type; subject category and subcategory (one code per label); grade level; resource category (five values); school metro type; school state & category (two upper levels); condition; size; shipper & click-only flag \\
\addlinespace
& numeric & log cost; school \% free lunch; school coordinates & price & retail price; bid increment \\
\addlinespace
& \textbf{state features} & \textbf{funding progress; time to scheduled deadline; time since posting} & --- & \textbf{count of earlier bidders} \\
\midrule
\multirow[t]{3}{*}{User} & attributes & is-teacher; geo-missing indicator; donor coordinates and state & --- & --- \\
\addlinespace
& dynamics & prior signals, lifetime: log total gifts; log average and maximum amount; log distinct projects; platform recency and tenure & the same six values, from the buyer's earlier purchases & the same six values, from the bidder's earlier auctions \\
\midrule
\multirow[t]{3}{*}{Pair} & geographic (derived) & log distance between donor and school, from ZIP-code centroids & --- & --- \\
\addlinespace
& history & donor's earlier gifts to the teacher and to the school of the project & buyer's earlier purchases of the brand and of the third-level category of the listing & bidder's earlier auctions of the same product \\
\addlinespace
& event attributes & donation amount & purchase price & fees paid on the auction \\
\bottomrule
\end{tabular*}}{Note: The state features are in bold. Every time-varying feature is computed at the time $t$ of the choice. Event attributes describe only the observed interactions. A dash marks a group not supported by the release.}
\end{table}
 
\paragraph{Common preparation.}
The text of an item is the short description of a project on DonorsChoose and the name and description of an auction on Swoopo, while on Mercari, it is the name of a listing, with its category path and brand added to the text.
A frozen sentence encoder embeds the text once, in $384$ dimensions. The neural methods take the embedding through a linear map that is learned with the model, and LightGBM takes its leading principal components. The category codes, the scaling, and the principal components are fitted on the items posted within the fitted data, which are the training window in the tuning stage and the training and validation windows in the final stage. No method receives a date or the Swoopo product identifier as an input, and no method receives an item identifier as an attribute. Browsing events (views, likes, and cart additions) are outside the inputs on every platform.

\paragraph{Features computed at the time of the choice.}
Every time-varying feature of \autoref{tab:feature-groups} is computed at the time $t$ of the choice for every candidate.
A time-varying feature does not necessarily reveal availability. 
Four features, the state features, show the state of an item and therefore whether it is closed, and the table sets them apart in bold. On DonorsChoose, they are the share of the goal raised, the time to the scheduled deadline, and the time since posting, while on Swoopo, the only such feature is the count of earlier bidders, and
Mercari has no such feature.
Each learned method has a model without these four features, and on DonorsChoose and Swoopo, each learned method also has a model with these features. 
Features of a user or of a pair do not identify a closed item. On DonorsChoose, the features of a pair include the distance between donor and school, and on every platform, they include the count of the user's earlier choices in each collection of the candidate, counted before $t$.
The collections are the teacher and the school of a project, the brand and the third-level category of a listing, and the product of an auction.
 \section{Implementation Details\label{sec:technical-details}}

\subsection{A Description of the Compared Methods\label{sec:method-descriptions}}

We consider two no-learning benchmarks.
\textit{Random} gives every candidate the same score, and since ties take their expected value under random tie-breaking, the value of Random on a rank metric is its expected value under a uniformly random ranking. This value depends only on the number of candidates, so it is the same under every candidate set of the same size and provides the reference level of a score that uses no information.
\textit{Popularity} scores an item by the number of interactions that it received before the time of the choice.

\paragraph{LightGBM} \citep{ke2017lightgbm} represents the tree-based models that score a user-item pair from its features, and it is a gradient-boosted ensemble of decision trees. Its input is one row per user-item pair, with the attributes of the user, of the item, and of the pair as columns. Each tree divides the rows by a sequence of threshold tests on single columns and assigns a value to each final group of rows, which is called a leaf. The trees are built one after another, where each tree is fitted to the gradients of the loss at the sum of the earlier trees, and the score of a pair is the sum of its leaf values over all trees.

\paragraph{FinalMLP} \citep{mao2023finalmlp} represents the neural models that score a user-item pair from its features, and it runs two multilayer perceptrons in parallel, which are called streams. Each field of the pair is first embedded as a vector, and the embeddings are concatenated into one input vector. Before this vector enters a stream, a gate multiplies each of its elements by a weight, where the weights come from the user's fields for the first stream and from the item's fields for the second, so the two streams learn different interactions among the features. A fusion layer combines the two outputs into the score, which is the sum of a linear term in each output and a bilinear term that multiplies the elements of one output with the elements of the other. To limit the number of parameters, the bilinear term is computed within several pairs of subvectors, which are called heads, and summed.

\paragraph{PinSage} \citep{ying2018graph} represents the graph-based models, and it is a graph convolutional network, which computes the representation of a node from the node's own attributes and from the representations of related nodes. It learns one set of functions that all nodes share, so it produces a representation for a node that was absent in training \citep{hamilton2017inductive}. A graph model that learns one embedding per item identity, such as LightGCN \citep{he2020lightgcn}, is not applicable to our data, since on all three platforms, no item chosen in the test period appears in the training interactions, and such a model would score every chosen item from an untrained embedding. The basic operation of PinSage is called a convolution, which averages the representations of a node's neighbors, combines the average with the node's own representation through a dense layer, and scales the result to unit length. With two convolutions in sequence, a node draws on the neighbors of its neighbors. The neighborhood of a node consists of the nodes that short random walks from it visit most often, and each neighbor enters the average with a weight equal to its share of the visits. A pair is scored by the inner product of the two final representations.

\paragraph{LiveRec} \citep{rappaz2021liverec} represents the sequence models, which process a user's past interactions in the order of time. It was designed for live-streaming platforms, where the set of available items changes continuously. A sequence encoder passes the items of the user's history through self-attention layers and returns a vector for the user's state at the time of the choice, and this encoder is the self-attention encoder of SASRec \citep{kang2018self}, which is a widely used sequence model. Each item available at that time is represented by its embedding plus an embedding of the time since the user last consumed the item. The model scores every available item by the inner product with the user's state and keeps the highest-scoring items as candidates. A second self-attention layer runs over these candidates, so the representation of a candidate depends on the other items available at the same time, and the final score is the inner product of the user's state with this representation. Training draws its negatives from the items available at the time of each interaction.

To ensure a fair comparison, we take three measures.
First, every learned method draws on the same information, namely the item and user attributes and the interactions recorded before the time of the choice.
Second, every method follows the same two-stage protocol on every platform, with the same search budget, as described in \autoref{sec:data-summary}, where the first stage searches over configurations (i.e., sets of model settings) on the training window, and the second stage fits the selected configuration.
Every choice of a configuration, a feature, or an encoding is decided by validation accuracy under the active-set estimator, and the size of a distortion is never a criterion.
Third, each method receives the input data in the form that suits it best and is tuned on each platform separately, since our criterion for fairness is that every method reaches its best performance.
For example, the user's earlier choices among the items related to a candidate enter LightGBM and FinalMLP as a column, the sequence model as a coded range on each candidate, and the graph model through the neighborhoods that it aggregates, as described in \autoref{sec:inputs-training}.

In most results, the learned methods receive the attributes fixed when an item is posted and the history of the user, and they receive no state feature. On DonorsChoose and Swoopo, we also fit every learned method with such features, each with its own search over configurations, and we report those models in \autoref{sec:state-inputs}.

We run every method under the correct protocol, which is the method comparison, and under whole-catalog evaluation, which relates to model selection, and we run every learned method in the other two cells, which relate to estimation.
Two leakage controls apply identically to every method in every cell. First, the test interactions and the chosen items of each training batch are removed from the graph that the graph model uses before it scores the batch. Second, every history feature is computed as of the interaction time.

\subsection{Inputs, Hyperparameters, and Training Protocols\label{sec:inputs-training}}

\paragraph{Inputs of each method.} Every method draws on the feature groups of \autoref{tab:feature-groups}, in the form that suits the method. For the features of a pair, LightGBM and FinalMLP take the distance and each count as a column, with the count entered as $\log(1 + \text{count})$, and LiveRec takes them as coded ranges on each candidate, while PinSage obtains the same links through neighborhood aggregation. PinSage scores a pair by the product of a user representation and an item representation, so it takes no feature that belongs to the pair. For the user's history, LightGBM and FinalMLP receive a summary of the user's interactions before $t$, with their number, their amounts, and their timing; LiveRec receives the sequence of the user's interactions before $t$; and
PinSage uses the interaction graph, which ends with the fitted data and has one edge per user and item. We decided each choice among these forms by validation accuracy under the active-set estimator, with the decision rule fixed before the runs.

\paragraph{Configuration and search protocol.} \autoref{tab:hyperparams} lists the training protocol that the learned methods share and the search grid of each method. We tune every learned method by the same procedure, once per platform, since unevenly tuned baselines can make almost any method appear the best \citep{shehzad2023everyone}. For each method, we search sixteen configurations, with two values on each of four axes. Every method searches its learning rate and the width at which the text embedding enters, which is $32$ or $64$, so the methods have the same options for the shared feature. Validation accuracy is NDCG@10 on DonorsChoose and Mercari and NDCG@5 on Swoopo, and we compute it on $50{,}000$ validation groups drawn at random on DonorsChoose and Mercari and on every validation group on Swoopo.

We select the configuration with the highest validation NDCG, where a configuration counts as tied with the best when its difference from the best is within one standard error of the paired difference, and among tied configurations, we keep the first in the order of the grid. The final fit has no window left for early stopping, since the validation window is part of its data. Therefore, we run the selected configuration with five seeds on the training window and run the final fit for the median of the five best epochs, while LightGBM is refitted at its selected configuration.

\begin{table}[htp]
\TABLE{The shared training protocol and the search grid of each learned method.\label{tab:hyperparams}}{\begin{tabular*}{\textwidth}{l@{\extracolsep{\fill}} p{4.6in} @{}}
\toprule
\textbf{Component} & \textbf{Setting} \\
\midrule
Optimizer & Adam; weight decay $10^{-4}$, and $10^{-5}$ for PinSage; gradient clipping at norm $1.0$ (neural methods) \\
Batch & $8{,}192$ choice events on DonorsChoose and $256$ on Mercari and Swoopo, each with its negatives \\
Training negatives & $5$ per choice event, drawn from the active set, never an item the user chose before the event \\
Loss & sampled conditional logit over the chosen item and its negatives, $\tau = 1$ (neural methods); binary classification of the same rows (LightGBM) \\
Epochs in the search & at most $200$; the epoch with the highest validation NDCG is kept; a run stops $15$ epochs after that epoch and never before epoch $30$ \\
Seeds & $42$ in the search; five ($0$ to $4$) for the reported cells, except the PinSage strengths on Mercari and Swoopo (one seed) \\
Fixed settings & minimum leaf size $100$ (LightGBM); dropout $0.2$ (FinalMLP); sequence length $16$ and embedding width $64$ (LiveRec) \\
\midrule
\textbf{Method} & \textbf{Search grid (sixteen configurations each)} \\
\midrule
LightGBM & trees $\{300, 600\}$; learning rate $\{0.05, 0.1\}$; leaves $\{31, 63\}$; text width $\{32, 64\}$ \\
FinalMLP & learning rate $\{10^{-3}, 5{\times}10^{-4}\}$; hidden layers $\{(256), (256, 256)\}$; bilinear heads $\{1, 4\}$; text width $\{32, 64\}$ \\
PinSage & learning rate $\{10^{-3}, 5{\times}10^{-4}\}$; embedding width $\{64, 128\}$; dropout $\{0.2, 0.3\}$; text width $\{32, 64\}$ \\
LiveRec & learning rate $\{10^{-3}, 5{\times}10^{-4}\}$; text width $\{32, 64\}$; sequence-attention layers $\{1, 2\}$; dropout $\{0.2, 0.3\}$ \\
\bottomrule
\end{tabular*}}{Note: The text width is the number of principal components for LightGBM and the width of a learned linear map for the neural methods. Other settings follow the authors' released code.}
\end{table}
 
\paragraph{Software (implementation).} Every learned method in the comparison is our own implementation inside a single training and evaluation pipeline, with the authors' released code as the architecture reference, so that every method has the same negative sampler and the same evaluation groups.
Our implementation departs from a published method at the following points. LightGBM is trained as a binary classifier on the rows of each training group, with the chosen item labeled one and each sampled negative labeled zero, so it shares the negative sampler of the other methods.
In PinSage, each item draws on the related items that random walks reach through the collections that it belongs to, which we list in \autoref{sec:feature-inventory}. The $50$ items that $200$ short walks from an item visit most often form its neighborhood, which contains only the items posted by the end of the fitted data, and in training, a batch is scored on the interaction graph as of its first event. We checked this form with a decision rule fixed in advance, and
it raised validation NDCG by $.055$ on a three-month DonorsChoose sample and by $.010$ on Swoopo, relative to training on the graph of the whole fitted period (three seeds each). LiveRec marks on each candidate whether and how recently the user consumed the candidate. Since a choice event in our data is a user's first interaction with an item, no candidate was consumed before, and we therefore replace this mark by the features that belong to the user and the candidate together, coded in ranges. In a check of the same kind on the three-month DonorsChoose sample, the ranges gave a higher validation NDCG@10 than the same values entered as numbers ($.718$ compared with $.657$, three seeds each). On Mercari, a listing is purchased once, so every open candidate has the same count of earlier purchases, and Popularity equals random ranking.

\paragraph{Hardware (computing platform).} The system is implemented in Python on PyTorch 2.11, with PyTorch Geometric 2.8 for the graph model and the LightGBM library, version 4.6, for the tree model. Feature scalers and encoders come from scikit-learn, and the text of each item is embedded once with the frozen \texttt{all-MiniLM-L6-v2} sentence encoder.
Training and evaluation run on high-performance computing clusters under SLURM, with one seed per job, and a job of a neural method uses one GPU (NVIDIA H100, V100S, or A40). For FinalMLP and LiveRec on each platform, the seeded runs and the final fits behind the reported values use one type of GPU. The configuration search of FinalMLP with state features on DonorsChoose ran on A40 cards, while its seeded runs and final fits ran on V100S cards with the selected configuration.
The PinSage runs behind the reported values used V100S and H100 cards on DonorsChoose, H100 cards on Mercari, and A40 cards on Swoopo for the model without state features. The Swoopo PinSage model with state features was fitted on an NVIDIA T4 card in Google Colab under PyTorch 2.14 and scored on a CPU.
LightGBM is fitted and scored on the CPU.

\subsection{Evaluation Metrics\label{sec:evaluation-metrics}}

For each held-out observation $n$, we form the evaluation group $\mathcal{C}_n$, which is the chosen item plus $99$ active-set negatives ($9$ on Swoopo), where the negatives are items open at $t_n$ that the user did not choose at or before $t_n$. We rank all candidates by model score and write $r_n$ for the rank of the chosen item in this group. When the chosen item and one or more negatives have the same score, each metric of the group takes its expected value under random tie-breaking. With $h$ negatives scored higher and $e$ negatives scored equal, this value is the mean of the metric over the ranks $h+1$ to $h+e+1$. An event with fewer open rivals than a group needs has no group, and this rule drops $231$ of the $990{,}289$ test events on DonorsChoose, none on Mercari, and $5.9$\% of the test events on Swoopo, where few auctions are open at the end of the traces.

With one relevant item per group, the metrics take simple forms. NDCG@$k$, the primary metric, is $\mathds{1}\{r_n \le k\} / \log_2(1 + r_n)$ for a group, which equals $1$ for a chosen item ranked first and $0$ for one outside the top $k$, and the hit rate HR@$k$ is $\mathds{1}\{r_n \le k\}$. Both metrics are averaged over the groups. Donation capture on DonorsChoose is HR@10 with each group weighted by the donor's total gifts to the project, and this weighted rate is the share of donation dollars captured by the top ten recommendations. Formally, the share is $\sum_n w_n \mathds{1}\{r_n \le 10\} / \sum_n w_n$, where the sums run over the evaluation groups and $w_n$ is the donor's first donation to the chosen project plus the donor's later donations to that project.

\paragraph{Reporting and intervals.} A cell of a results table is the mean over the five seeds, except for the PinSage strengths and predicted changes on Mercari and Swoopo in \autoref{tab:prevalence-strength}, which come from one seed.
Random and Popularity have no fitted parameters, and the tie rule above gives their expected values without sampling error, so each of their cells comes from one run.
We compute a change between two cells for each seed on the same events and then average it, and we obtain an interval by resampling seeds and users together, with $10{,}000$ resamples. We state the direction of a change only when its interval excludes zero and the seeds agree in sign. When a model has one seed, the interval resamples users only. Joint statements over a table use Holm-adjusted $p$-values.

 \section{Additional Results\label{sec:additional-results}}

\autoref{tab:full-ndcg} reports the raw NDCG values behind the relative changes of \autoref{tab:distortion-replication} and \autoref{tab:state-inputs}, where the highest value in each column belongs to the model that the corresponding cell selects in \autoref{sec:model-selection}.

\begin{table}[htp]
\TABLE{Raw NDCG in the four cells of the protocol design on the three platforms.\label{tab:full-ndcg}}{\setlength{\tabcolsep}{3pt}\small
\begin{tabular*}{\textwidth}{l@{\extracolsep{\fill}} rrrr rrrr rrrr @{}}
\toprule
& \multicolumn{4}{c}{\textbf{DonorsChoose}} & \multicolumn{4}{c}{\textbf{Mercari}} & \multicolumn{4}{c}{\textbf{Swoopo}} \\
\cmidrule(r){2-5}\cmidrule(r){6-9}\cmidrule{10-13}
\textbf{Method} & Correct                     & Eval.                       & Train.                      & Both                        & Correct                     & Eval.                       & Train.                      & Both                        & Correct                     & Eval.                       & Train.                      & Both \\
\midrule
\multicolumn{13}{l}{\textit{Panel A. Models without state features}} \\
Random          & $.045$                      & $.045$                      & $.045$                      & $.045$                      & $.045$                      & $.045$                      & $.045$                      & $.045$                      & $.295$                      & $.295$                      & $.295$                      & $.295$ \\
Popularity      & $.206$                      & $.085$                      & $.206$                      & $.085$                      & $.045$                      & $.037$                      & $.045$                      & $.037$                      & $.740$                      & $.347$                      & $\underline{\mathbf{.740}}$ & $.347$ \\
\addlinespace
LightGBM        & $.689$                      & $.676$                      & $.684$                      & $.680$                      & $.367$                      & $.363$                      & $.366$                      & $.362$                      & $.539$                      & $.601$                      & $.528$                      & $.645$ \\
FinalMLP        & $.687$                      & $.680$                      & $.679$                      & $.678$                      & $.379$                      & $.374$                      & $.377$                      & $.373$                      & $.540$                      & $.633$                      & $.523$                      & $.645$ \\
PinSage & $.648$ & $.607$ & $.583$ & $.667$ & $.354$ & $.349$ & $.353$ & $.353$ & $.725$ & $.570$ & $.270$ & $.861$ \\
LiveRec         & $.691$                      & $\underline{\mathbf{.685}}$ & $.680$                      & $.688$                      & $\underline{\mathbf{.417}}$ & $\underline{\mathbf{.413}}$ & $\underline{\mathbf{.416}}$ & $\underline{\mathbf{.412}}$ & $.563$                      & $\underline{\mathbf{.643}}$ & $.536$                      & $.678$ \\
\midrule
\multicolumn{5}{l}{\textit{Panel B. Models with state features}} & \multicolumn{4}{c}{\multirow{4}{*}{\textit{no state features}}} & \multicolumn{4}{c}{} \\
LightGBM        & $\underline{\mathbf{.799}}$ & $.448$                      & $\underline{\mathbf{.760}}$ & $\underline{\mathbf{.942}}$ &                             &                             &                             &                             & $\underline{\mathbf{.828}}$ & $.424$                      & $.348$                      & $.849$ \\
FinalMLP        & $.798$                      & $.087$                      & $.757$                      & $.939$                      &                             &                             &                             &                             & $.825$                      & $.428$                      & $.394$                      & $.837$ \\
PinSage & $.771$ & $.270$ & $.660$ & $.933$ &  &  &  &  & $.815$ & $.524$ & $.535$ & $\underline{\mathbf{.931}}$ \\
LiveRec         & $.788$                      & $.487$                      & $.742$                      & $.926$                      &                             &                             &                             &                             & $.827$                      & $.496$                      & $.337$                      & $.821$ \\
\bottomrule
\end{tabular*}}{Note: NDCG@10 (NDCG@5 on Swoopo). The highest value in each column is bold-underlined. Means over five seeds.}
\end{table}
 
We would like to highlight two cells of \autoref{tab:state-inputs}. First, FinalMLP with the state features loses $89\%$ under the whole-catalog evaluation. Almost all of this loss comes from projects not yet posted at the time of the choice, since their time since posting is negative, which is a value that never occurs among the candidates in its training data. Under the sets of funded or of expired projects alone, which contain no such project, FinalMLP changes by $16\%$ and $14\%$, close to LightGBM.
Second, the expired-only set lowers LiveRec by $12\%$, while it raises LightGBM and FinalMLP, since LiveRec assigns a higher score to a project whose deadline has passed. When we set the time to the deadline of each expired rival to zero and leave the fitted model otherwise unchanged, the change becomes positive ($+7\%$).

\autoref{tab:hr-robustness} repeats the analysis with the hit rate, where we observe that the changes have the same directions as under NDCG.

\begin{table}[htp]
\TABLE{Protocol distortion measured by the hit rate.\label{tab:hr-robustness}}{\setlength{\tabcolsep}{3pt}\small
\begin{tabular*}{\textwidth}{l@{\extracolsep{\fill}} rrrr rrrr rrrr @{}}
\toprule
& \multicolumn{4}{c}{\textbf{DonorsChoose}} & \multicolumn{4}{c}{\textbf{Mercari}} & \multicolumn{4}{c}{\textbf{Swoopo}} \\
\cmidrule(r){2-5}\cmidrule(r){6-9}\cmidrule{10-13}
\textbf{Method} & Correct & Eval. & Train. & Both  & Correct & Eval. & Train. & Both  & Correct & Eval. & Train. & Both \\
\midrule
\multicolumn{13}{l}{\textit{Panel A. Models without state features}} \\
Random          & $.100$  & $0$   & $0$    & $0$   & $.100$  & $0$   & $0$    & $0$   & $.500$  & $0$   & $0$    & $0$ \\
Popularity      & $.363$  & $-56$ & $0$    & $-56$ & $.100$  & $-10$ & $0$    & $-10$ & $.955$  & $-41$ & $0$    & $-41$ \\
\addlinespace
LightGBM        & $.792$  & $-2$  & $-1$   & $-1$  & $.511$  & $-1$  & $0$    & $-1$  & $.789$  & $+8$  & $-1$   & $+12$ \\
FinalMLP        & $.790$  & $-1$  & $-1$   & $-1$  & $.523$  & $-1$  & $0$    & $-1$  & $.791$  & $+10$ & $-2$   & $+11$ \\
PinSage & $.837$ & $-4$ & $-5$ & $+1$ & $.529$ & $-1$ & $0$ & $0$ & $.915$ & $-11$ & $-49$ & $+7$ \\
LiveRec         & $.798$  & $-1$  & $-2$   & $0$   & $.571$  & $-1$  & $0$    & $-1$  & $.817$  & $+8$  & $-3$   & $+11$ \\
\midrule
\multicolumn{5}{l}{\textit{Panel B. Models with state features}} & \multicolumn{4}{c}{\multirow{4}{*}{\textit{no state features}}} & \multicolumn{4}{c}{} \\
LightGBM        & $.907$  & $-40$ & $-3$   & $+10$ &         &       &        &       & $.969$  & $-40$ & $-50$  & $0$ \\
FinalMLP        & $.907$  & $-78$ & $-3$   & $+10$ &         &       &        &       & $.969$  & $-38$ & $-44$  & $0$ \\
PinSage & $.922$ & $-53$ & $-5$ & $+8$ &  &  &  &  & $.967$ & $-28$ & $-27$ & $+2$ \\
LiveRec         & $.903$  & $-37$ & $-4$   & $+11$ &         &       &        &       & $.970$  & $-30$ & $-51$  & $-1$ \\
\bottomrule
\end{tabular*}}{Note: Layout as in \autoref{tab:distortion-replication}, with HR@10 (HR@5 on Swoopo). Means over five seeds, with a standard deviation of at most $.021$ for Correct and $7.2$ percentage points for the changes, except for PinSage under Eval.\ on DonorsChoose in Panel B ($13.4$ points).}
\end{table}
 
\autoref{tab:distortion-asof} repeats the analysis under the as-of-$t$ catalog, which keeps closed items and excludes items posted after the choice. We observe that the changes under as-of-$t$ evaluation keep their directions on the three platforms, with and without the state features, while the training cost of LightGBM, FinalMLP, and LiveRec without the state features is larger on Swoopo.

\begin{table}[htp]
\TABLE{Protocol distortion under the as-of-$t$ catalog.\label{tab:distortion-asof}}{\setlength{\tabcolsep}{3pt}\small
\begin{tabular*}{\textwidth}{l@{\extracolsep{\fill}} rrrr rrrr rrrr @{}}
\toprule
& \multicolumn{4}{c}{\textbf{DonorsChoose}} & \multicolumn{4}{c}{\textbf{Mercari}} & \multicolumn{4}{c}{\textbf{Swoopo}} \\
\cmidrule(r){2-5}\cmidrule(r){6-9}\cmidrule{10-13}
\textbf{Method} & Correct & Eval. & Train. & Both  & Correct & Eval. & Train. & Both  & Correct & Eval. & Train. & Both \\
\midrule
\multicolumn{13}{l}{\textit{Panel A. Models without state features}} \\
Random          & $.045$  & $0$   & $0$    & $0$   & $.045$  & $0$   & $0$    & $0$   & $.295$  & $0$   & $0$    & $0$ \\
Popularity      & $.206$  & $-64$ & $0$    & $-64$ & $.045$  & $-20$ & $0$    & $-20$ & $.740$  & $-55$ & $0$    & $-55$ \\
\addlinespace
LightGBM        & $.689$  & $-2$  & $-3$   & $+3$  & $.367$  & $-1$  & $0$    & $-1$  & $.539$  & $+12$ & $-13$  & $+37$ \\
FinalMLP        & $.687$  & $-1$  & $-4$   & $+3$  & $.379$  & $-1$  & $0$    & $-1$  & $.540$  & $+18$ & $-22$  & $+29$ \\
PinSage & $.648$ & $-6$ & $-16$ & $+9$ & $.354$ & $-1$ & $0$ & $0$ & $.725$ & $-23$ & $-52$ & $+19$ \\
LiveRec         & $.691$  & $-1$  & $-4$   & $+3$  & $.417$  & $-1$  & $0$    & $-1$  & $.563$  & $+15$ & $-14$  & $+27$ \\
\midrule
\multicolumn{5}{l}{\textit{Panel B. Models with state features}} & \multicolumn{4}{c}{\multirow{4}{*}{\textit{no state features}}} & \multicolumn{4}{c}{} \\
LightGBM        & $.799$  & $-19$ & $-4$   & $+17$ &         &       &        &       & $.828$  & $-50$ & $-51$  & $+1$ \\
FinalMLP        & $.798$  & $-13$ & $-4$   & $+17$ &         &       &        &       & $.825$  & $-50$ & $-48$  & $-1$ \\
PinSage & $.771$ & $-29$ & $-10$ & $+21$ &  &  &  &  & $.815$ & $-37$ & $-38$ & $+15$ \\
LiveRec         & $.788$  & $-23$ & $-6$   & $+17$ &         &       &        &       & $.827$  & $-41$ & $-40$  & $-3$ \\
\bottomrule
\end{tabular*}}{Note: Layout as in \autoref{tab:distortion-replication}. The as-of-$t$ catalog keeps the closed items and excludes the items posted after the choice. Seeds as in \autoref{tab:full-ndcg}. The standard deviation across seeds is at most $1.7$ percentage points for the changes in Panel A, except for PinSage on Swoopo ($7.8$ points), and at most $6.7$ points in Panel B.}
\end{table}
 
\autoref{tab:prevalence-strength} reports the test of the size of the distortion in \autoref{sec:mechanism}, which uses \autoref{prop:eval}. This proposition expresses the expected change in the rank of the chosen item as the number of negatives times the closed share of the whole catalog times the difference between two shares, namely the share of closed negatives and the share of open rivals that the model places above the chosen item.
We call the share of the whole catalog that has one status, closed by one cause or not yet posted, the prevalence of that status, and we call the difference between the two shares, taken over the items of that status, its strength for the model. The predicted change in the rank of the chosen item is the number of negatives times the sum over the statuses of prevalence times strength.
We measured both factors on the validation window, and we compare the change that they predict with the change observed on the test window.

\begin{table}[htp]
\TABLE{Predicted and observed changes in the rank of the chosen item.\label{tab:prevalence-strength}}{
\setlength{\tabcolsep}{4pt}\small
\begin{tabular*}{\textwidth}{ll@{\extracolsep{\fill}} r rrrrr @{}}
\toprule
& & & \multicolumn{5}{c}{\textbf{Method}} \\
\cmidrule{4-8}
\textbf{Platform} & \textbf{Status}           & \textbf{Prevalence} & Popularity & LightGBM & FinalMLP & PinSage & LiveRec \\
\midrule
DonorsChoose      & funded                    & $61.1\%$            & $+.261$    & $+.017$  & $+.016$  & $+.039$ & $+.008$ \\
                  & expired                   & $18.5\%$            & $+.028$    & $-.021$  & $-.016$  & $-.020$ & $-.011$ \\
                  & not yet posted            & $15.0\%$            & $-.177$    & $+.014$  & $+.013$  & $+.014$ & $+.009$ \\ 
                  \addlinespace
                  & \textit{predicted rank change}&                     & $+13.69$   & $+0.88$  & $+0.88$  & $+2.19$ & $+0.44$ \\
                  & \textit{observed rank change}&                     & $+13.24$   & $+0.90$  & $+0.33$  & $+2.04$ & $+0.09$ \\
\midrule
Mercari           & sold                      & $1.0\%$             & $+.500$    & $+.133$  & $+.125$  & $+.130$ & $+.108$ \\
                  & lapsed (inferred)         & $10.0\%$            & $.000$     & $+.010$  & $+.007$  & $+.009$ & $+.006$ \\
                  & not yet observed          & $4.0\%$             & $.000$     & $+.003$  & $-.002$  & $-.006$ & $+.001$ \\
                  \addlinespace
                  & \textit{predicted rank change}&                     & $+0.51$    & $+0.25$  & $+0.19$  & $+0.20$ & $+0.17$ \\
                  & \textit{observed rank change}&                     & $+0.54$    & $+0.30$  & $+0.26$  & $+0.26$ & $+0.23$ \\
\midrule
Swoopo            & ended                     & $92.7\%$            & $+.328$    & $-.029$  & $-.059$  & $+.142$ & $-.052$ \\
                  & not yet opened            & $6.7\%$             & $-.145$    & $-.004$  & $-.011$  & $-.098$ & $-.015$ \\
                  \addlinespace
                  & \textit{predicted rank change}&                     & $+2.65$    & $-0.24$  & $-0.50$  & $+1.12$ & $-0.44$ \\
                  & \textit{observed rank change}&                     & $+3.05$    & $-0.43$  & $-0.61$  & $+1.00$ & $-0.53$ \\
\bottomrule
\end{tabular*}}{Note: Strength and the predicted change are defined in the text of this \OAunit. A positive change means a lower rank of the chosen item under the whole-catalog evaluation. Means over five seeds, except the PinSage strengths and predicted changes on Mercari and Swoopo (one seed).}
\end{table}
 
We find that the predicted change has the sign of the observed change for every method on every platform, and the predicted size is within about a quarter of the observed size in $12$ of the $15$ comparisons of method and platform. In the other three comparisons, the prediction is too high for FinalMLP and LiveRec on DonorsChoose, at nearly three and five times the observed change, while on Swoopo, the observed change is nearly twice the predicted one for LightGBM. The changes on Mercari are below one position, since $85\%$ of its whole catalog is open.
The size differs across methods because of the strength. On DonorsChoose, Popularity places the funded projects above the chosen one far more often than the open rivals (a strength of $.26$), and LightGBM hardly more often ($.02$), where their observed changes are $13.2$ and $0.9$ positions.

\bibliographystyleec{informs2014}
\bibliographyec{refs}

\end{document}